\providecommand{\manuscriptdir}{}
\IfFileExists{\manuscriptdir figures/Plot_1126.pdf}{}{\renewcommand{\manuscriptdir}{ArXivPost/}}
\makeatletter
\expandafter\edef\csname input@path\endcsname{{\manuscriptdir}}
\AddToHook{class/econsocart/before}{\let\@currpath\@empty}
\makeatother
\documentclass[qe,draft]{econsocart}
\usepackage{booktabs,tabularx,array,ragged2e,threeparttable,xltabular}
\usepackage{dsfont,amssymb}
\usepackage{afterpage,pdflscape,setspace}
\usepackage{placeins}

\PassOptionsToPackage{no-math}{fontspec}
\usepackage{xeCJK,fvextra}

\defaultCJKfontfeatures{}
\setCJKsansfont{FandolHei-Regular.otf}[BoldFont=FandolHei-Bold.otf]
\setCJKmonofont{FandolFang-Regular.otf}
\usepackage[nopatch=footnote]{microtype}
\usepackage{xcolor,xurl}
\usepackage[normalem]{ulem}
\usepackage[colorlinks,allcolors=blue,pagebackref,hyperfootnotes=false,pdfversion=1.7]{hyperref}
\providecommand*{\theHtable}{0.\arabic{table}}
\providecommand*{\theHfigure}{0.\arabic{figure}}
\graphicspath{{\manuscriptdir figures/}}

\startlocaldefs
\let\put@numberlines@box\relax
\let\copyright@text\@empty
\renewcommand*{\form@runauthors}{\let\@runjournal\@empty}
\patchcmd{\author@fmt}{\endgraf\ifecta@layout}{\enspace\ifecta@layout}{}{}
\long\def\aff@fmt#1{{\normalfont\footnotesize\itshape #1}\par\vskip2pt}
\def\keyword@skip{4pt}
\def\abstract@width{\textwidth}
\def\keyword@width{\textwidth}
\def\author@prefix{}
\ifcsdef{XLT@@@LT@caption}{\patchcmd{\XLT@@@LT@caption}{\refstepcounter}{\H@refstepcounter}{}{}}{}

\newcommand*{\flexiblelines}[1][.5em]{\rightskip=0pt plus #1\relax}
\newcolumntype{Y}{>{\raggedright\arraybackslash}X}
\newcolumntype{P}[1]{>{\raggedright\arraybackslash}p{#1}}
\theoremstyle{plain}
\newtheorem{proposition}{Proposition}

\hypersetup{allcolors=.}

\endlocaldefs
\AtBeginDvi{}

\begin{document}
\pagenumbering{roman}
\begin{frontmatter}
\setstretch{1}
\title{The evolution of econometric methods: AI-augmented topic modeling}
\runtitle{The evolution of econometric methods}
\runauthor{Chen et al.}
\begin{aug}
\author[warwick]{\fnms{Mingli}~\snm{Chen}\ead[label=e1]{m.chen.3@warwick.ac.uk}}
\author[minnesota]{\fnms{Tianxi}~\snm{Li}\ead[label=e2]{tianxili@umn.edu}}
\author[sufe]{\fnms{Hongyu}~\snm{Liu}\ead[label=e3]{2025210217@stu.sufe.edu.cn}}
\author[vienna]{\fnms{Tianze}~\snm{Tang}\ead[label=e4]{tianze.tang@meduniwien.ac.at}}
\author[sufe]{\fnms{Kai}~\snm{Yang}\ead[label=e5]{yang.kai@mail.shufe.edu.cn}}
\author[msu]{\fnms{Hanzhe}~\snm{Zhang}\ead[label=e6]{hanzhe@msu.edu}}
\author[sufe]{\fnms{Zhengyu}~\snm{Zhang}\ead[label=e7]{zy.zhang@mail.shufe.edu.cn}}
\author[nyu]{\fnms{Wen}~\snm{Zhou}\ead[label=e8]{w.zhou@nyu.edu}}
\address[warwick]{\orgname{University of Warwick}}
\address[minnesota]{\orgname{University of Minnesota}}
\address[sufe]{\orgname{Shanghai University of Finance and Economics}}
\address[vienna]{\orgname{Medical University of Vienna}}
\address[msu]{\orgname{Michigan State University}}
\address[nyu]{\orgname{New York University}}
\end{aug}

\begin{abstract}
%We measure how econometric research has changed across thirteen economics journals from 1980 to 2020. A large language model groups expressions for the same concept within each paper and defines each concept in context. Explicit similarity rules align these definitions across papers. A biterm topic model recovers research topics from concepts that occur together and is identified when each agenda has a few concepts of its own. Across nearly 9,000 methodological papers, we find three overlapping waves. Early research emphasized linear regression and methods for production and demand. Time-series research peaked around 2000. The mean topic weight of treatment-effect identification more than tripled.These shifts appeared earlier in the top five journals, which increasingly specialized in structural methods. Finer topic divisions reveal substantial reallocations within topics whose aggregate shares remained stable.
We measure how econometric research changed from 1980 to 2020 across nearly 9,000 methodological papers in thirteen economics journals, using a two-stage pipeline that separates concept construction from topic estimation. A large language model groups expressions for the same concept within each paper and defines each in context; explicit similarity rules align these definitions across papers into concept classes that remain traceable to the source texts. A biterm topic model recovers research topics from co-occurring concepts; under mild conditions, the topics are identified when each has at least two concepts of its own. We find three overlapping waves: early emphasis on linear regression and on production and demand, time-series research that peaked around 2000, and a later expansion of treatment-effect identification, whose mean topic weight more than tripled. Many of these shifts appeared earlier in the top-five journals, which late in the sample also concentrated more on structural methods.
 
\end{abstract}
\end{frontmatter}
\clearpage
\pagenumbering{arabic}

\section{Introduction}
\label{sec:introduction}

Scientific fields evolve as new data, computational tools, and questions appear, and the topics that researchers study change with them.
The scope of statistics, for example, has expanded beyond classical statistical modeling toward computational, predictive, and data-science research \citep{donoho2017fifty}.
Econometrics has gone through a similar transformation over the past four decades.
The 2017 \textit{Journal of Economic Perspectives} symposium on recent ideas in econometrics documents developments in causal and policy evaluation, structural modeling, time-series methods, machine learning, and identification and asymptotic theory \citep{atheyimbens2017state,lowmeghir2017structural,mullainathanspiess2017machine,stockwatson2017twenty,powell2017identification}.
These surveys, written by leading participants, are valuable, and they raise a broader question that they do not set out to answer: how is methodological research organized, and how does the emphasis on different topics change over time?
Answering it requires estimating how research attention is distributed across the literature as a whole, when particular agendas gain or lose ground, and whether the general-interest journals move with the field journals.

Text-as-data methods make such analysis possible by turning large collections of documents into quantitative variables \citep{gentzkow2019text}.
In economics, text has been used, for instance, to study deliberation in the Federal Open Market Committee \citep{hansenetal2018transparency} and to track which empirical methods papers use \citep{currieetal2020technology}, and related work documents the changing mix of fields and research styles in economics journals \citep{angristetal2017economic}.
Tracking methods with predefined keywords, however, requires knowing in advance which methods matter and how authors name them.
We instead let the structure of econometric research emerge from the papers themselves.
We read the methodological expressions in each paper's abstract in context, group expressions that refer to the same concept into concept classes, and estimate research topics from the classes that papers combine.
We can then compare the resulting topic weights across time and journals to understand the evolution of topics.

Topic modeling is a standard tool for studying the structure and evolution of a scientific field from large collections of its articles \citep{griffithssteyvers2004finding,keetal2024recent}.
In statistics, \citet{kewang2024svd} apply a spectral topic model to paper abstracts, and \citet{jietal2022cocitation} study the community of statisticians through citation and coauthorship networks.
A topic model represents each document as a mixture of a small number of latent topics, inferred from how textual features are distributed across documents.
The family runs from document clustering and latent semantic indexing to probabilistic models such as pLSI and LDA, and on to recent spectral and neural methods \citep{deerwesteretal1990indexing,hofmann1999probabilistic,blei2003latent,gerlachetal2018network,kewang2024svd,diengetal2020topic}.
These methods differ in their assumptions, their estimators, and how they represent text, but their basic features are words.
Classical and spectral methods count words, whereas embedding-based methods represent words or documents as continuous vectors that capture distributional and contextual information.

Words, however, are a poor proxy for the objects that methodological papers are about.
Under a bag-of-words representation, an expression such as ``local average treatment effect'' is broken into tokens that lose the word order and local context needed to read it as a unit.
Bigram and topical $n$-gram models recover some phrase boundaries \citep{wallach2006topic,wangetal2007topical}, but recovering a phrase does not tell us which concept it denotes: different expressions often denote the same concept, and a full term and its abbreviation are often used interchangeably.
In panel-data research, ``fixed effects estimator,'' ``within estimator,'' and ``within-groups estimator'' can denote the same slope estimator; when persons are the panel units, ``person effects'' may mean individual fixed effects; and ``unconfoundedness'' and ``ignorability'' are interchangeable in causal inference.
Counting such expressions separately spreads the evidence for one concept over several features, a problem we call \emph{frequency fragmentation}.
The problem is common.
For example, of the 219 papers in our corpus that mention the Lagrange multiplier test, only 161 use the expression ``Lagrange multiplier.'' The rest use names such as ``LM test'' or ``score test,'' splitting the count for one test across several names (Table~\ref{tab:expression-fragmentation}).

Addressing fragmentation requires separating concepts from the terms that express them.
\citet[definitions~3.2.7 and~3.4.2]{iso1087} defines a \emph{concept} as a unit of knowledge created by a unique combination of characteristics, and a \emph{term} as the linguistic designation of a general concept.
\citet{dahlberg1992knowledge} similarly distinguishes a concept's referent and characteristics from its verbal or symbolic designation.
A concept is therefore not tied to any single expression.
Different terms, abbreviations, symbols, or descriptions can designate the same concept, and how an expression should be read can depend on its disciplinary and textual context \citep{leamanetal2013dnorm}.
We treat a concept as a reusable unit of knowledge in econometric theory and methodology, such as a model, an estimator, an identifying assumption, an estimation method, or a statistical property.
``Reusable'' means that a concept retains a stable technical meaning across papers and research tasks, while its specific inferential role may vary from one task to another.

How finely concepts should be distinguished, which we call \emph{concept granularity}, has no single correct answer. For example, individual and time fixed effects can be kept apart or treated as instances of fixed effects; the first choice preserves the distinction between individual and time effects, while the second captures their common methodological features, and either can be appropriate depending on the purpose of the analysis. Work on domain analysis and knowledge organization likewise stresses that the relevant distinctions depend on the disciplinary domain and on the purpose of the classification \citep{hjorland2002domain,hjorland2017classification}. Our pipeline constructs a common concept vocabulary across papers through within-paper grouping and cross paper alignment, making the choice of granularity explicit through two similarity thresholds (Section~\ref{sec:ConceptConstruction}); Section~\ref{sec:concept-results} shows which distinctions the resulting concept classes keep.

Concepts are the building blocks of research topics, but they fundamentally differ from the topics themselves. Following \citet{brigandtlove2012}, we define a \emph{research topic} as a recurring problem agenda: a structured set of related research questions and explanatory aims. A research problem is rarely defined by one concept. Addressing it takes several concepts in different roles, such as a model, a target estimand, an identifying assumption, and an estimator. Because concepts are reusable, the same concept can appear in several topics, and the concepts around it reveal which problem is being studied. Instrumental variables illustrate the point. A paper that uses instruments may be (i) estimating a simultaneous-equations model, (ii) identifying a causal effect in a treatment-effect framework, or (iii) developing inference under weak identification. The instrument alone cannot tell these agendas apart, but its companions can: simultaneous equations in the first case, potential outcomes and the local average treatment effect in the second, and weak instruments and the Anderson--Rubin test in the third. Since problem agendas are not observed directly in the text, we infer them from recurring combinations of concepts across papers. \citet{hutsujii2016latent} give a formal precedent for representing topics through concepts, modeling topics as distributions over latent concepts in a word-embedding space; we instead construct the concepts explicitly from the text, group expressions that refer to the same concept into corpus-level concept classes, and recover research topics as distributions over these classes, with topic-specific weights describing the relative emphasis on each class.

Our method has two stages. The first stage extracts concepts and aligns them across papers. A large language model (LLM) reads one paper at a time, identifies the expressions that refer to econometric or statistical concepts, groups the expressions that refer to the same concept, and writes a short definition of each concept as the paper uses it. The definitions are converted into embedding vectors, and explicit similarity rules use them, together with the provisional standardized names, to align the groups across papers into corpus-level concept classes with standardized labels. Cross-paper comparisons are conducted according to predefined rules rather than direct LLM judgments. Each concept class retains the expressions assigned to it, together with their original definitions, allowing the resulting classifications to be traced back to the source texts. The output is a document--concept matrix. The second stage estimates research topics from this matrix with the biterm topic model \citep[BTM;][]{yan2013biterm}, a probabilistic topic model designed for short texts that learns topics from pairs of co-occurring concepts. Each topic is a probability distribution over concept classes, and each paper receives topic weights through an explicit probabilistic rule, so the weights can be averaged over years and compared across journals.

This division of labor is crucial for our task. Recent work uses LLMs to generate topic taxonomies and assign documents to topics directly from raw text \citep{phametal2024,doietal2024}, or to distill extracted items into higher-level concepts that serve as themes \citep{lametal2024}; earlier neural approaches combine word embeddings with topic distributions \citep{diengetal2020topic}. We take a different path because plausible topic outputs alone do not establish a well-defined procedure for constructing concepts and estimating topics for comparing scientific knowledge across papers, publication years, and journals. Direct LLM topic assignment leaves the substantive target, concept boundaries, topic granularity, topic taxonomy, and document assignment rule jointly implicit in a single prompt-conditioned step, so these components are difficult to inspect or validate separately. Distilling items into higher-level concepts groups items that are semantically similar, whereas a research topic combines complementary concepts in different roles: instrumental variables and the local average treatment effect are not similar concepts, yet together they define a topic. Which combinations recur often enough to form topics, and how strongly each paper belongs to each topic, are properties of corpus-wide co-occurrence rather than of any single text. We therefore specify the scientific objects of interest beforehand, separating reusable concepts from the research topics formed by their co-occurrence and designing each stage of the procedure around its object. The LLM is used where reading in context is essential, namely in deciding what an expression means and whether two expressions mean the same thing, and topic recovery is left to a statistical model whose estimates can be traced to observed co-occurrence counts. This separation keeps a clear correspondence between the substantive target, the document–concept matrix, and topic recovery, so that concept construction, topic estimation, and the resulting historical trends can each be traced and examined through sensitivity analysis. Table~\ref{tab:approach-comparison} summarizes how this design differs from existing approaches in the literature.

\begin{table}[htbp]
\centering
\small
\hyphenpenalty=10000
\begin{minipage}{\textwidth}
\end{minipage}
\caption{How the concept-based approach differs from existing topic-modeling approaches}
\label{tab:approach-comparison}
\begin{tabularx}{\textwidth}{@{}P{0.21\textwidth}YYY@{}}
\toprule
Approach & What is counted & Alternative names for one concept & Document--topic weights \\
\midrule
Word-count models (LSI, pLSI, LDA, Topic-SCORE) & Words & Separate features & Estimated from a statistical model \\
\addlinespace
Phrase models (bigrams, topical $n$-grams) & Words and selected phrases & Separate features & Estimated from a statistical model \\
\addlinespace
Embedding topic models & Words, each with a fixed embedding vector & Similar words have nearby vectors but remain separate features & Estimated from a statistical model \\
\addlinespace
Direct LLM topic generation & Nothing is counted; the LLM reads each document & Resolved implicitly within the prompt & Assigned by the LLM \\
\addlinespace
This paper & Concept classes built from definitions written in context & Merged before estimation; each class lists its member expressions & Estimated from a statistical model (BTM) \\
\bottomrule
\end{tabularx}

\smallskip
\begin{minipage}{\textwidth}
\footnotesize\raggedright
\textit{Notes:} ``Separate features'' means that word-count models, for example, counts \texttt{score} and \texttt{lagrang} separately even when ``score test'' and ``Lagrange multiplier test'' refer to the same test. Likewise, phrase models count the two names as separate features when both are retained as phrases. Representative references are \citet{deerwesteretal1990indexing} for LSI, \citet{hofmann1999probabilistic} for pLSI, \citet{blei2003latent} for LDA, \citet{kewang2024svd} for Topic-SCORE, \citet{wallach2006topic} and \citet{wangetal2007topical} for phrase models, \citet{diengetal2020topic} for embedding topic models, and \citet{phametal2024} and \citet{doietal2024} for LLM topic generation.
\end{minipage}
\end{table}

From 30,931 records published in thirteen economics journals between 1980 and 2020, we select 8,995 papers that contribute to econometric theory or methods.
We extract concepts from their titles and abstracts, using recovered contribution paragraphs for the 263 papers without a usable abstract. The topic model uses the 8,911 papers with at least one retained concept class, including 260 with recovered paragraphs.
We describe broad research areas with a fifteen-topic model and finer research directions with a separately estimated forty-topic model.
No list of methods is fixed in advance: the topics come from how concepts co-occur, and we label them afterward from their most distinctive concepts and representative papers.

We find that econometric research moved through three overlapping waves.
In the early 1980s, linear regression and the analysis of production, demand, and efficiency were the two leading topics; both later lost prominence. 
Time-series topics (cointegration and VAR, unit roots and structural breaks, and conditional volatility and long memory) expanded through the 1980s and 1990s and peaked between 1997 and 2004.
After 2000, growth shifted to treatment-effect identification, robust inference, panel data and spatial models, and high-frequency financial econometrics.
By the end of the sample, treatment-effect identification was the leading broad topic.
The top-five general-interest journals made several of these moves earlier; in these journals, treatment-effect identification took off in the mid-1990s.
In the smoothed series, its first year as the largest topic is 1999 in the top five and 2013 across all thirteen journals.

Late in the sample, the top-five journals also specialize in structural methods: in 2020, microeconometrics for production, demand, and efficiency is about 4.2 times as prevalent among their methodological papers as in the full sample, and structural discrete choice is about 2.1 times.

The finer model shows that stable aggregates can hide large reallocations.
Time-series forecasting holds a weight of about 8 percent at both ends of the sample, while 
the weight on the associated fine topic High-Dimensional Factor Models rises 
from 0.8 to 3.8 percent and seasonal adjustment recedes.
Bayesian inference and computation also remained constant, at about 5 percent, as simulation-based inference expands and traditional Bayesian inference declines.
Nonparametric identification grows from about 1.5 to 6.2 percent after 2000 and shares papers with treatment-effect, structural discrete-choice, and semiparametric research, linking agendas that the broad topics keep apart.
These patterns hold up under several checks.
All fifteen broad topics are recovered in each of the nine next-best fits, and 26 of the 40 finer topics meet the same criterion, including all finer topics discussed in this introduction; a spectral estimator, Topic-SCORE \citep{kewang2024svd}, recovers similar topics and long-run trends on the papers to which it assigns weights; repeated LLM runs agree closely, and agreement remains substantial across model families; and the annual topic profiles change little when the order in which concept names are clustered is perturbed, retaining nearly the same set of names and grouping some differently.
We use near-anchors as a diagnostic of whether the fitted topics have concepts or stems of their own. For the 15-topic models fitted to the same papers, we count concepts and stems that occur in at least five papers and have exclusivity above 95 percent. All fifteen concept topics have at least two near-anchors. Under the same diagnostic settings, only one of the fifteen word topics has at least two. In several word topics, the most distinctive stems point to an application area or to acknowledgments and give little indication of the econometric question (Online Appendix Section~\ref{app:word-btm-baseline}).

The paper makes two contributions.
The first is methodological: a way to identify scientific concepts in text and align them across papers before estimating topics, so that papers written with different terminology are compared through a common and auditable vocabulary, combined with a standard short-text topic model that recovers research agendas as combinations of concepts.
Because the LLM works only within each paper and every cross-paper decision is an explicit rule, the concept vocabulary can be audited. 
We show that, conditional on the two concepts being distinct, the biterm model has the form of our pooled mixture, and we give conditions for topic identification when each research agenda has a few concepts of its own (Proposition~\ref{prop:btm}). 
The reported prevalences estimate a linear transformation of the model prevalences, with a matrix that can be estimated from the fit (Proposition~\ref{prop:prev}).
Nothing in the framework is specific to econometrics; it applies to any field in which the same ideas travel under many names.
The second is substantive: a systematic, quantitative account of four decades of econometric research and how the top-five journals differ from the field journals: three overlapping waves of research, earlier moves, and a growing specialization in structural methods in the top-five journals, along with large reallocations inside broad topics whose overall weight barely changes.
It complements participants' surveys \citep{atheyimbens2017state,stockwatson2017twenty} and studies of fields, styles, and methods in economics \citep{angristetal2017economic,panhanssingleton2017empirical,currieetal2020technology}.

Section~\ref{sec:methods} presents the two-stage framework.
Section~\ref{sec:results} describes the corpus, reports the recovered concepts and topics, and documents shifts in research emphasis over time, across journals, and within broad topics.
Section~\ref{sec:conclusion} concludes.
Appendix~\ref{app:proofs} proves Propositions~\ref{prop:btm} and~\ref{prop:prev}. The Supplemental Appendix documents sample construction, estimation, robustness, and sampling uncertainty. The \hyperref[oa:start]{Online Appendix} gives the model benchmarks, additional empirical comparisons, topic profiles, and prompts.

\section{Methodology}\label{sec:methods}

This section describes our five-step LLM-based procedure for constructing corpus-level concept classes and explains how the resulting document--concept matrix is used for topic recovery. We observe a corpus of $D$ papers.
Paper $d\in\{1,\ldots,D\}$ is represented by its research text $X_d$, which is its abstract or, when no abstract is available, paragraphs recovered from the article that describe its contribution; the LLM also sees the paper's title.
Our goal is to recover research topics from these texts.
Before describing the procedure, we specify what it aims to approximate: two levels of latent scientific objects, reusable \emph{scientific concepts} and problem-oriented \emph{research topics}.
We then explain how concepts are constructed from text (Section~\ref{sec:ConceptConstruction}) and how topics are recovered from concepts (Section~\ref{sec:recovery}).

\emph{Latent concepts.}
As discussed in Section~\ref{sec:introduction}, the boundary of a scientific concept depends on \emph{concept granularity}, that is, on how finely related methodological ideas are distinguished for a given analytical purpose \citep{hjorland2002domain,hjorland2017classification}.
At a coarse granularity, ``individual fixed effects'' and ``time fixed effects'' belong to the broader concept of fixed effects, and the ATE, ATT, LATE, and CATE fall under the superordinate concept of treatment-effect estimands; at a finer granularity, they are separate concepts.
For a granularity $\lambda$ suited to the research purpose, let $\mathcal{C}_\lambda^\star$ be the set of latent scientific concepts, common to all papers and publication years; each concept is defined by a shared scientific meaning at this granularity.
Following the distinction between a concept and its linguistic designation \citep{iso1087,dahlberg1992knowledge}, let $f_\lambda^\star(u_{di},X_d)\in\mathcal{C}_\lambda^\star$ be the concept to which the concept-bearing expression $u_{di}$ refers when read in its context $X_d$. For example, $f_\lambda^\star$ maps ``exogenous or unconfounded'' and ``independent of the potential outcomes given covariates'' in \citet{hiranoimbensridder2003} to the same concept, unconfoundedness.
Concepts are reusable units: expressions with the same scientific meaning at granularity $\lambda$ belong to the same concept regardless of the paper or publication year in which they occur, while the context determines what a given expression means.
Our five-step procedure aims to approximate these cross-paper assignments from the observed research texts.

 \emph{Latent topics.} At the second level, research topics are defined on top of concepts. Because a research problem is rarely defined by one concept, the natural unit is a \emph{configuration}: a finite set of distinct concepts that play complementary methodological roles, such as specifying a model, an estimand, an identifying assumption, and an estimation method. Let $\mathcal{B}(\mathcal{C}_\lambda^\star)=\{B\subseteq\mathcal{C}_\lambda^\star:|B|\ge1\}$ be the collection of configurations. A latent research topic $\tau\in\mathcal{T}_\lambda^\star$ is a probability distribution $P_\tau^\star$ over $\mathcal{B}(\mathcal{C}_\lambda^\star)$. Paper $d$ has topic weights $\theta_d^\star=(\theta_{d\tau}^\star)_{\tau\in\mathcal{T}_\lambda^\star}$ in the probability simplex, and the $s$th configuration $B_{ds}^\star$ formed from the concepts in paper $d$ is drawn from the document-level mixture $$ B_{ds}^\star|\theta_d^\star\;\sim\;\sum\nolimits_{\tau\in\mathcal{T}_\lambda^\star}\theta_{d\tau}^\star P_\tau^\star . $$ Since every topic is a distribution over subsets of the same concept set, a concept can take part in several topics, and its problem-specific inferential role in topic $\tau$ is captured by the other concepts with which it appears in configurations drawn from $P_\tau^\star$.
For example, instrumental variables appear in $\{$instrumental variables, potential outcomes, local average treatment effect$\}$ in treatment effect research and in $\{$instrumental variables, weak instruments, Anderson--Rubin test$\}$ in research on weak identification (Section~\ref{sec:introduction}). 

At granularity $\lambda$, the objects $\bigl(\mathcal{C}_\lambda^\star,\,f_\lambda^\star,\,\mathcal{T}_\lambda^\star,\,\{P_\tau^\star\}_{\tau\in\mathcal{T}_\lambda^\star}\bigr)$ jointly specify the targets of the analysis. The map $f_\lambda^\star$ is the direct target of concept construction, and the topics $\mathcal{T}_\lambda^\star$ with their distributions $P_\tau^\star$ are the targets of topic estimation.

\emph{From latent objects to estimates.} The topic estimates, and their comparisons over time and across journals, are therefore conditional on how closely the constructed concept classes approximate $f_\lambda^\star$. Word counts split multiword expressions into separate words. Phrase counts can preserve these expressions, but counting synonyms and abbreviations in separate columns, fragmenting the frequency and co-occurrence evidence for a single concept. A good construction avoids two kinds of error: \emph{splitting} one latent concept across several constructed classes, which leaves part of the fragmentation in place, and \emph{merging} distinct concepts into one class, which creates spurious co-occurrences. Ours is designed to remove the splits caused by alternative wording while keeping apart the concepts that the chosen granularity distinguishes. We address the resulting challenges of concept construction and topic recovery as four sequential problems. First, identifying concept-bearing expressions and alternative designations within a paper requires reading them in context; Step~1 (\emph{Extraction}) identifies these expressions and forms within-paper expression groups. Second, comparison across papers requires a representation of each group's contextual meaning; Step~2 (\emph{Description}) writes and encodes a context-informed definition for each group. Third, aligning concepts across papers requires consolidating these representations into a common set of corpus-level concept classes; Steps~3--5 (\emph{Aggregation}, \emph{Alignment}, and \emph{Canonicalization}) pool the representations by name, align provisional names across papers, assign representative labels, and form the document--concept matrix. Fourth, concept occurrences are sparse in short research texts, which complicates the recovery of recurring topics; Section~\ref{sec:recovery} addresses this problem through corpus-level topic estimation.

Three principles guide the design.
First, align names by meaning. We pool definition vectors under each normalized provisional name, then compare the resulting vectors to align different names across papers.
Second, keep the LLM local: it reads one paper at a time, and all cross-paper decisions are made by explicit similarity rules, so each concept class can be traced to its member expressions and definitions.
Third, estimate topics statistically: a probabilistic model turns concept co-occurrence into topic distributions and paper-level weights with a clear interpretation and an identified target (Proposition~\ref{prop:btm}), which can then be aggregated over years and journals.

\subsection{Concept extraction and alignment}\label{sec:ConceptConstruction}

\begin{figure}[!ht]
     \centering
 \includegraphics[width=\linewidth,height=0.78\textheight,keepaspectratio]{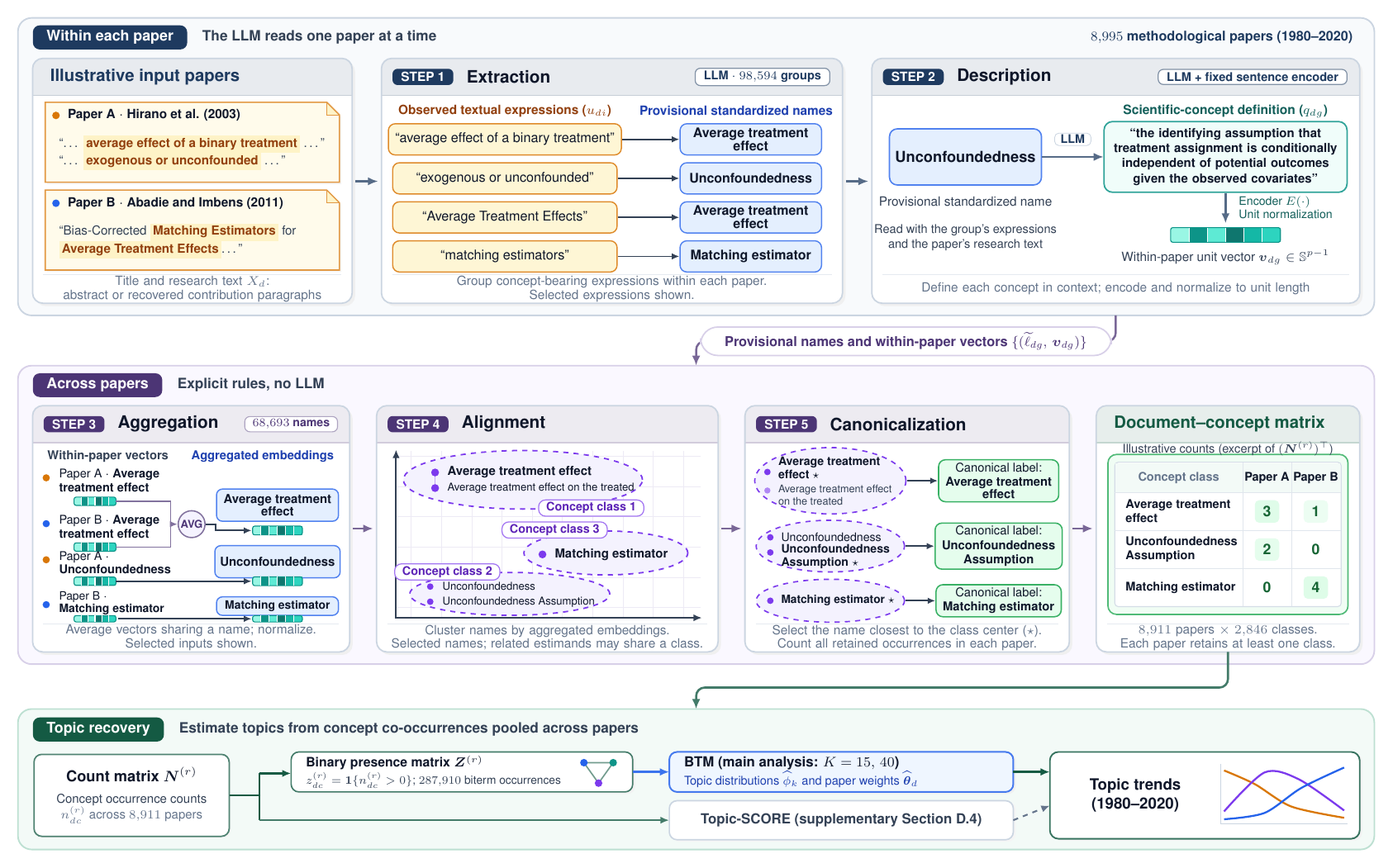}
     \caption{Concept construction and topic recovery.
Steps~1--2 process one paper at a time: the LLM groups expressions by concept and defines each group in context; a fixed sentence encoder embeds each definition.
Steps~3--5 use explicit rules to align names across papers, label concept classes, and count occurrences.
Of 8,995 input papers, 8,911 contain at least one of the 2,846 retained classes.
Papers~A and~B are \citet{hiranoimbensridder2003} and \citet{imbens2011bias}, respectively. In Paper~A, two expressions contribute to the count for \emph{Unconfoundedness Assumption}.
The biterm topic model uses the binary presence matrix $\boldsymbol{Z}^{(r)}$; Topic-SCORE uses the count matrix $\boldsymbol{N}^{(r)}$ (supplementary Section~\ref{app:topicscore-comparison}).
The trend curves are illustrative.}
     \label{fig:concept-workflow}
 \end{figure}

Neither the granularity $\lambda$ nor the concept set $\mathcal{C}_\lambda^\star$ is observed, so we construct an observable \emph{concept representation} of the corpus.
Let $r$ denote the \emph{specification of the pipeline}: the prompts, models, grouping and alignment rules, similarity thresholds, and processing order used in the five steps.
The thresholds are the operational counterpart of the granularity $\lambda$; higher thresholds produce finer classes.
Under specification $r$, the procedure defines the map
$$
M_r: X_{1:D}\longmapsto\bigl(\mathcal{C}_r,\boldsymbol{N}^{(r)}\bigr),
$$
where $\mathcal{C}_r=\{1,\ldots,C_r\}$ indexes the constructed corpus-level concept classes, each collecting the expressions inferred to refer to one concept, and $\boldsymbol{N}^{(r)}=(n_{dc}^{(r)})$ is the $D\times C_r$ document--concept count matrix.
The map is completed before any topic model is fitted, so all topic estimates in Section~\ref{sec:recovery} are conditional on $r$.
The LLM is used only in Steps~1 and~2, where it reads one paper at a time; Steps~3--5 operate on embedding vectors with deterministic rules.
Figure~\ref{fig:concept-workflow} gives an overview of our five-step procedure.

\subsubsection{Extraction}

{\flexiblelines
\emph{Step~1 identifies concept-bearing expressions in each paper and groups those that refer to the same concept, a first approximation to the assignments $f_\lambda^\star$.}
The LLM extracts complete expressions $u_{di}$, of one or more consecutive words, that refer to econometric or statistical theory or methodology: models, methods, and procedures, together with their assumptions and statistical properties.
Because a paper may express one concept in several ways, so that $f_\lambda^\star(u_{di},X_d)=f_\lambda^\star(u_{di'},X_d)$ for distinct expressions $u_{di}\neq u_{di'}$, the LLM also groups the expressions it judges to share a referent into $G_d$ \emph{within-paper expression groups}.
For each group $g=1,\ldots,G_d$, Step~1 returns the pair $(U_{dg},\widetilde{\ell}_{dg})$, where $U_{dg}$ is the set of retained occurrences $u_{di}$ in the group and $\widetilde{\ell}_{dg}$ is a full-form \emph{provisional standardized name}, chosen after resolving abbreviations and phrases in context.
A review pass checks the groups against the source text.
We use OpenAI's \texttt{gpt-5.6-luna} for extraction and review (supplementary Section~\ref{app:research-text-expression-groups}).
\par}

We illustrate the steps with \citet{hiranoimbensridder2003}, our running example throughout this section and in Figure~\ref{fig:concept-workflow}.
In this paper, the occurrences ``Average Treatment Effects,'' ``average effect of a binary treatment,'' and ``average treatment effect'' form the group $U_{d1}$, with $\widetilde{\ell}_{d1}=$ \emph{Average treatment effect}, and ``exogenous or unconfounded'' and ``independent of the potential outcomes given covariates'' form $U_{d2}$, with $\widetilde{\ell}_{d2}=$ \emph{Unconfoundedness}.
Other groups include \emph{Potential outcomes}, \emph{Propensity score}, \emph{Propensity-score adjustment}, \emph{Inverse propensity score weighted estimator}, \emph{Empirical likelihood estimator}, and \emph{Efficient estimation}.
Every occurrence is kept, because each one later adds to the count $n_{dc}^{(r)}$ of the concept class $c$ to which its group is assigned (Step~5); here $|U_{d1}|=3$.
The names are provisional because two papers $d\neq d'$ may name the same concept differently, $\widetilde{\ell}_{dg}\neq\widetilde{\ell}_{d'g'}$, such as \emph{Unconfoundedness} here and \emph{Unconfoundedness Assumption} elsewhere; Steps~3--5 reconcile them.
Together with $X_d$, the pairs $\{(U_{dg},\widetilde{\ell}_{dg})\}_{g=1}^{G_d}$ are the input to Step~2.

\subsubsection{Description}

\emph{Step~2 represents the contextual meaning of each within-paper expression group. These representations allow us to assess whether groups from different papers refer to the same latent concept under $f_\lambda^\star$.}
Following the logic of entity linking, in which short context-based descriptions help match mentions to entities \citep{gupta2017entity,wu2020scalable}, the LLM receives the research text $X_d$, the provisional name $\widetilde{\ell}_{dg}$, and the occurrences $U_{dg}$, and writes a one-sentence definition $q_{dg}$ of the concept as it is used in paper $d$.
A fixed sentence encoder $E$ (OpenAI's \texttt{text-embedding-3-small}) maps the definition into $\mathbb{R}^p$, and we normalize the result to unit length $\boldsymbol{v}_{dg}= \|E(q_{dg})\|_2^{-1}E(q_{dg})\in\mathbb{S}^{p-1}$,
so that inner products of these vectors are cosine similarities.
Each $\boldsymbol{v}_{dg}$ thus represents the concept's meaning in the context of paper $d$, on a common scale for averaging and comparison.
Comparing definitions rather than names lets the procedure recognize differently worded expressions as the same concept.
For the group $U_{d2}$ of \citet{hiranoimbensridder2003}, with $\widetilde{\ell}_{d2}=$ \emph{Unconfoundedness}, the definition $q_{d2}$ reads ``the identifying assumption that treatment assignment is conditionally independent of potential outcomes given the observed covariates,'' and $E$ maps it to the unit vector $\boldsymbol{v}_{d2}$.
Across all papers, Step~2 returns the pairs $(\widetilde{\ell}_{dg},\boldsymbol{v}_{dg})$, which are the input to Step~3.

\subsubsection{Aggregation}

\emph{Step~3 constructs a corpus-level vector for each distinct provisional name $\ell$ by pooling the definitions of the groups that share it.}
Each definition $q_{dg}$ is written from a single paper's research text, so its vector $\boldsymbol{v}_{dg}$ reflects both the meaning of the named concept and the setting of paper $d$, including the companion concepts it is used with.
Because Step~1 standardizes names to their full form, we adopt the working premise that groups with the same provisional name, after normalizing capitalization, whitespace, and hyphenation, refer to the same latent concept at the target granularity.
Under this premise, the unit of representation moves from within-paper groups $(d,g)$ to provisional names $\ell$.
Let $\mathcal{G}_\ell=\{(d,g):\widetilde{\ell}_{dg}=\ell\}$ be the groups with provisional name $\ell$, and let
$$
\overline{\boldsymbol{v}}_\ell= |\mathcal{G}_\ell|^{-1}\sum\nolimits_{(d,g)\in\mathcal{G}_\ell}\boldsymbol{v}_{dg},~
\boldsymbol{v}_\ell^{\mathrm{agg}}=\|\overline{\boldsymbol{v}}_\ell\|_2^{-1}\overline{\boldsymbol{v}}_\ell.
$$
For $\ell=$ \emph{Average treatment effect}, $\mathcal{G}_\ell$ contains the group $(d,1)$ of \citet{hiranoimbensridder2003} and groups from other papers.
Their definitions share the core meaning of a population mean difference in potential outcomes, but each also reflects the companion concepts of its paper: exogenous treatment assignment in \citet{hiranoimbensridder2003}, matching estimators in \citet{imbens2011bias}, and Neyman-orthogonal moments with cross-fitting in \citet{chernozhukov2018double}.
Averaging the vectors in $\mathcal{G}_\ell$ dampens these paper-specific details, and the resulting vectors $\boldsymbol{v}_\ell^{\mathrm{agg}}$, one for each of the $68,693$ distinct provisional names, are the input to Step~4.

\subsubsection{Alignment}

\emph{Step~4 clusters provisional names into corpus-level concept classes.}
Each name $\ell$ is represented by its aggregated vector $\boldsymbol{v}_\ell^{\mathrm{agg}}$, and similarity is measured by the cosine, the inner product of unit vectors.
The number of classes is not known in advance, and with 68,693 names we want a rule that is transparent and does not depend on random initialization.
We use a two-threshold adaptation of the sequential leader algorithm described by \citet[Section~3.2]{hartigan1975clustering}:
\begin{enumerate}
\item \emph{Sequential assignment.} Names are processed in order of their first appearance in the corpus, alphabetically within a year. The first name starts a cluster. Each later name $\ell$ is compared with the current representative $\boldsymbol{m}_c$ of every existing cluster $c$ (supplementary Section~\ref{app:concept-alignment}); it joins $c^\ast=\arg\max_c\langle\boldsymbol{v}_\ell^{\mathrm{agg}},\boldsymbol{m}_c\rangle$ if $\langle\boldsymbol{v}_\ell^{\mathrm{agg}},\boldsymbol{m}_{c^\ast}\rangle\ge\eta_{\mathrm{join}}=0.80$, and otherwise starts a new cluster. A cluster's representative is updated, as a running normalized average, when its second through fifth members join, and is held fixed afterwards, so that a cluster depends neither on a single phrasing nor on a center that keeps drifting as the cluster grows.
\item \emph{Small-cluster merging.} Clusters with fewer than four names are merged, in order of first appearance, into the most similar cluster with at least four names if their similarity is at least $\eta_{\mathrm{merge}}=0.73$, and the receiving cluster's representative is updated. Small clusters that remain unmatched are dropped.
\end{enumerate}
The chronological order mirrors how methodological vocabulary accumulates: a new name either refers to a concept already in the literature or introduces a new one.
The thresholds are tuning parameters that govern granularity.
We calibrate them with the empirical distribution of cosine similarities between randomly drawn pairs of names, of which $0.80$ and $0.73$ are the $99.99$th and $99.95$th percentiles (supplementary Section~\ref{app:threshold-calibration}).
The high joining threshold guards against merging distinct concepts, but it leaves less common phrasings of established concepts in small clusters.
Discarding all small clusters would drop valid variants of established concepts, whereas lowering $\eta_{\mathrm{join}}$ from the outset would loosen every cluster; the merging stage avoids both.
The result is $C_r=2{,}846$ disjoint clusters $\mathcal{H}_1^{(r)},\ldots,\mathcal{H}_{C_r}^{(r)}$ that retain $54,326$ of the $68,693$ names (supplementary Section~\ref{app:concept-alignment} gives the details).
Each cluster defines one concept class $c\in\mathcal{C}_r$, intended to approximate a latent concept at the target granularity; together, the clusters extend the within-paper grouping of Step~1 to a corpus-level partition that approximates the cross-paper assignments $f_\lambda^\star$.

Because representatives are updated as names arrive, changing the processing order defines an alternative specification $r'$ and can alter the partition $\mathcal{C}_{r'}$.
Supplementary Section~\ref{app:clustering-order-sensitivity} reorders the names within years, across all years, and in the merging stage, ten times each, and examines both the retained names and the downstream topic trends.
The retained-name sets overlap strongly with the baseline, with Jaccard indices between 0.92 and 0.96. After rebuilding the document–concept matrix and refitting the topic model for each of the thirty alternative orderings, the annual profiles of the fifteen broad topics also agree closely on average. Across the three reordering conditions, the mean correlations with the baseline range from $0.93$ to $0.97$.

In the running example, the names \emph{Average treatment effect}, \emph{Potential outcomes}, \emph{Propensity score}, \emph{Inverse propensity score weighted estimator}, and \emph{Efficient estimation} join clusters of the same name, and $\widetilde{\ell}_{d2}=$ \emph{Unconfoundedness} joins the cluster labeled \emph{Unconfoundedness Assumption} (labels are chosen in Step~5). The \emph{Average treatment effect} cluster $\mathcal{H}_c^{(r)}$ collects 37 provisional names. Some are alternative designations of one estimand, such as \emph{Local average treatment effect} and \emph{Average causal effect for the subpopulation of compliers}; others are distinct estimands, such as the ATE, ATT, LATE, and CATE. Under specification $r$, alternative designations and related fine-grained variants can thus share one class, which approximates a latent concept at the level of distinction set by the similarity thresholds. The algorithm selects \emph{Average treatment effect} as the canonical label for this broader class of treatment-effect estimands; the individual estimands remain distinct statistical targets. Our aim is to map field-wide research topics rather than subtopics of treatment-effect estimation, and in Section~\ref{sec:recovery} the problem to which class $c$ contributes in a given paper is identified by the other classes $c'\in\mathcal{C}_r$ that co-occur with it.

\subsubsection{Canonicalization}

\emph{Step~5 labels each class and builds the document--concept matrix.}
Taking the clusters $\mathcal{H}_c^{(r)}$ and the aggregated vectors of their member names from Step~4, we define the semantic center of class $c$ and its canonical label as
$$
\boldsymbol{\mu}_c= |\mathcal{H}_c^{(r)}|^{-1}\sum\nolimits_{\ell\in\mathcal{H}_c^{(r)}}\boldsymbol{v}_\ell^{\mathrm{agg}},~
\ell_c=\operatorname*{arg\,max}\nolimits_{\ell\in\mathcal{H}_c^{(r)}}\langle\boldsymbol{v}_\ell^{\mathrm{agg}},\boldsymbol{\mu}_c\rangle,
$$
so $\ell_c$ is the member name whose vector has the highest cosine similarity with the center.
Since the clusters partition the retained names, the labels $\ell_1,\ldots,\ell_{C_r}$ are distinct.
The label is an interpretable anchor used for indexing and presentation; the class itself is interpreted through its member definitions and vectors, with $\boldsymbol{\mu}_c$ as a numerical summary.
For the treatment-effect cluster, $\boldsymbol{\mu}_c$ averages 37 member vectors, which reduces the influence of details specific to individual variants and captures the meaning they share, and $\ell_c=$ \emph{Average treatment effect}.

Projecting each paper onto the classes completes the map $M_r$. The count of class $c$ in paper $d$ is the number of retained occurrences whose group name belongs to the class, $n_{dc}^{(r)}=\sum\nolimits_{g=1}^{G_d}\mathbf{1}\{\widetilde{\ell}_{dg}\in\mathcal{H}_c^{(r)}\}\,|U_{dg}|$. When the text spreads occurrences of one concept across distinct expressions, so that $f_\lambda^\star(u_{di},X_d)=f_\lambda^\star(u_{d'i'},X_{d'})$ with $u_{di}\neq u_{d'i'}$, all of them are counted in the same column $c$ as long as their groups' names belong to $\mathcal{H}_c^{(r)}$. In \citet{hiranoimbensridder2003}, the group $g=1$ adds $|U_{d1}|=3$ to $n_{dc}^{(r)}$ for the \emph{Average treatment effect} class $c$, and the paper's row of $\boldsymbol{N}^{(r)}$ has ten nonzero entries. The matrix $\boldsymbol{N}^{(r)}$ records concept occurrences in a fixed vocabulary for all papers and years and is the input to topic recovery.

\subsection{Concept-based recovery of research topics}\label{sec:recovery}

Topic recovery starts from the concept representation $(\mathcal{C}_r,\boldsymbol{N}^{(r)})$ and addresses the fourth problem identified above: recovering recurring research topics, and their prevalence over time, from sparse concept co-occurrences in short texts.
Topic models usually weight features within documents by raw counts such as $n_{dc}^{(r)}$.
In short research texts, however, repeated mentions of the same concept can reflect stylistic variation rather than differences in research focus, so we work with presence indicators, $z_{dc}^{(r)}=\mathbf{1}\{n_{dc}^{(r)}>0\},~ d\in\{1,\ldots,D\},\; c\in\mathcal{C}_r$, 
collected in the binary matrix $\boldsymbol{Z}^{(r)}$.
An entry $z_{dc}^{(r)}=1$ records that class $c$, which represents a common scientific meaning across papers and years, is present in paper $d$.
Fix $r$ and the number of topics $K$.
All quantities below depend on $(r,K)$; we suppress this dependence to lighten notation.

\emph{Model.}
We characterize research topics through recurring patterns of co-occurrence among the concept classes recorded in $\boldsymbol{Z}^{(r)}$. On these classes, the latent topic model of Section~\ref{sec:methods} becomes the following. Topic $k\in\{1,\ldots,K\}$ is a distribution $P_k$ over configurations $B\in\mathcal{B}(\mathcal{C}_r)$, paper $d$ has weights $\theta_d=(\theta_{d1},\ldots,\theta_{dK})$ in the probability simplex, and each configuration $B_{ds}$ of paper $d$ satisfies
\begin{equation}\label{eq:topic-mixture}
\Pr(B_{ds}=B| d)=\sum\nolimits_{k=1}^{K}\theta_{dk}P_k(B).
\end{equation}
The topic distributions describe recurring combinations of concepts, and the paper weights describe how each paper combines the topics.
Because the topics are defined over concept classes, the distinctions they can draw are those retained in the constructed concept representation.

\emph{Pairs and pooling.} Research texts are short, and the median paper has seven active classes, so estimation has to borrow strength across papers. We therefore adopt a pooled, pairwise version of~\eqref{eq:topic-mixture}, the biterm topic model \citep{yan2013biterm}, which was designed for short texts. BTM takes the configurations to be \emph{biterms}, unordered pairs $B=\{c_1,c_2\}$ of distinct classes active in the same paper ($z_{dc_1}^{(r)}=z_{dc_2}^{(r)}=1$, $c_1\neq c_2$), and pools them across papers. A paper with $m_d=\sum_{c}z_{dc}^{(r)}$ active classes contributes $\binom{m_d}{2}$ biterms, a share $w_d=\binom{m_d}{2}/M$ of the $M=\sum_d\binom{m_d}{2}$ pooled biterms. By~\eqref{eq:topic-mixture}, the pooled biterm distribution is again a mixture of the same topic distributions: \begin{equation}\label{eq:pooled-topic-mixture} \sum\nolimits_{d=1}^{D}w_d\Pr(B_{ds}=B| d)=\sum\nolimits_{k=1}^{K}\tilde\theta_kP_k(B),~ \tilde\theta_k=\sum\nolimits_{d=1}^{D}w_d\theta_{dk}. \end{equation} Pooling therefore leaves the topic distributions $P_k$ unchanged: heterogeneity in the paper weights $\theta_d$ affects only the mixing weights $\tilde\theta_k$, so the whole corpus informs each topic without restricting how individual papers combine topics. Because $w_d$ grows with $\binom{m_d}{2}$, $\tilde\theta_k$ gives more weight to papers with many concepts; the prevalence measures of Section~\ref{subsec:empirical-results} instead weight papers equally. Pairs are also the smallest pooled configurations that can identify the topics: pooled single-concept frequencies give one distribution over classes, which many decompositions into $K$ topics fit, whereas pooled pairs identify product-kernel topics under the anchor condition of Proposition~\ref{prop:btm}(b) below.

\emph{Estimation.} BTM parameterizes the pairwise topics by a product kernel: each topic $k$ has a distribution $\phi_k$ over concept classes, the two classes of a biterm are drawn independently from $\phi_k$, and an ordered pair of classes has probability \begin{equation}\label{eq:btm-kernel} P(c_1,c_2)=\sum\nolimits_{k=1}^{K}\bar\theta_k\,\phi_k(c_1)\phi_k(c_2), \end{equation} so that an unordered biterm $\{c_1,c_2\}$ has probability $2P(c_1,c_2)$, a constant factor that does not affect estimation. Let $n_{uv}=\sum_{d}z_{du}^{(r)}z_{dv}^{(r)}$ be the number of papers in which classes $u$ and $v$ co-occur, so that $\sum_{u<v}n_{uv}=M$. We estimate $\{\bar\theta_k,\phi_k\}_{k=1}^{K}$ by EM applied to the pairwise pseudo-likelihood $\sum_{u<v}n_{uv}\log P(u,v)$; the additive smoothing in the M-step makes the estimates posterior modes under symmetric Dirichlet priors (supplementary Section~\ref{app:btm-estimation}). The criterion treats the $\binom{m_d}{2}$ biterms of a paper as separate observations even though they share concepts, so it is a pairwise composite likelihood \citep{lindsay1988composite,varinetal2011overview} whose independent units are papers, not biterms. Because the kernel does not restrict the two classes of a biterm to be distinct, we interpret the fit, apart from the small smoothing constants, as a quasi-maximum likelihood estimator in the sense of \citet{white1982maximum}: it targets the product-kernel mixture, viewed as a distribution on pairs that may repeat a class, closest in Kullback--Leibler divergence to the pooled biterm distribution in~\eqref{eq:pooled-topic-mixture}.  The topic posterior of a biterm, $\widehat{P}(k\mid c_1,c_2)=\widehat{\bar\theta}_k\widehat\phi_k(c_1)\widehat\phi_k(c_2)\{\sum_{j=1}^{K}\widehat{\bar\theta}_j\widehat\phi_j(c_1)\widehat\phi_j(c_2)\}^{-1}$, on which the paper-level weights are based, is the same whether or not \eqref{eq:btm-kernel} is renormalized.

\emph{What the fitted kernel identifies.}
To make the target of BTM precise, first write $\Phi=(\phi_1,\ldots,\phi_K)$, let $\psi_k=\sum_c\phi_k(c)^2$ be the concentration of topic $k$, and let $\nu=1-\sum_k\bar\theta_k\psi_k$ be the probability that the kernel~\eqref{eq:btm-kernel} draws two distinct classes.
Call a class $c$ an \emph{anchor concept} of topic $k$ if $\phi_k(c)>0$ and $\phi_j(c)=0$ for every $j\neq k$.

\begin{proposition}\label{prop:btm}
{\flexiblelines
(a) Suppose that $\psi_k<1$ for every $k$. Conditional on $c_1\neq c_2$, the unordered pair drawn from~\eqref{eq:btm-kernel} has distribution $\sum_{k=1}^{K}\tilde\theta_k\tilde P_k$, where $\tilde P_k(\{u,v\})=2\phi_k(u)\phi_k(v)/(1-\psi_k)$ is the distribution of two independent draws from $\phi_k$ conditional on their being distinct, and $\tilde\theta_k=\bar\theta_k(1-\psi_k)/\nu$. Thus~\eqref{eq:btm-kernel}, restricted to distinct pairs, is model~\eqref{eq:pooled-topic-mixture} with topics $P_k=\tilde P_k$ and pooled weights $\tilde\theta_k$. Both parametrizations give the same biterm posteriors, and the pairwise composite log likelihood of the pooled biterms under this model is $L+M\log 2-M\log\nu$, where $L=\sum_{u<v}n_{uv}\log P(u,v)$ is the criterion that BTM maximizes, apart from smoothing.
\par}

(b) Suppose further that $\bar\theta_k>0$ for every $k$ and that every topic has at least two anchor concepts and gives positive probability to at least three classes. If another parameter value $(\bar\theta^\ast,\Phi^\ast)$ with at most $K$ topics, all with positive weight, induces the same distribution of a pooled biterm, then it has exactly $K$ topics and $(\bar\theta^\ast,\Phi^\ast)=(\bar\theta,\Phi)$ up to a relabeling of the topics.
\end{proposition}

In Proposition \ref{prop:btm}, Part (a) links model~\eqref{eq:pooled-topic-mixture} to the kernel that BTM fits. The topics are the product-kernel distributions restricted to distinct pairs, and the biterm posteriors, and with them the paper weights below, do not depend on the parametrization. The weights $\tilde\theta_k$ are the kernel weights adjusted for the mass that each topic puts on repeated pairs; when the kernel reproduces the pooled biterm distribution, they are the pooled weights $\sum_dw_d\theta_{dk}$ of~\eqref{eq:pooled-topic-mixture}, which are unique under the conditions of~(b) because the $\tilde P_k$ are then linearly independent.
Part~(b) shows that pooled pairs identify the topics, and with them the pooled weights, when each research agenda has a few concepts that belong to it alone, in the way the Anderson--Rubin test belongs to research on weak identification.
Neither of the two extra conditions can simply be dropped (Appendix~\ref{app:proof-btm}), and anchor conditions of this type also identify the topics of the pLSI model that Topic-SCORE estimates \citep{aroraetal2012learning,kewang2024svd}.

Together, the two parts say what BTM estimates. If the pooled biterm distribution has the form in~(a), maximizing the composite log likelihood in~(a) targets $(\bar\theta,\Phi)$. BTM maximizes $L$ instead, and $L/M$ is that log likelihood per biterm minus $\log 2$ plus $\log\nu$, so BTM is pulled toward topics with less mass on repeated pairs.
The pull on topic $k$ is small when its concentration $\psi_k$ is small, and for a topic that shares no pair of classes with another topic it flattens $\phi_k$ without reversing the ranking of its concepts (supplementary Section~\ref{app:btm-estimation}). In our fits, the largest $\widehat\psi_k$ is 0.009778 at $K=15$ and 0.016961 at $K=40$.
Because the estimates are smoothed, no $\widehat\phi_k(c)$ is exactly zero, so we use the following empirical diagnostic. A concept class $c$ counts as a near-anchor for topic $k$ if it occurs in at least five distinct papers and $\widehat\phi_k(c)$ is at least 95 percent of $\sum_j\widehat\phi_j(c)$. At a minimum of five papers, all 15 broad topics have at least two near-anchors and 18 of the 40 fine topics have fewer than two. 
On the same 8,911 papers at $K=15$, the concept model yields 179 near-anchors and the word model yields 11. All 15 concept topics have at least two, compared with one of the 15 word topics. Raising the minimum to ten papers excludes 715 concept classes observed in five to nine papers from the diagnostic. Eleven concept topics still have at least two near-anchors. The count for word topics remains one, since every stem in the fitted vocabulary occurs in at least ten papers (Online Appendix Section~\ref{app:word-btm-baseline}).
At $K=40$, 18 topics have fewer than two near-anchors at the five-paper minimum. Seven of these are among the 14 topics that miss the stability criterion; the other 11 meet it (supplementary Section~\ref{app:btm-initialization-stability}).
The condition also ties the topic stage to concept construction. A missed merge splits a concept across classes but leaves its anchors in place, whereas a false merge of concepts from different research agendas can turn anchors into shared classes, which is one reason to keep the joining threshold of Step~4 high.

\emph{Paper-level topic weights.} Pooling removes the paper-specific weights $\theta_d$ from estimation.
After fitting, we construct paper-level weights from each paper's own biterms by averaging their fitted topic posteriors.
For a paper with at least two active classes, let $\mathcal{P}_d=\bigl\{\{c_1,c_2\}:c_1\neq c_2,\ z_{dc_1}^{(r)}=z_{dc_2}^{(r)}=1\bigr\}$ be its set of biterms, so that $|\mathcal{P}_d|=\binom{m_d}{2}$. Following \citet{yan2013biterm}, its weight on topic $k$ is the average topic posterior of its biterms, \begin{equation}\label{eq:doc-weights} \widehat{\theta}_{dk}=|\mathcal{P}_d|^{-1}\sum\nolimits_{\{c_1,c_2\}\in\mathcal{P}_d}\widehat{P}(k| c_1,c_2). \end{equation} Equivalently, $\widehat\theta_{dk}$ is the expected share of the paper's biterms that belong to topic $k$ when each biterm's topic has prior distribution $\widehat{\tilde\theta}$ and the topics are $\widehat{\tilde P}_k$: a biterm that is equally likely under all topics contributes $\widehat{\tilde\theta}$, and informative biterms move the weights toward their topics. The rule also has an exact interpretation in terms of~\eqref{eq:topic-mixture}. By Proposition~\ref{prop:btm}(a), \eqref{eq:doc-weights} is exactly one EM update of $\theta_d$ in the pairwise version of~\eqref{eq:topic-mixture} with topics $\widehat{\tilde P}_k$, started from the pooled weights $\widehat{\tilde\theta}$, and iterating to convergence would maximize the paper's pairwise composite likelihood. With a median of 21 biterms per paper, the single step avoids the corner solutions that the fully iterated estimate tends to produce for papers with few biterms, while still letting a paper's own concepts move its weights away from the corpus average. A paper with a single active class receives that class's topic posterior under the kernel weights $\widehat{\bar\theta}$, the analogous update for a single class (supplementary Section~\ref{app:btm-document-proportions}). The weights of every paper sum to one, and they are the inputs to the prevalence measures of Section~\ref{subsec:empirical-results}.

{\flexiblelines[1em]
\emph{What the paper weights estimate.}
The prevalence measures of Section~\ref{subsec:empirical-results} are averages of paper weights, so it matters what~\eqref{eq:doc-weights} estimates.
Write $P(k| u,v)=\tilde\theta_k\tilde P_k(\{u,v\})/\sum_j\tilde\theta_j\tilde P_j(\{u,v\})$ for the population version of the biterm posterior.
\par}

\begin{proposition}\label{prop:prev}
Suppose that every $\tilde\theta_k$ is positive and that, given $\theta_d$ and $m_d\ge2$, every biterm of paper $d$ has distribution $\sum_j\theta_{dj}\tilde P_j$. If~\eqref{eq:doc-weights} is evaluated at the population parameters, then $\mathrm{E}(\widehat\theta_d|\theta_d,m_d)=A\theta_d$, where $A_{kj}=\sum_{u<v}\tilde P_j(\{u,v\})P(k| u,v)$ is the expected posterior probability of topic $k$ for a biterm drawn from topic $j$. The matrix $A$ is the same for every paper, its columns sum to one, its eigenvalues lie in $[0,1]$, $A\tilde\theta=\tilde\theta$, and $A=I$ if and only if no two topics give positive probability to the same pair of classes. Under the conditions of Proposition~\ref{prop:btm}(b), $A$ is nonsingular.
\end{proposition}

A biterm that several topics can produce spreads its posterior over them, so in expectation the weight of topic $j$ is spread over the topics that share its biterms, with $A_{kj}$ the share that goes to topic $k$; equivalently, $\mathrm{E}(\widehat\theta_d|\theta_d,m_d)-\tilde\theta=A(\theta_d-\tilde\theta)$.
Because one matrix applies to every paper, year, and journal group, a difference between two prevalence vectors estimates $A$ times the corresponding difference in model prevalences. Comparisons over time and across journal groups are therefore nearly undistorted when $A$ is close to the identity; otherwise, part of a topic's reported trend reflects the trends of topics that share pairs with it.
Since $A$ is nonsingular and can be estimated from the fit, we can adjust the reported prevalences by applying $\widehat A^{-1}$. Averaging over papers reduces variation in the prevalence estimates, while the stability of the adjustment depends on how well conditioned $\widehat A$ is. The adjustment also inherits the effect of the fitting criterion described above and can produce corrected prevalences slightly outside $[0,1]$. The fully iterated paper-level estimate targets $\theta_d$ itself, but only as the number of biterms per paper grows.

In \citet{hiranoimbensridder2003}, $m_d=10$ active classes give $|\mathcal{P}_d|=\binom{10}{2}=45$ biterms.
In the $K=15$ model these biterms link the paper to Topic~11, \emph{Treatment Effect Identification}, whose most distinctive concepts (highest log lift; Section~\ref{subsec:topics-k15}) include \emph{Average treatment effect}, \emph{Potential outcomes}, and \emph{Unconfoundedness Assumption}.
For the biterm $\{$\emph{Average treatment effect}, \emph{Potential outcomes}$\}$, $\widehat{P}(11| c_1,c_2)$ exceeds 0.999.
A general concept such as \emph{Efficient estimation} is more telling: $\widehat{P}(11| c_1,c_2)$ is 0.99 when it is paired with \emph{Potential outcomes} and 0.97 when it is paired with \emph{Unconfoundedness Assumption}, but only 0.004 when it is paired with \emph{Maximum likelihood estimator} in another paper.
Through~\eqref{eq:doc-weights}, these posteriors determine the paper's topic weights: the topic is identified by the combination of concepts, not by any single keyword.

\emph{A second estimator.} Under the product kernel~\eqref{eq:btm-kernel}, each of the two draws has marginal distribution $\phi_k$ (excluding repeated pairs multiplies $\phi_k(c)$ by $(1-\phi_k(c))/(1-\psi_k)$, which is close to one unless a topic puts much of its probability on one class), so the pairwise version of~\eqref{eq:topic-mixture} that BTM estimates and the document-level pLSI model obtained when each configuration $B$ contains one concept share the same topic--concept distributions $\phi_1,\ldots,\phi_K$. We therefore also estimate them with Topic-SCORE \citep{kewang2024svd}, a spectral estimator for pLSI that keeps a separate topic mixture for each paper.
 Under pLSI, a paper's topic mixture determines the probability that a concept occurrence belongs to each class. We therefore use the within-paper counts in $\boldsymbol{N}^{(r)}$ to form the concept-frequency matrix. Topic-SCORE estimates $\phi_1,\ldots,\phi_K$ from the leading singular vectors of this matrix after normalization; Online Appendix Section~\ref{app:topicscore-comparison} describes the implementation, including the selection of concepts. After vocabulary pruning, its document weights require at least two of a topic's leading concepts in a paper, so it assigns weights to 2,969 of the 8,911 papers (33.3 percent). The two estimators differ in how they treat papers (pooled versus paper-specific mixtures), in their input (presence indicators versus counts), and in their algorithm (likelihood-based versus spectral), so agreement between them is informative about the topics rather than about either estimator's particular assumptions. On the common subsample they recover similar research directions, and most matched topics follow the same long-run trends. 

\emph{What is new at the topic stage.}
We take the biterm topic model and its rule for paper weights from \citet{yan2013biterm}; what we add is the input and an explicit account of what is estimated.
Fitted to concept classes rather than words, a biterm records two concepts used together in a paper, such as an estimator and its target or an identifying assumption and its test, so the anchor condition of Proposition~\ref{prop:btm} has a substantive reading, and concept construction affects whether it holds.
Propositions~\ref{prop:btm} and~\ref{prop:prev} apply to any biterm topic model fitted to presence data, and together they connect the fitted kernel to model~\eqref{eq:topic-mixture} and to the prevalences we report.
Relative to Topic-SCORE, which we also apply to our concept classes, the contribution is the representation rather than the estimator; relative to topic generation by an LLM \citep{phametal2024,doietal2024}, it is confining the LLM to one paper at a time, with explicit rules thereafter.

\section{Data and results}\label{sec:data}\label{sec:results}
This section describes the construction of our research corpus and presents the empirical results.
Section~\ref{subsec:corpus-construction} details the selection of methodological papers, illustrates the literature through highly cited papers, and documents variation in methodological expressions.
Section~\ref{subsec:concept-recovery} reports the corpus-level concepts recovered from these expressions, and Section~\ref{subsec:topics-k15} presents the fifteen topics recovered at $K=15$.
Section~\ref{subsec:empirical-results} examines their trends over time and their differences across journals, and Section~\ref{subsec:topics-k40} turns to finer research directions and their relation to the broad topics.

\subsection{Corpus construction and descriptive patterns} \label{subsec:corpus-construction}

Our objective is to trace the development of theoretical econometrics and econometric methodology within the economics literature.
We collect 30,931 articles published between 1980 and 2020 in thirteen general-interest and field journals, comprising five general-interest journals---\emph{The American Economic Review} (\emph{AER}), \emph{Econometrica} (\emph{Ecma}), \emph{Journal of Political Economy} (\emph{JPE}), \emph{The Quarterly Journal of Economics} (\emph{QJE}), and \emph{The Review of Economic Studies} (\emph{REStud})---and eight econometrics and broader field journals: \emph{Journal of Econometrics} (\emph{JoE}), \emph{Econometric Theory} (\emph{ET}), \emph{Journal of Business \& Economic Statistics} (\emph{JBES}), \emph{Journal of Applied Econometrics} (\emph{JAE}), \emph{The Econometrics Journal} (\emph{EJ}), \emph{Quantitative Economics} (\emph{QE}), \emph{The Review of Economics and Statistics} (\emph{REStat}), and \emph{International Economic Review} (\emph{IER}).
For each article, we obtain the title, abstract, publication year, journal, and other metadata.

We use a large language model to classify each record by document type and, for research papers, to determine whether their primary contribution advances econometric theory or methodology.
We exclude 1,769 records comprising reviews and surveys, book and software reviews, comments and replies, editorials, journal front matter, correction and retraction notices, and other nonresearch material.
Of the 29,162 records remaining after document-type exclusions, 8,995 (30.8 percent) are classified as methodological papers and enter concept construction.\footnote{We use OpenAI's \texttt{gpt-5.6-luna} to classify records from their titles and available research text. The 4,521 records that the first-round screening could not resolve were reviewed manually, and 2,601 of them were retained. Supplementary Section~\ref{app:methodological-paper-selection} describes the procedure, and Section~\ref{app:prompt-paper-selection} of the Online Appendix gives the screening prompt.}

\begin{figure}[htbp]
  \centering

  \includegraphics[width=0.92\linewidth]{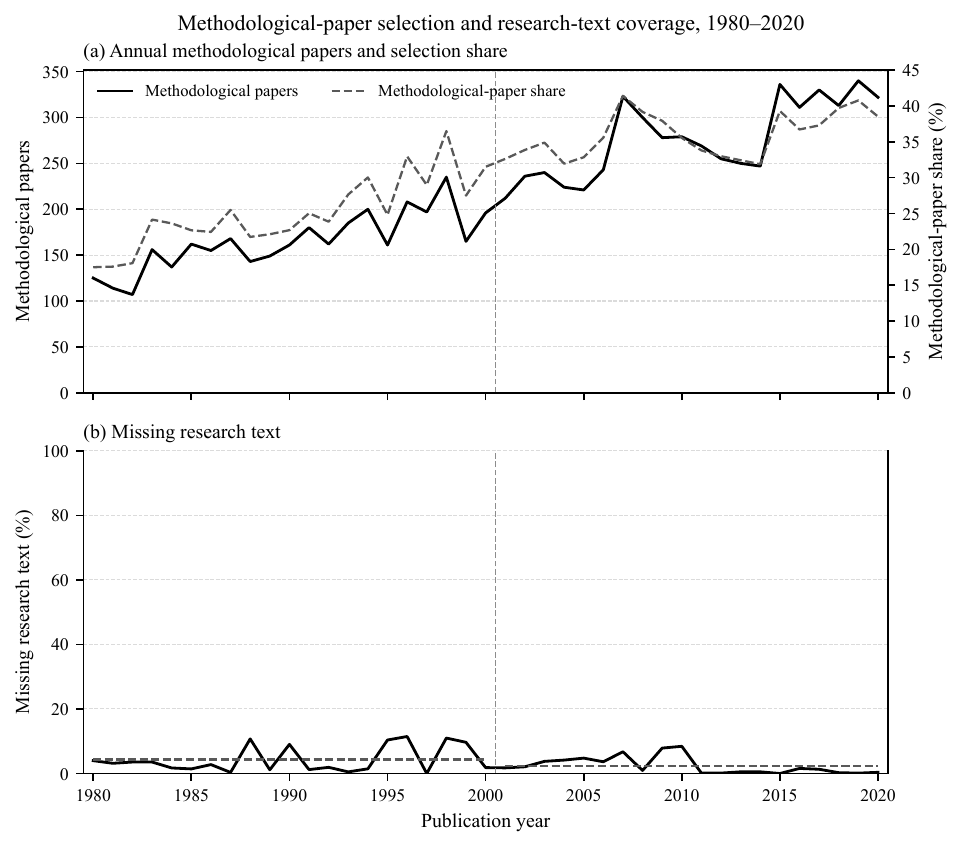}
  \caption{Annual methodological-paper selection and research-text availability, 1980--2020. Panel~(a) reports annual counts of selected methodological papers and their shares among records remaining after document-type exclusions.
  Across all years, the numerator and denominator are 8,995 and 29,162, respectively.
  Panel~(b) reports annual shares of identified research records without a usable abstract or recovered contribution paragraph. Across all years, 897 of 27,458 identified research records lack both forms of research text.
  The denominator in Panel~(b) includes research records with usable text and records identified as research in the supplemental text-availability review.}
  \label{fig:annual-selection-coverage}
\end{figure}

The research text used for concept construction is the abstract or, when no abstract is available, paragraphs recovered from the article that describe its contribution.
The collection contains 24,719 records with usable abstracts and 2,899 with recovered contribution paragraphs.
Of the 8,995 methodological papers, 8,732 use abstracts and 263 (2.92 percent) use recovered paragraphs; 246 of the latter were published before 2001.

Few research records lack research text: 897 of 27,458, or 3.27 percent (Figure~\ref{fig:annual-selection-coverage}, Panel~b).\footnote{Of the 3,313 collected records with neither a usable abstract nor a recovered paragraph, 2,416 are identified from their metadata as non-research items; the remaining 897 are research records.}
Among records remaining after document-type exclusions, the share classified as methodological rises from 25.0 percent in 1980--2000 (3,466 of 13,846) to 36.1 percent in 2001--2020 (5,529 of 15,316); before document-type exclusions, the two periods contain 14,898 and 16,033 records.
The \emph{Journal of Econometrics}, \emph{Econometric Theory}, and the \emph{Journal of Business \& Economic Statistics} supply 65.4 percent of the methodological papers, and the top-five journals supply 1,318, of which 710 appeared in \emph{Econometrica}.
Supplementary Table~\ref{tab:journal-level-summary} reports record counts, methodological shares, and research-text availability for each journal.

\begingroup
\footnotesize\singlespacing
\setlength{\tabcolsep}{3pt}
\begin{xltabular}{\linewidth}{
    @{}
    P{0.09\textwidth}
    c
    Y
    c
    P{0.22\textwidth}
    r
    @{}
}
\caption{Two most-cited methodological papers in each publication window}
\label{tab:highly-cited-papers}\\
\toprule
Window & Rank & Paper & Year & Journal & \shortstack[r]{Crossref\\Citations} \\
\midrule\endfirsthead
\multicolumn{6}{@{}l}{\emph{Table \thetable\ (continued)}}\\
\toprule
Window & Rank & Paper & Year & Journal & \shortstack[r]{Crossref\\Citations} \\
\midrule\endhead
\midrule\endfoot
\bottomrule\endlastfoot

1980--1984 & 1 &
A Heteroskedasticity-Consistent Covariance Matrix Estimator and a Direct Test for Heteroskedasticity &
1980 & \emph{Econometrica} & 18,548 \\

& 2 &
Autoregressive Conditional Heteroscedasticity with Estimates of the Variance of United Kingdom Inflation &
1982 & \emph{Econometrica} & 14,836 \\ \addlinespace

1985--1989 & 1 &
Generalized Autoregressive Conditional Heteroskedasticity &
1986 & \emph{Journal of Econometrics} & 15,626 \\

& 2 &
A Simple, Positive Semi-Definite, Heteroskedasticity and Autocorrelation Consistent Covariance Matrix &
1987 & \emph{Econometrica} & 15,510 \\ \addlinespace

1990--1994 & 1 &
Some Tests of Specification for Panel Data: Monte Carlo Evidence and an Application to Employment Equations &
1991 & \emph{The Review of Economic Studies} & 23,545 \\

& 2 &
Testing the Null Hypothesis of Stationarity Against the Alternative of a Unit Root: How Sure Are We That Economic Time Series Have a Unit Root? &
1992 & \emph{Journal of Econometrics} & 8,741 \\ \addlinespace

1995--1999 & 1 &
Initial Conditions and Moment Restrictions in Dynamic Panel Data Models &
1998 & \emph{Journal of Econometrics} & 19,836 \\

& 2 &
Another Look at the Instrumental Variable Estimation of Error-Components Models &
1995 & \emph{Journal of Econometrics} & 14,972 \\ \addlinespace

2000--2004 & 1 &
Bounds Testing Approaches to the Analysis of Level Relationships &
2001 & \emph{Journal of Applied Econometrics} & 13,993 \\

& 2 &
Testing for Unit Roots in Heterogeneous Panels &
2003 & \emph{Journal of Econometrics} & 10,699 \\ \addlinespace

2005--2009 & 1 &
Testing Slope Homogeneity in Large Panels &
2008 & \emph{Journal of Econometrics} & 5,366 \\

& 2 &
The Log of Gravity &
2006 & \emph{The Review of Economics and Statistics} & 5,171 \\ \addlinespace

2010--2014 & 1 &
Using Heteroscedasticity to Identify and Estimate Mismeasured and Endogenous Regressor Models &
2012 & \emph{Journal of Business \& Economic Statistics} & 2,555 \\

& 2 &
Robust Inference with Multiway Clustering &
2011 & \emph{Journal of Business \& Economic Statistics} & 2,461 \\ \addlinespace

2015--2019 & 1 &
Unobservable Selection and Coefficient Stability: Theory and Evidence &
2019 & \emph{Journal of Business \& Economic Statistics} & 4,821 \\

& 2 &
The Next Generation of the Penn World Table &
2015 & \emph{The American Economic Review} & 3,577 \\ \addlinespace

2020 & 1 &
Two-Way Fixed Effects Estimators with Heterogeneous Treatment Effects &
2020 & \emph{The American Economic Review} & 4,947 \\

& 2 &
Doubly Robust Difference-in-Differences Estimators &
2020 & \emph{Journal of Econometrics} & 988 \\
\end{xltabular}
\noindent \textit{Notes:} Papers are ranked within each publication window by Crossref cited-by counts retrieved on September 23, 2026. Rankings use the 8,995-paper corpus and exclude 334 papers without available citation counts in this snapshot. For each paper, the source table records the Crossref match status, match method, DOI, and source URL.
\par\endgroup

{\flexiblelines
Table~\ref{tab:highly-cited-papers} gives a first look at the corpus through the two most-cited papers in each five-year window, with 2020 shown separately.
Before 2000, these papers cover heteroskedasticity- and autocorrelation-robust inference, conditional volatility models, dynamic-panel GMM, and unit-root and stationarity testing.
Later windows bring bounds tests for level relationships, unit-root and slope-homogeneity tests for heterogeneous panels, identification through heteroskedasticity, and inference with multiway clustering, and the most recent ones address selection on unobservables and difference-in-differences with heterogeneous treatment effects.
The sequence fits accounts in which richer data raised new methodological problems and the demand for credible identification and robust inference reshaped econometric practice \citep{hsiao2007panel,angristpischke2010credibility,stock2010other}.
Section~\ref{subsec:empirical-results} turns from these examples to the full corpus and traces the evolution of research topics with document-level topic weights in which every paper counts equally.
\par}

Before turning to the model estimates, we illustrate the expression variation discussed in Section~\ref{sec:ConceptConstruction} with two concepts in our corpus.
For each concept, Table~\ref{tab:expression-fragmentation} reports the number of papers containing each expression group and the number of distinct papers containing at least one of them.
Simulation-based method of moments appears in 20 papers under five expression groups, and the largest group covers only 9 of them.
The score, or Lagrange multiplier, test appears in 219 papers under four groups, and its most common name, ``Lagrange multiplier,'' appears in 161.
The same concept thus appears under different names, phrasings, and abbreviations.
A model that treats these expressions as separate features divides the evidence for each concept among them, so two papers that use the same concept may share no feature at all.
This motivates interpreting expressions in context and consolidating those that refer to the same concept across papers.

\begin{table}[htbp]
\centering
\caption{Expression variation and frequency fragmentation}
\label{tab:expression-fragmentation}
\begingroup
\setlength{\tabcolsep}{4pt}
\renewcommand{\arraystretch}{1.12}
\begin{tabular}{@{}p{0.30\linewidth}p{0.52\linewidth}r@{}}
\toprule
Scientific concept & Expression group & Papers \\
\midrule
Simulation-based MoM
 & Method(s) of simulated moment(s) & 9 \\
 & Simulated method of moments & 8 \\
 & Estimation by simulated moments & 1 \\
 & MSM & 6 \\
 & SMM & 4 \\
 & \textit{Combined (unique papers)} & \textbf{20} \\
\midrule
Score and LM tests
 & Rao score & 2 \\
 & Score test(s) & 30 \\
 & Lagrange multiplier(s) & 161 \\
 & LM test(s) & 51 \\
 & \textit{Combined (unique papers)} & \textbf{219} \\
\bottomrule
\end{tabular}
\endgroup

\smallskip
\begin{minipage}{\linewidth}
\footnotesize
\textit{Notes:} Counts refer to distinct papers. We group capitalization,
hyphenation, and specified singular/plural variants and check ambiguous
abbreviations in context. A paper may contain multiple expression groups;
the combined total counts each paper once. MoM denotes method of moments.
\end{minipage}
\end{table}

\subsection{Recovering scientific concepts from fragmented expressions} \label{subsec:concept-recovery}\label{sec:concept-results}
From the 8,995 papers, we extract 148,216 occurrences of 93,416 distinct expressions. Within-paper grouping and name standardization yield 68,693 distinct provisional names. Cross-paper alignment retains 54,326 of these names in 2,846 concept classes (supplementary Table~\ref{tab:concept-construction-objects}).
The median class contains 13 names (interquartile range 8--23).
The topic analysis uses the 8,911 papers with at least one retained class; the remaining 84 papers are excluded.
Table~\ref{tab:concept-consolidation-examples} illustrates the resulting groupings for GARCH models, unit-root tests, and fixed effects, showing how alternative names and methodological variants are represented within a common concept class.

\begin{table}[htbp]
\centering
\small
\caption{Examples of concept consolidation}
\label{tab:concept-consolidation-examples}
\begin{tabularx}{\textwidth}{@{}P{0.17\textwidth}Yrr@{}}
\toprule
Canonical label
& Representative member names
& \shortstack{Distinct\\member names}
& \shortstack{Papers\\covered} \\
\midrule
GARCH model
& GARCH(1,1) model; GARCH process;
  Generalized autoregressive conditional heteroskedasticity
  (GARCH) model
& 193 & 229 \\[0.5em]

Unit root tests
& Unit root test; Unit root testing;
  Unit-root test statistics allowing for a one-time break
& 143 & 216 \\[0.5em]

Fixed effects
& Fixed effects models; Fixed effects model;
  Fixed individual effects
& 109 & 175 \\
\bottomrule
\end{tabularx}

\smallskip
\begin{minipage}{\textwidth}
\footnotesize
\textit{Notes:} Member names are provisional standardized names assigned to a concept class.
Representative member names are selected examples; distinct member names counts all unique names assigned to the class.
Papers covered counts distinct papers associated with at least one member of the class.
\end{minipage}
\end{table}

{\flexiblelines
Expressions that share the same substantive or methodological referent in context are assigned to a common class.
The GARCH class, for example, gathers 193 names from 229 papers. The expressions ``GARCH process'' and ``generalized autoregressive conditional heteroskedasticity model'' name the model family, and ``GARCH(1,1) model'' specifies a particular member.
The unit-root and fixed-effects classes show the same kind of consolidation, including variants such as unit-root tests that allow for a one-time break.
\par}

The binary matrix $\boldsymbol{Z}^{(r)}$ has $8,911$ rows and $2,846$ columns, and the median number of active classes per paper is $m_d=7$.
The papers generate $M=287{,}910$ biterms over $174,030$ distinct pairs of classes, that is, pairs with $n_{uv}>0$; these recurring co-occurrences of concepts across papers are the basis for recovering research topics in the next subsection.

\subsection{Topic recovery}\label{subsec:topics-k15}
In BTM, the number of topics $K$ specifies how many topic-specific concept distributions are used to describe concept co-occurrences across the corpus.
We treat $K$ as a resolution parameter, much like concept granularity, rather than as a quantity to be estimated.
We first estimate the model with $K=15$ to identify the main research areas in theoretical econometrics and examine their evolution in Section~\ref{subsec:empirical-results}; Section~\ref{subsec:topics-k40} then uses a separately estimated model with $K=40$ to examine a finer organization of research directions.

To describe a topic, we rank concepts by log lift, $\operatorname{loglift}(c,k)=\log\{\widehat\phi_k(c)/q(c)\}$.
Here $q(c)=(d_c+1)/(2M+C_r)$ is the share of pooled biterm endpoints assigned to concept $c$ after add-one smoothing, where $d_c=\sum_{v\neq c}n_{cv}$ counts its appearances (with $n_{cv}=n_{vc}$) and $C_r$ is the number of concept classes.
Paper weights follow~\eqref{eq:doc-weights} for the 8,675 papers with at least two active classes and the single-concept rule for the remaining 236.
To summarize paper-level topic membership and compare topic assignments across models, we assign each paper to the topic with its largest weight, $\widehat{k}_d=\operatorname*{arg\,max}_k\widehat{\theta}_{dk}$, which we call its \emph{dominant topic}.
Topic labels are assigned by the authors from each topic's high-log-lift concepts and from representative papers, which are selected among the papers for which the topic is dominant on the basis of their topic weights and methodological content.

Table~\ref{tab:k15-topics} lists the fifteen topics, which correspond to the major areas of econometric methodology, with the short labels used in the figures and the number of papers for which each is dominant.
It groups the topics by how their prevalence changed between 1980 and 2020, which is the subject of Section~\ref{subsec:empirical-results}.
Online Appendix Section~\ref{app:topics-k15} gives each topic's high-log-lift concepts and representative papers.

\begin{table}[htbp]
\centering
\footnotesize\singlespacing
\setlength{\tabcolsep}{4pt}
\caption{The fifteen broad research topics ($K=15$)}
\label{tab:k15-topics}
\begin{tabularx}{\textwidth}{@{}YP{0.235\textwidth}rP{0.29\textwidth}@{}}
\toprule
Topic & Label in figures & Papers & Prevalence, 1980--2020 \\
\midrule
\multicolumn{4}{@{}l}{\emph{Early emphasis}}\\
Linear Regression Models & Linear Reg. & 631 & Largest topic in the early 1980s; long decline \\
microeconometrics for production, demand, and efficiency & Prod.\ / Demand / Eff. & 645 & Large early; decline, with a late rebound in the top five \\
\addlinespace
\multicolumn{4}{@{}l}{\emph{Time-series wave}}\\
Cointegration and VAR & Cointegration / VAR & 432 & Rise in the 1980s and 1990s; peak in 1997 \\
Unit Root and Structural Breaks & Unit Roots / Breaks & 565 & Rise; peak in 2001 \\
Conditional Volatility and Long-Memory Models & Volatility / Long Memory & 595 & Rise; peak in 2004 \\
\addlinespace
\multicolumn{4}{@{}l}{\emph{Growth after 2000}}\\
Treatment Effect Identification & Treatment Effects & 648 & Rapid growth; largest topic by 2016--2020 \\
Panel Data and Spatial Models & Panel / Spatial& 489 & Rapid growth \\
High-Frequency Financial Econometrics & High-Frequency & 435 & Sustained long-run rise \\
Robust Inference & Robust Inference & 379 & Rise, with fluctuations \\
\addlinespace
\multicolumn{4}{@{}l}{\emph{Decline or partial recovery}}\\
structural discrete choice models & Discrete Choice & 722 & Decline to the early 1990s; partial recovery \\
Hypothesis Testing and Specification Testing & Hypothesis / Spec.\ Tests & 788 & Gradual decline \\
Instrumental Variables and Weak Identification & IV / Weak ID & 478 & Sharp fall in the 1980s; lower level since \\
\addlinespace
\multicolumn{4}{@{}l}{\emph{Near-stable or persistently prominent}}\\
Time-Series Forecasting & Forecasting & 772 & About 8 percent at both ends \\
Bayesian Inference and Computation & Bayesian & 512 & Rise in the 1990s; back to its initial level \\
Semiparametric and Nonparametric Methods & Semi- / Nonparametric & 820 & Growth; near 10 percent through the 2010s \\
\bottomrule
\end{tabularx}

\smallskip
\begin{minipage}{\textwidth}
\footnotesize
\textit{Notes:} ``Papers'' is the number of papers for which the topic is dominant (has the largest weight); the counts sum to 8,911. Patterns refer to the all-journal series in Figure~\ref{fig:k15-trends-all}.
\end{minipage}
\end{table}

The BTM likelihood can have several local maxima, so we fit each model from 200 random starts and report the run with the highest training log likelihood.
To check that the topics do not hinge on the start, we compare the topic--concept distributions $\widehat\phi_k$ of the reported run with those of the next nine best runs, matching topics one-to-one with the Hungarian algorithm, and call a topic stable if its match has cosine similarity of at least $0.90$ in at least seven of the nine runs.
All fifteen topics have such a counterpart in all nine runs (supplementary Sections~\ref{app:btm-estimation-stability} and~\ref{app:btm-initialization-stability}).

\subsection{Shifts in research emphasis, 1980--2020}
\label{subsec:empirical-results}

{\flexiblelines
We estimate the prevalence of topic $k$ in year $y$ for a group $g$ of journals by the average topic weight of the methodological papers published in that year, $\pi_{ky}^{g}= |\mathcal{D}_y^{g}|^{-1}\sum_{d\in\mathcal{D}_y^{g}}\widehat{\theta}_{dk}$, 
where $\mathcal{D}_y^g$ is the set of these papers.
Because each paper's weights sum to one, so do the prevalences of the $K$ topics in a given year, and $\pi_{ky}^{g}$ can be read as the share of that year's methodological research devoted to topic $k$, with every paper counting equally. As publication volume grows, a topic's mean weight can decline even when the number of papers addressing it rises. By Proposition~\ref{prop:prev}, over the papers with at least two classes (all but 236), the expected value of $\pi_y^{g}=(\pi_{1y}^{g},\ldots,\pi_{Ky}^{g})$ at the population parameters is $A$ times the average of their weights $\theta_d$, with the same $A$ for all years and journal groups. The diagonal entries of $\widehat A$ range from 0.5482 to 0.7986 for $K=15$ and from 0.4946 to 0.8001 for $K=40$. Correcting the prevalences of these papers by $\widehat A^{-1}$ changes the entries of Table~\ref{tab:key-findings} by at most 13.89 percentage points, and the top-five ratios of 4.2 and 2.1 reported below become 4.8 and 2.5.
All 15 changes retain their sign. For 13, the original and corrected pointwise bootstrap intervals both exclude zero in the same direction (supplementary Tables~\ref{tab:hy-periods} and~\ref{tab:hy-bootstrap}).
We report prevalence for all thirteen journals and for the top-five general-interest journals (\emph{AER}, \emph{Econometrica}, \emph{JPE}, \emph{QJE}, and \emph{REStud}).
The figures plot the five-year centered moving averages $\tilde\pi_{ky}^{g}=|W_y|^{-1}\sum_{y'\in W_y}\pi_{ky'}^{g}$ with $W_y=\{y-2,\ldots,y+2\}\cap\{1980,\ldots,2020\}$,
whose windows are truncated at the endpoints, and period averages such as ``1980--1984'' average $\tilde\pi_{ky}^{g}$ over the years of the period.
\par}

Four results stand out, and Table~\ref{tab:key-findings} collects the numbers behind them.
First, research moved through three overlapping waves: an early emphasis on linear regression and on production, demand, and efficiency; a time-series wave in the 1980s and 1990s; and growth after 2000 in treatment-effect identification, robust inference, Panel Data and Spatial Models, and high-frequency financial econometrics.
Second, several of these shifts appear earlier in the top-five journals, which late in the sample also devote relatively more attention to structural analysis of production, demand, and discrete choice.
Third, broad topics with similar weights at the start and end of the sample contain finer topics that moved in opposite directions.
Fourth, at the finer resolution, treatment-effect identification expands first and keeps growing as nonparametric identification gains weight after 2000, and nonparametric identification connects treatment-effect research with structural discrete-choice and semiparametric research.

\begin{table}[htbp]
\centering
\small
\caption{Headline changes in topic prevalence, all journals}
\label{tab:key-findings}
\setlength{\tabcolsep}{4pt}
\begin{threeparttable}
\begin{tabular}{@{}lccc@{}}
\toprule
 & 1980--1984 & 2016--2020 & Change \\
\midrule
\multicolumn{4}{@{}l}{\emph{A. Broad topics ($K=15$)}}\\
Linear Regression Models & 18.7 & 3.4 & $-15.4$ \\
microeconometrics for production, demand, and efficiency & 13.2 & 4.2 & $-9.0$ \\
Treatment Effect Identification & 3.6 & 12.6 & $+9.0$ \\
Robust Inference & 2.8 & 6.3 & $+3.5$ \\
Time-Series Forecasting & 8.0 & 8.6 & $+0.7$ \\
Bayesian Inference and Computation & 5.1 & 5.2 & $+0.2$ \\
\addlinespace
\multicolumn{4}{@{}l}{\emph{B. Finer topics ($K=40$)}}\\
Treatment Effect Identification & 1.0 & 6.2 & $+5.2$ \\
Nonparametric Identification & 1.5 & 6.2 & $+4.6$ \\
High-Dimensional Factor Models & 0.8 & 3.8 & $+3.0$ \\
Bayesian Inference & 3.3 & 1.9 & $-1.4$ \\
Simulation-Based Inference & 1.4 & 2.4 & $+1.0$ \\
Shrinkage Estimation$^{\dagger}$ & 7.6 & 1.5 & $-6.0$ \\
High-Dimensional Econometrics$^{\dagger}$ & 0.4 & 2.5 & $+2.2$ \\
Partial Identification and Set Inference$^{\dagger}$ & 1.0 & 3.3 & $+2.3$ \\
HAC and Cluster-Robust Inference$^{\dagger}$ & 0.9 & 2.2 & $+1.3$ \\
\bottomrule
\end{tabular}
\begin{tablenotes}[flushleft]
\footnotesize
\item \textit{Notes:} Entries are mean topic weights in percent: annual prevalence smoothed by a five-year centered moving average and averaged within each window. The time-series topics peak between the two windows: Cointegration and VAR in 1997, Unit Root and Structural Breaks in 2001 (at 10.6 percent), and Conditional Volatility and Long-Memory Models in 2004. $^{\dagger}$Matched in four to six of the nine comparison runs (see the footnote in Section~\ref{subsec:topics-k40}). Change is the difference between the two windows in percentage points, computed before rounding.
\end{tablenotes}
\end{threeparttable}
\end{table}

\subsubsection{Three waves of econometric research}
\label{subsubsec:three-broad-waves}

\begin{figure}[p]
    \centering
    \includegraphics[width=\textwidth,height=0.86\textheight,keepaspectratio]{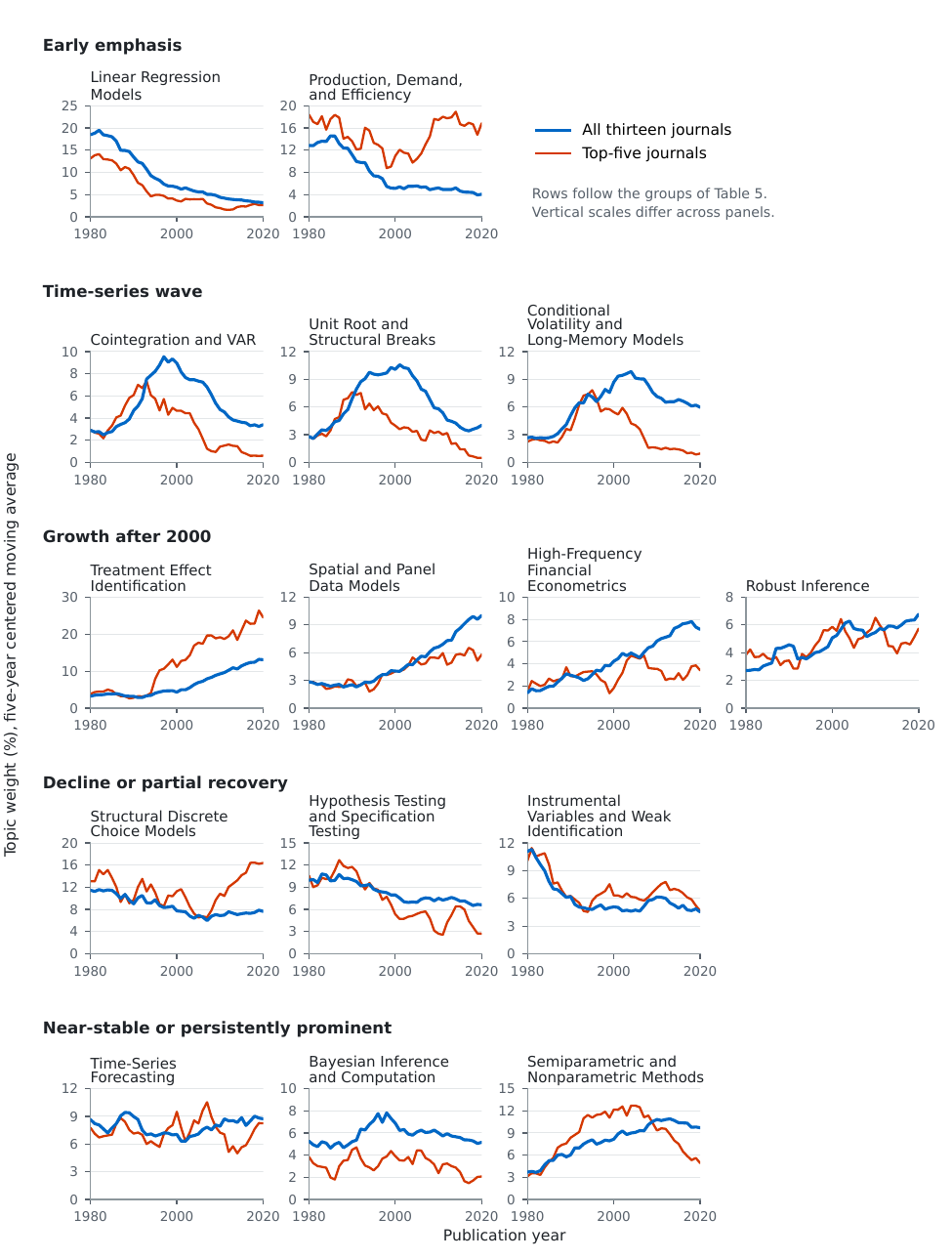}
    \caption{Topic trends at $K=15$, all journals and top-five journals, 1980--2020.
    Each panel shows one topic's five-year centered moving average of annual mean topic weights (\%), with windows truncated at the endpoints.
    Rows follow the groups of Table~\ref{tab:k15-topics}; vertical scales differ across panels.}
    \label{fig:k15-trends-all}
\end{figure}

Figure~\ref{fig:k15-trends-all} plots each broad topic in its own panel, for all thirteen journals and for the top-five journals; its rows follow the groups of Table~\ref{tab:k15-topics}.
In the early 1980s, Linear Regression Models and microeconometrics for production, demand, and efficiency were the two largest topics, with average weights of 18.7 and 13.2 percent in 1980--1984.
Both declined almost continuously, to 3.4 and 4.2 percent in 2016--2020.
Linear regression thus went from absorbing nearly a fifth of methodological research to being one of the smallest topics.

The second wave belongs to time-series econometrics.
Cointegration and VAR, Unit Root and Structural Breaks, and Conditional Volatility and Long-Memory Models expanded through the 1980s and 1990s and peaked in 1997, 2001, and 2004, respectively.
Unit Root and Structural Breaks reached 10.6 percent in 2001 and fell back to 3.7 percent in 2016--2020.

The third wave starts around 2000.
Treatment Effect Identification and Panel Data and Spatial Models expanded rapidly, and High-Frequency Financial Econometrics continued a long rise.
Treatment Effect Identification more than tripled, from 3.6 percent in 1980--1984 to 12.6 percent in 2016--2020, and ranked first among broad topics in the latter period, followed by Semiparametric and Nonparametric Methods at 10.0 percent.
Robust Inference more than doubled, from 2.8 to 6.3 percent, with intermediate fluctuations.

Three of the remaining topics declined over the sample or recovered only partly late in the period.
structural discrete choice models held a relatively high weight early in the sample, declined through the 1980s and early 1990s, and then partly recovered, a recovery that is much stronger in the top-five journals (Section~\ref{subsubsec:top-five-trends}).
Hypothesis Testing and Specification Testing declined more gradually, with modest fluctuations, and Instrumental Variables and Weak Identification fell sharply in the 1980s and then fluctuated around a lower level.

The other three topics ended near their initial weights or remained prominent late in the sample.
Time-Series Forecasting (8.0 and 8.6 percent at the two ends) and Bayesian Inference and Computation (5.1 and 5.2 percent) finished close to where they started, although the Bayesian topic rose in the 1990s and receded after 2000; Section~\ref{subsec:topics-k40} shows that both contain diverging trends among their finer topics.
Semiparametric and Nonparametric Methods grew over much of the period before leveling off and declining slightly in the final years, and stayed near 10 percent through the 2010s.

\subsubsection{The top-five journals moved earlier and toward structural methods}
\label{subsubsec:top-five-trends}

Publication in the top-five journals carries special weight in the profession \citep{carddellavigna2013nine,heckmanmoktan2020publishing}, so it is natural to ask whether their methodological content follows the field.
The top-five journals published 1,318 of the 8,995 methodological papers, about 32 a year, and more than half of them appeared in \emph{Econometrica}.
The orange lines in Figure~\ref{fig:k15-trends-all} show their topic trends.
\emph{Many of the major shifts appear earlier in the top-five journals.}
Treatment Effect Identification rises sharply from the mid-1990s and accounts for about a quarter of top-five methodological research in 2016--2020.
Its smoothed weight first ranks highest in 1999 in the top five and in 2013 across all thirteen journals.
Panel Data and Spatial Models and High-Frequency Financial Econometrics also rise earlier, although their growth is more sustained in the full sample.
The time-series topics peak earlier and decline sooner, and Semiparametric and Nonparametric Methods declines markedly after the mid-2000s.

\emph{Late in the sample, the top-five journals return to structural methods.}
structural discrete choice models recovers strongly, and microeconometrics for production, demand, and efficiency rebounds in the top five while it keeps declining in the full sample.
Together, the two topics cover structural analysis of production technologies, demand systems, and discrete choices by firms and consumers.
By 2020, the top-five journals thus combine a pronounced expansion of Treatment Effect Identification with a stronger concentration in these two structural topics.

With about 32 papers a year, the top-five series fluctuate more than the full-sample series even after smoothing, but the main long-run patterns are shared: Linear Regression Models and Hypothesis Testing and Specification Testing decline, Robust Inference expands, and Time-Series Forecasting is broadly stable over the long run, with more pronounced medium-run fluctuations in the top five.

\begin{figure}[!ht]
    \centering
    \singlespacing

\includegraphics[width=\linewidth,height=0.80\textheight,keepaspectratio]{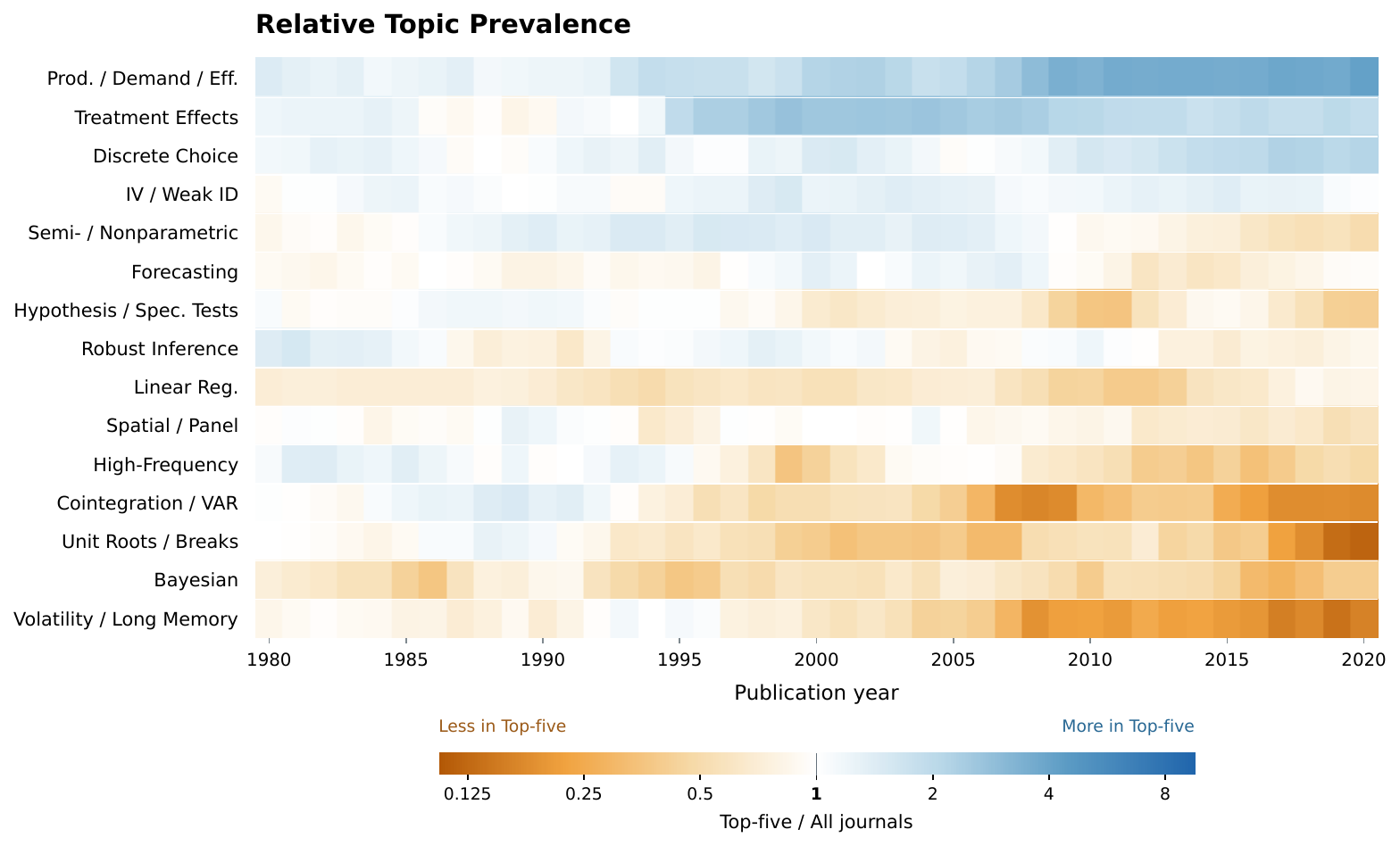}
    \caption{Relative topic prevalence in the top-five journals,
    1980--2020.
    Each cell reports the ratio of five-year centered moving averages of
    document-level topic weights in the top-five journals
    to those across all sampled journals. Endpoints use
    available years. Blue indicates ratios above one,
    orange indicates ratios below one, and white denotes equality.
    Colors use a symmetric logarithmic scale; the color bar
    reports the original ratios.
    Rows are ordered by the full-period ratio of group mean
    topic weights, with papers weighted equally within each group.}
    \label{fig:k15-relative-prevalence}
\end{figure}

Figure~\ref{fig:k15-relative-prevalence} summarizes the comparison through the ratio $\tilde\pi_{ky}^{\text{top five}}/\tilde\pi_{ky}^{\text{all}}$, with $\tilde\pi$ defined above. A ratio above one means that the topic is relatively more prevalent in the top-five journals.
Because the denominator includes the top-five papers, the ratios are pulled toward one. Using the other eight journals as the reference group gives the same patterns with wider separation (Online Appendix Section~\ref{app:top-five-other-prevalence}).

\emph{The heatmap shows the top-five journals specializing in structural methods while the rest of the field catches up on treatment effects.}
microeconometrics for production, demand, and efficiency is relatively more prevalent in the top five throughout, and its ratio reaches about 4.2 in 2020.
structural discrete choice models becomes steadily more concentrated in the top five after the mid-2000s, reaching about 2.1.
Treatment Effect Identification follows a different relative pattern. Its top-five-to-full-sample prevalence ratio peaks at about 2.8 in the late 1990s and falls to 1.9 by 2020, even as its mean weight continues to rise in both samples. The decline in the ratio therefore reflects faster proportional growth in the full sample. The time-series topics and Bayesian Inference and Computation are relatively less prevalent in the top five, most clearly after 2005.

\subsubsection{Reallocation within broad topics}
\label{subsec:topics-k40}

\begin{figure}[htbp]
    \centering
    \singlespacing

    \includegraphics[
        width=\linewidth,
        height=0.86\textheight,
        keepaspectratio
    ]{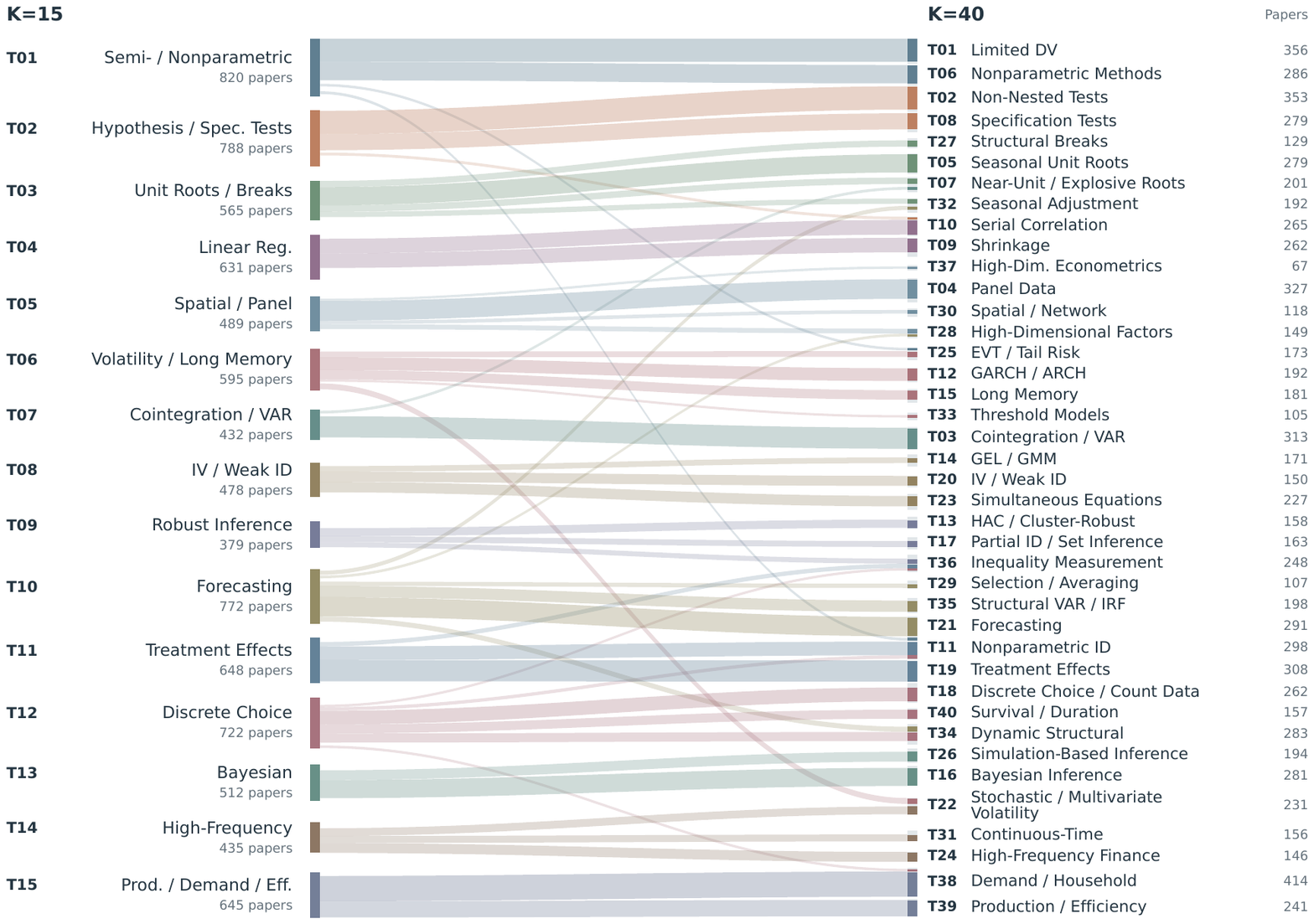}
    \caption{Paper assignments across topic resolutions.
    Each of the 8,911 papers is assigned to its highest-weight topic
    in each model. Node heights and ribbon widths represent paper
    counts. Ribbons connect topic pairs sharing more than 30 papers
    and cover 7,233 papers in total.
    Colors identify $K=15$ topics; grey portions of $K=40$ nodes
    represent omitted smaller flows.}
    \label{fig:topic-correspondence}
\end{figure}

We now turn to the finer $K=40$ model, estimated separately on the same matrix $\boldsymbol{Z}^{(r)}$ with the same 200-start procedure and stability criterion (supplementary Sections~\ref{app:btm-estimation-stability} and~\ref{app:btm-initialization-stability}).
Twenty-six of its forty topics are stable by our criterion. Online Appendix Section~\ref{app:topics-k40} describes all forty.\footnote{Figure~\ref{fig:topic-correspondence} and the cross-resolution comparisons keep all forty topics so that the dominant-topic assignments partition the corpus. Four finer topics discussed below fall below the seven-of-nine stability criterion: Partial Identification and Set Inference (matched in 6 of 9 runs), Shrinkage Estimation (5 of 9), HAC and Cluster-Robust Inference (4 of 9), and High-Dimensional Econometrics (4 of 9). We therefore treat trend comparisons involving these four topics as exploratory, while drawing on their concept sets and representative papers to clarify their substantive content in the selected model.}

Figure~\ref{fig:topic-correspondence} links the two models through each paper's dominant topic in each.
Node heights are paper counts, and ribbons connect pairs of topics that share more than 30 papers; together the ribbons cover 7,233 of the 8,911 papers.
For instance, 195 of the 298 papers whose dominant finer topic is Nonparametric Identification have Treatment Effect Identification as their dominant broad topic (Section~\ref{subsubsec:identification-growth}). Numbers in parentheses below give a $K=40$ topic's dominant-topic paper count.

The figure shows two patterns.
First, several broad topics connect to multiple specialized research directions at $K=40$.
Unit Root and Structural Breaks and Hypothesis Testing and Specification Testing each span several specialized testing subfields.
Time-Series Forecasting links to a particularly varied set of finer topics: the finer Time-Series Forecasting topic (291 papers), Dynamic Structural Models (283), Structural VAR and Impulse Response (198), Seasonal Adjustment and Signal Extraction (192), High-Dimensional Factor Models (149), and Model Selection and Averaging (107).
structural discrete choice models connects to Consumer Demand and Household Models (414), Dynamic Structural Models, Discrete Choice and Count Data Models (262), and Survival and Duration Analysis (157).

Second, several finer topics link broad areas.
Nonparametric Identification matched in all nine comparison fits.
Of the 298 papers whose dominant topic at $K=40$ is Nonparametric Identification,195 have Treatment Effect Identification as their dominant topic at $K=15$, 47 have Structural Discrete Choice Models, and 39 have Semiparametric and Nonparametric Methods. Nonparametric Identification matched in all nine
comparison fits.
Dynamic Structural Models matched in only one of the nine comparison fits at $K=40$. 
In the highest-scoring fits at the two resolutions, this finer topic links two broad topics, sharing 71 papers with Time-Series Forecasting and 129 with Structural Discrete Choice Models.

At $K=15$ these papers are split between broad areas, whereas at $K=40$ each group forms a single research direction.
These shared assignments reveal substantive connections across the broad areas and provide the basis for the cross-resolution trend comparisons that follow.
Section~\ref{subsubsec:identification-growth} examines Nonparametric Identification in more detail.

\makeatletter
\setlength{\@fptop}{0pt}
\makeatother

{\flexiblelines
Figure~\ref{fig:topic-correspondence} summarizes paper overlap over the full period. Online Appendix Section~\ref{app:cross-resolution-trends} traces the linked topics over time.
We compare each broad topic with every finer topic that shares more than 30 dominant-topic papers with it, using all-journal prevalence for both. A finer topic can be linked to more than one broad topic.
Because the two models are estimated separately, the finer weights need not add up to the broad one, so we compare trajectories rather than levels. Figure~\ref{fig:reallocation} shows the four comparisons discussed below. \begin{figure}[t]
    \centering
    \includegraphics[width=\textwidth]{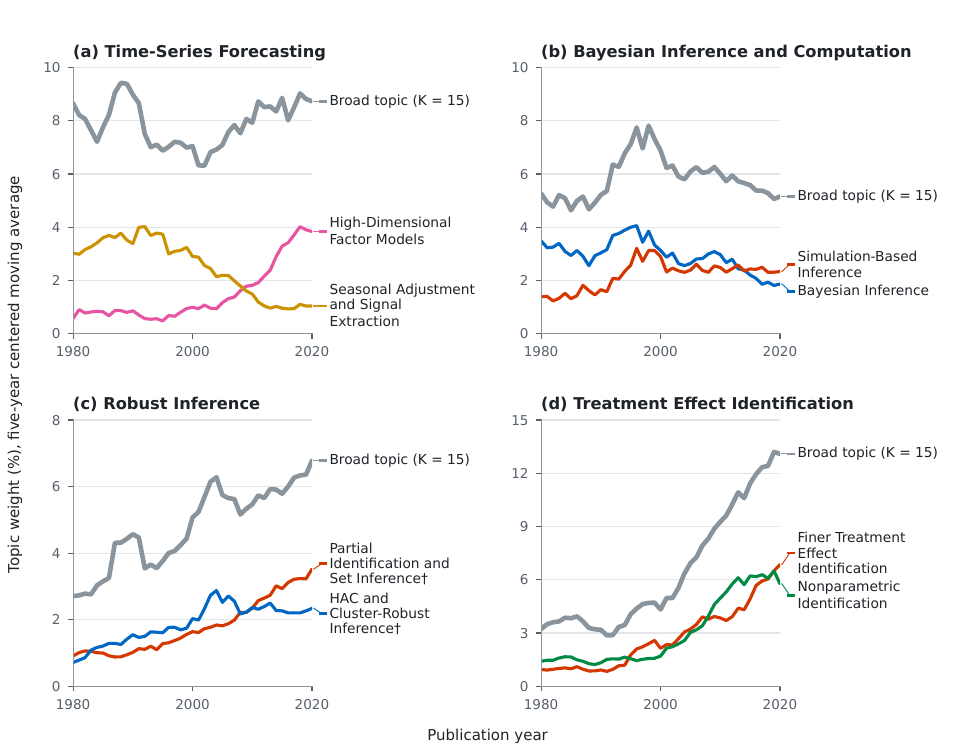}
    \caption{Broad topics and selected finer topics, all journals, 1980--2020.
    Gray lines show the broad topic at $K=15$; colored lines show finer topics at $K=40$ that share more than 30 dominant-topic papers with it.
    Curves are five-year centered moving averages of annual mean topic weights (\%).
    The two models are estimated separately, so the finer weights need not add up to the broad one.
    $^{\dagger}$Matched in four to six of the nine comparison runs.
    Online Appendix Section~\ref{app:cross-resolution-trends} covers all finer topics.}
    \label{fig:reallocation}
\end{figure}
To interpret the topics, we draw on representative papers selected as described in Section~\ref{subsec:topics-k15} and on closely related studies. Online Appendix Section~\ref{oa:topic-tables} gives the topic profiles at both resolutions.
\par}

\emph{Within Time-Series Forecasting, high-dimensional factor models expanded as seasonal adjustment receded, while the broad topic stayed flat.}
The broad topic has weights of 8.0 and 8.6 percent in 1980--1984 and 2016--2020, but its finer topics diverge (Figure~\ref{fig:reallocation}a):
High-Dimensional Factor Models rises from 0.8 to 3.8 percent, while Seasonal Adjustment and Signal Extraction recedes.
The rise reflects forecasting with large information sets.
\citet{stockwatson2002}, a representative paper for the broad topic, summarize 215 predictors with a few common factors to forecast macroeconomic series.

\emph{Bayesian Inference and Computation returned to its initial weight with a different composition: simulation-based inference expanded as Bayesian inference receded.} The broad topic has weights of 5.1 and 5.2 percent at the two ends, after rising in the 1990s and receding after 2000 (Figure~\ref{fig:reallocation}b).
At $K=40$, Bayesian Inference declines from 3.3 to 1.9 percent, while Simulation-Based Inference rises from 1.4 to 2.4 percent. Simulation-based inference grew mainly in the 1990s and held its weight afterwards; the decline of Bayesian inference is concentrated after the late 1990s. These diverging trajectories indicate a sustained shift toward simulation-based methods among the research directions connected to the broad Bayesian topic.

\emph{Robust Inference grew along two distinct lines: inference for partially identified parameters and inference under heteroskedastic or dependent errors.} Between 1980--1984 and 2016--2020, Partial Identification and Set Inference rose from 1.0 to 3.3 percent and HAC and Cluster-Robust Inference from 0.9 to 2.2 percent (Figure~\ref{fig:reallocation}c).
The two lines relax different assumptions. HAC and cluster-robust methods relax restrictions on the dependence of errors in point-identified models, as in \citet{cameronetal2011}, who extend cluster-robust inference to multiway, non-nested clustering. Partial identification relaxes the point-identifying assumptions themselves; \citet{chenetal2018}, a representative paper for this topic, construct Monte Carlo confidence sets for identified sets.

{\flexiblelines
\emph{The finer topics also reveal shifts across broad areas. In financial econometrics, GARCH/ARCH models and long-memory time series receded as high-frequency methods expanded.} Between 2001--2005 and 2016--2020, Conditional Volatility and Long-Memory Models fell from 9.5 to 6.3 percent, and its finer topics GARCH/ARCH Models and Long-Memory Time Series fell from 3.7 to 2.0 and from 3.5 to 1.6 percent. Over the same windows, the finer High-Frequency Financial Econometrics topic, linked to the broad topic of the same name, rose from 1.2 to 3.4 percent (Online Appendix Section~\ref{app:cross-resolution-trends}).
Intraday data both extended established tools and raised new inferential problems. \citet{andersenetal2003} build daily realized volatility from intraday returns and model it with a long-memory VAR, carrying classic time-series methods over to volatility measured nonparametrically. \citet{aitsahaliaetal2012}, a representative paper for High-Frequency Financial Econometrics at both resolutions, develop jump tests that remain valid under market microstructure noise.
\par}

\emph{A similar shift links Shrinkage Estimation, which declined, and High-Dimensional Econometrics, which grew.}
The first is linked to Linear Regression Models and the second to Panel Data and Spatial Models.
Between 1980--1984 and 2016--2020, Shrinkage Estimation fell from 7.6 to 1.5 percent and High-Dimensional Econometrics rose from 0.4 to 2.5 percent.
Both use regularization, but for different purposes.
Shrinkage Estimation studies finite-sample risk and mean squared error improvements in regression, whereas a central task in High-Dimensional Econometrics is valid inference on causal and structural parameters with many covariates or instruments.
Because selection and shrinkage change the sampling distribution of the estimator of interest, \citet{bellonichernozhukovhansen2014} synthesize methods for inference after model selection, and \citet{chernozhukovetal2015}, a representative paper for the topic, give conditions for post-selection and post-regularization inference under approximate sparsity.

\subsubsection{Nonparametric identification links treatment-effect and structural research}
\label{subsubsec:identification-growth}

\emph{At $K=40$, Treatment Effect Identification starts to grow first, and Nonparametric Identification follows after 2000.}
The finer Treatment Effect Identification topic more than doubles, from 1.0 percent in 1980--1984 to 2.2 percent in 1995--1999, and reaches 6.2 percent in 2016--2020. Nonparametric Identification stays near 1.5 percent until the late 1990s and then also rises to 6.2 percent (Figure~\ref{fig:reallocation}d).

A central question in treatment-effect research is how to identify causal parameters without restrictive assumptions on outcome equations.
\citet{imbensangrist1994} show that, under independence, exclusion, and monotonicity, an instrument identifies the local average treatment effect for the individuals whose treatment responds to it. In a representative paper for the broad topic, \citet{mourifiewan2017} derive sharp observable implications of these assumptions and use them to construct a specification test.
This line of work connects the flexible identification of causal effects with the formal evaluation of the assumptions that support it.

{\flexiblelines
\emph{Nonparametric Identification connects treatment-effect research with structural discrete-choice and semiparametric research.}
Of the 298 papers whose dominant $K=40$ topic is Nonparametric Identification, 195 have Treatment Effect Identification as their dominant broad topic, 47 structural discrete choice models, and 39 Semiparametric and Nonparametric Methods (Figure~\ref{fig:topic-correspondence}).
Together with its growth after 2000, these correspondences show that the finer topic brings together papers that the broad model places in several areas of econometric methodology.
\par}

{\flexiblelines
This connection has a substantive interpretation: nonparametric identification arises both in models of endogenous treatment and in structural models with unobserved heterogeneity.
Two representative papers for the topic (Online Appendix Section~\ref{app:topics-k40}) show how this shared concern spans both settings.
In nonparametric triangular systems, \citet{kasy2011} characterizes when a valid control function exists and shows that this depends on the dimension of unobserved heterogeneity.
In structural discrete-choice models, \citet{dunkeretal2018} give conditions under which the distribution of random coefficients in binary-response games is nonparametrically identified.
Together, these examples show the range of identification problems in the finer topic, from endogenous treatment to structural models of discrete choice.
\par}

Taken together, the full-sample, top-five, and cross-resolution results document a substantial realignment of methodological attention between 1980 and 2020: away from linear regression, from production and demand analysis, and, after its peak around 2000, from time-series econometrics, and toward treatment-effect and nonparametric identification, panel data methods, robust inference, and high-frequency financial econometrics.
The top-five journals made several of these moves earlier and kept a stronger late-sample concentration in microeconometrics for production, demand, and efficiency and structural discrete choice models.
At the finer resolution, broad topics that look stable are reorganized from within, related research directions shift across broad areas, and Nonparametric Identification, which grows after 2000, connects treatment-effect, structural discrete-choice, and semiparametric research.

\section{Conclusion}
\label{sec:conclusion}

We introduce a concept-based topic-modeling pipeline for studying the organization and evolution of econometric methodology from the concepts that papers use rather than the words they use.
A large language model, confined to reading one paper at a time, identifies and defines the concepts in each research text; explicit similarity rules align these definitions across papers into a common vocabulary of concept classes; and a biterm topic model recovers research topics as recurring combinations of concepts.
The topic model has a precise target: renormalized over pairs of distinct concepts, its kernel is the pooled mixture model, whose topics are identified when each research agenda has a few concepts of its own, and the reported prevalences estimate a linear transformation of the model prevalences whose matrix can be estimated from the fit.
By interpreting expressions in context and aligning those that refer to the same concept before topic estimation, the pipeline provides a common concept vocabulary for scientific texts with varied terminology and notation.
Every step leaves an output that can be inspected, from the expressions grouped within a paper to the concept classes and the topic weights that are aggregated over years and journals.

Applied to 8,911 methodological papers published in thirteen journals between 1980 and 2020, the approach shows how research emphasis shifted at both broad and fine resolutions.
At $K=15$, the early part of the sample is characterized by large weights on Linear Regression Models and on microeconometrics for production, demand, and efficiency.
Time-series topics gain prominence during the 1980s and 1990s, and several reach their highest weights around the turn of the century.
Later, Treatment Effect Identification, Robust Inference, Panel Data and Spatial Models, and High-Frequency Financial Econometrics become more prominent; Treatment Effect Identification more than triples and has the largest mean weight among broad topics in 2016--2020.

The $K=40$ model provides a more detailed view of these broad patterns.
We link broad and fine topics through papers' dominant topic assignments in the two independently estimated models.
Time-Series Forecasting has comparable weights at the start and end of the sample, while High-Dimensional Factor Models gains prominence among the finer topics linked to this broad topic.
Bayesian Inference and Computation also has similar endpoint weights. Among its associated finer topics, Bayesian Inference declines while Simulation-Based Inference expands.
Nonparametric Identification gains weight after 2000 and shares papers with treatment-effect, structural discrete-choice, and semiparametric research.

The journal comparison reveals differences in both timing and composition.
Several major shifts, above all the rise of treatment effect identification, occur earlier in the top-five journals.
Toward the end of the sample, these journals also assign relatively greater weight to structural discrete choice models and to microeconometrics for production, demand, and efficiency than the full thirteen-journal sample does.
The representative papers give substantive examples of the identification, forecasting, volatility, and structural-modeling questions behind these changing topic patterns.

Beyond the econometrics application, the concept-construction and topic-recovery framework provides a general approach for mapping scientific fields in which the same concepts appear under varied terminology, abbreviations, and notation.
It represents scientific topics as structured combinations of related concepts and their relative emphasis, a formulation well suited to fields in which research questions are distinguished by the concepts that papers bring together rather than by any single textual expression.
Two extensions are especially promising.
Propositions~\ref{prop:btm} and~\ref{prop:prev} cover the topic stage given the concept classes; establishing conditions under which the latent concept partition is identified from research texts at a given granularity would give the concept-construction step (the first stage) a formal foundation comparable to that of the topic model.
On the empirical side, linking topic weights to citation networks, to the empirical applications that use each method, and to measures of computing power and data availability would show how methods spread across fields, enter applied work, and respond to changes in research resources.
Together, these extensions would make it possible to study how scientific concepts organize research, change over time, and spread across fields.

\appendix
\section{\texorpdfstring{Proofs of Propositions~\ref{prop:btm} and~\ref{prop:prev}}{Proofs of Propositions 1 and 2}}
\label{app:proofs}
Throughout, $P(u,v)=\sum_k\bar\theta_k\phi_k(u)\phi_k(v)$ is the kernel~\eqref{eq:btm-kernel} on ordered pairs of classes, $\psi_k=\sum_c\phi_k(c)^2$, and $\nu=1-\sum_k\bar\theta_k\psi_k$. Starred symbols refer to the alternative parameter value $(\bar\theta^\ast,\Phi^\ast)$ of Proposition~\ref{prop:btm}(b).

\subsection{Proof of Proposition~\ref{prop:btm}}
\label{app:proof-btm}

\textit{Part (a).} Because $\sum_u\phi_k(u)=1$,
$$
\sum_{u\neq v}\phi_k(u)\phi_k(v)=\Bigl(\sum_u\phi_k(u)\Bigr)^2-\sum_c\phi_k(c)^2=1-\psi_k .
$$
Each unordered pair $\{u,v\}$ with $u\neq v$ arises from the two ordered pairs $(u,v)$ and $(v,u)$. Two independent draws from $\phi_k$, conditioned on being distinct, therefore form the pair $\{u,v\}$ with probability $2\phi_k(u)\phi_k(v)/(1-\psi_k)=\tilde P_k(\{u,v\})$. In the same way, the kernel puts total mass $\sum_{u\neq v}P(u,v)=\sum_k\bar\theta_k(1-\psi_k)=\nu$ on ordered pairs of distinct classes, so, conditional on $c_1\neq c_2$, the unordered pair $\{u,v\}$ has probability $2P(u,v)/\nu$. Substituting the definitions of $\tilde\theta_k$ and $\tilde P_k$,
$$
\sum_{k=1}^{K}\tilde\theta_k\tilde P_k(\{u,v\})
=\sum_{k=1}^{K}\frac{\bar\theta_k(1-\psi_k)}{\nu}\cdot\frac{2\phi_k(u)\phi_k(v)}{1-\psi_k}
=\frac{2P(u,v)}{\nu},
$$
and $\sum_k\tilde\theta_k=1$. The kernel restricted to distinct pairs is therefore model~\eqref{eq:pooled-topic-mixture} with topics $P_k=\tilde P_k$ and pooled weights $\tilde\theta_k$. For a given $\Phi$, the two sets of weights determine each other, since $\bar\theta_k$ is proportional to $\tilde\theta_k/(1-\psi_k)$. In both parametrizations the posterior probability of topic $k$ for the biterm $\{u,v\}$ is $\bar\theta_k\phi_k(u)\phi_k(v)/\sum_j\bar\theta_j\phi_j(u)\phi_j(v)$, because the factors $1-\psi_k$ and $\nu$ cancel. Finally, the pairwise composite log likelihood of the pooled biterms is $\sum_{u<v}n_{uv}\log\{2P(u,v)/\nu\}=L+M\log 2-M\log\nu$.

\textit{Part (b).} Renormalized in the same way, the alternative gives the pair $\{u,v\}$ probability $2P^\ast(u,v)/\nu^\ast$; here $\nu^\ast>0$, because the alternative induces a distribution of distinct pairs. The two biterm distributions are therefore equal if and only if
$$
P^\ast(u,v)=\omega\,P(u,v)\quad\text{for all }u\neq v,\qquad\text{where }\omega=\nu^\ast/\nu>0.
$$
We refer to this as the scale relation. Let $K^\ast\le K$ be the number of alternative topics, and for a class $u$ let $\mathcal{J}(u)=\{j\le K^\ast:\phi^\ast_j(u)>0\}$ be the set of alternative topics that give $u$ positive probability. Recall that every $\bar\theta_k$ and every $\bar\theta^\ast_j$ is positive.

\emph{Step 1: anchors of different topics share no alternative topic.} Let $a$ be an anchor of topic $k$ and $b$ an anchor of topic $l\neq k$. Every term of $P(a,b)=\sum_m\bar\theta_m\phi_m(a)\phi_m(b)$ is zero, because $\phi_m(a)=0$ for $m\neq k$ and $\phi_k(b)=0$. By the scale relation, $P^\ast(a,b)=\sum_j\bar\theta^\ast_j\phi^\ast_j(a)\phi^\ast_j(b)=0$, so $\phi^\ast_j(a)\phi^\ast_j(b)=0$ for every $j$; that is, $\mathcal{J}(a)\cap\mathcal{J}(b)=\emptyset$.

\emph{Step 2: every anchor has an alternative topic.} Let $a$ and $a'$ be two anchors of topic $k$. Then $P(a,a')=\bar\theta_k\phi_k(a)\phi_k(a')>0$, so $P^\ast(a,a')>0$ and $\phi^\ast_j(a)\phi^\ast_j(a')>0$ for some $j$. In particular, $\mathcal{J}(a)$ is not empty.

\emph{Step 3: matching the topics.} Pick one anchor $a_k$ of each topic $k$. By Steps~1 and~2, $\mathcal{J}(a_1),\ldots,\mathcal{J}(a_K)$ are $K$ nonempty, pairwise disjoint subsets of $\{1,\ldots,K^\ast\}$. Since $K^\ast\le K$, this forces $K^\ast=K$ and $\mathcal{J}(a_k)=\{\sigma(k)\}$ for a permutation $\sigma$ of $\{1,\ldots,K\}$. Any other anchor $a$ of topic $k$ has $\mathcal{J}(a)$ nonempty and disjoint from $\{\sigma(l)\}$ for every $l\neq k$, so $\mathcal{J}(a)=\{\sigma(k)\}$ as well. After relabeling the alternative topics we may take $\sigma$ to be the identity. Then, under $\Phi^\ast$ too, each anchor of topic $k$ has positive probability only under topic $k$.

\emph{Step 4: the topic distributions.} Let $a$ be an anchor of topic $k$ and $v\neq a$. Only topic $k$ contributes to $P(a,v)$ and, by Step~3, to $P^\ast(a,v)$, so the scale relation reads
$$
\bar\theta^\ast_k\phi^\ast_k(a)\phi^\ast_k(v)=\omega\,\bar\theta_k\phi_k(a)\phi_k(v).
$$
Hence $\phi^\ast_k(v)=\zeta_a\phi_k(v)$ for every $v\neq a$, with $\zeta_a=\omega\bar\theta_k\phi_k(a)/\{\bar\theta^\ast_k\phi^\ast_k(a)\}>0$. The same argument for a second anchor $a'$ of topic $k$ gives $\phi^\ast_k(v)=\zeta_{a'}\phi_k(v)$ for every $v\neq a'$. Topic $k$ gives positive probability to a third class $w\notin\{a,a'\}$, and evaluating both relations at $w$ gives $\zeta_a=\zeta_{a'}$. Every class differs from $a$ or from $a'$, so $\phi^\ast_k=\zeta_a\phi_k$, and summing over classes gives $\zeta_a=1$. Thus $\phi^\ast_k=\phi_k$.

\emph{Step 5: the topic weights.} With $\phi^\ast_k=\phi_k$, the display in Step~4 at $v=a'$ gives $\bar\theta^\ast_k=\omega\bar\theta_k$ for every $k$. Summing over $k$ gives $\omega=1$, so $\bar\theta^\ast=\bar\theta$. \hfill$\square$

\textit{The conditions.} The condition in part~(b) is a biterm version of the anchor-word (separability) condition of \citet{aroraetal2012learning}, which asks for one anchor word per topic. A pooled biterm never pairs a class with itself, so the diagonal entries $P(c,c)$ of the kernel are never observed, and neither of the two extra conditions can simply be dropped. If topic $k$ gives positive probability only to its two anchors $a$ and $a'$, then $\tilde P_k$ is the point mass on $\{a,a'\}$ for every value of $\phi_k(a)$ in $(0,1)$, and $\bar\theta$ can be adjusted, with $\bar\theta_j$ proportional to $\tilde\theta_j/(1-\psi_j)$, so that $\tilde\theta$, and with it the biterm distribution, stays the same. With one anchor per topic, take $K=2$, let topic~1 give positive probability to the classes $a$, $v$, and $w$, and let topic~2 give positive probability to $b$, $v$, and $w$. These parameter values form an open subset of $\mathbb{R}^5$ ($\bar\theta_1$ and two free probabilities for each topic), while the biterm distribution, which charges the five pairs other than $\{a,b\}$, has four free coordinates. By invariance of domain, a continuous map from an open subset of $\mathbb{R}^5$ into $\mathbb{R}^4$ cannot be one-to-one, so two distinct parameter values with these supports induce the same biterm distribution; relabeling cannot explain this, because the anchors $a$ and $b$ tell the two topics apart.

\subsection{Proof of Proposition~\ref{prop:prev}}
\label{app:proof-prev}

{\flexiblelines[1em]
Write $f=\sum_l\tilde\theta_l\tilde P_l$ for the pooled biterm distribution, so that $P(k\mid B)=\tilde\theta_k\tilde P_k(B)/f(B)$ for every pair $B$ with $f(B)>0$. By~\eqref{eq:doc-weights}, $\widehat\theta_{dk}$ is the average of $P(k\mid B)$ over the $|\mathcal{P}_d|$ biterms of paper $d$, each of which has distribution $\sum_j\theta_{dj}\tilde P_j$ given $\theta_d$ and $m_d$. Linearity of expectation, which needs no independence between these biterms, gives
$$
\mathrm{E}(\widehat\theta_{dk}\mid\theta_d,m_d)=\sum_{j=1}^{K}\theta_{dj}\sum_B\tilde P_j(B)\,P(k\mid B)=(A\theta_d)_k .
$$
The columns of $A$ sum to one because $\sum_kP(k\mid B)=1$ for every $B$. Moreover, $A=\mathrm{diag}(\tilde\theta)\,G$, where $G_{kj}=\sum_B\tilde P_k(B)\tilde P_j(B)/f(B)$; $G$ is the Gram matrix of the vectors $\tilde P_k/\sqrt f$ and is therefore positive semidefinite. Hence $A$ is similar to $\mathrm{diag}(\tilde\theta)^{1/2}G\,\mathrm{diag}(\tilde\theta)^{1/2}$, so its eigenvalues are real and nonnegative, and they are at most one because $A$ is nonnegative with columns summing to one. Next, $(A\tilde\theta)_k=\tilde\theta_k\sum_B\tilde P_k(B)=\tilde\theta_k$, because $\sum_j\tilde\theta_j\tilde P_j=f$. If no two topics give positive probability to the same pair, then $P(k\mid B)=1$ on the support of $\tilde P_k$, so $A=I$. Conversely, $A_{kk}=1$ forces $P(k\mid B)=1$ on the support of $\tilde P_k$, so no other topic gives positive probability to those pairs. Finally, $G$ is nonsingular when $\tilde P_1,\ldots,\tilde P_K$ are linearly independent. Under the conditions of Proposition~\ref{prop:btm}(b), the pair formed by two anchors of topic $k$ has positive probability under $\tilde P_k$ alone, so the $\tilde P_k$ are linearly independent, and $A=\mathrm{diag}(\tilde\theta)\,G$ is nonsingular because every $\tilde\theta_k$ is positive. \hfill$\square$
\par}

\begingroup
\makeatletter\let\section\old@section\makeatother
\renewcommand{\bibfont}{\normalsize\RaggedRight}

\endgroup

\clearpage
\setcounter{section}{0}
\renewcommand{\thesection}{S.\arabic{section}}
\renewcommand{\theHsection}{supp.\arabic{section}}
\renewcommand{\theHsubsection}{\theHsection.\arabic{subsection}}
\pagenumbering{arabic}
\renewcommand{\thepage}{S\arabic{page}}
\phantomsection\label{supp:start}

\begin{center}
  {\LARGE\bfseries Supplemental Appendix\par}
\end{center}
\medskip

\setcounter{table}{0}
\renewcommand{\thetable}{S\arabic{table}}
\setcounter{figure}{0}
\renewcommand{\thefigure}{S\arabic{figure}}
\renewcommand{\theHtable}{supp.\arabic{table}}
\renewcommand{\theHfigure}{supp.\arabic{figure}}

\begin{quotation}
Section~\ref{app:data-sample-construction} documents the selection of methodological papers from thirteen journals. Section~\ref{app:concept-construction} follows the construction of concept classes and paper-level topic weights. Section~\ref{app:stability-robustness} assesses repeatability and sensitivity to initialization and clustering order. Section~\ref{app:hy-correction} reports corrected prevalence estimates and bootstrap intervals.
\end{quotation}

\section{Data and sample construction}
\label{app:data-sample-construction}
This section documents the research texts, paper-selection procedure, and sample coverage underlying the empirical analysis.

\subsection{Data sources and research text}
\label{app:data-sources-research-text}
For each paper, the LLM reads the title and the research text, which is the abstract or, when no abstract is available, recovered contribution paragraphs.
The research text provides the context for interpreting methodological expressions and for grouping expressions that refer to the same scientific concept within the paper.

Article information was collected from JSTOR, ScienceDirect, Wiley, and Cambridge Core.
We use abstracts as the research text when they are available.
For papers without an available abstract, we recover passages describing the conclusions or contributions from the article text, primarily from the introduction and, in a small number of cases, from the conclusion.
For each recovered passage, we record its source section, PDF page, and location within the article.

\subsection{Selection of methodological papers}
\label{app:methodological-paper-selection}

We use an LLM (\texttt{gpt-5.6-luna}) to classify each record by document type and, for research papers, to judge from the title and available research text whether the primary contribution advances econometric theory or methodology.
The first-round screening leaves 4,521 records unresolved.
We review these records manually and select 2,601 of them as methodological papers.
The final selection combines the first-round decisions with the manual decisions for the unresolved records.

The prompt used for first-round paper selection is reproduced in Section~\ref{app:prompt-paper-selection} of the Online Appendix.

\subsection{Sample coverage}
\label{app:sample-coverage}

The collected records contain 30,931 items.
Figure~\ref{fig:annual-selection-coverage}(a) uses the 29,162 records that remain after 1,769 document-type exclusions. Panel~(b) uses the 27,458 records identified as research papers, of which 26,561 have usable research text and 897 lack it.
After methodological screening and restriction to papers with stored concept-extraction records, the corpus for concept construction contains 8,995 methodological papers: 8,732 with abstracts and 263 with recovered contribution paragraphs.
Of these papers, 3,466 were published in 1980--2000 and 5,529 in 2001--2020.
The 8,911 papers that keep at least one concept class after concept construction form the estimation sample (Section~\ref{app:matrix-construction}).

\subsection{Journal-level sample description}
\label{app:journal-level-description}

Table~\ref{tab:journal-level-summary} reports sample composition
and research-text availability by journal.

\begin{table}[htbp]
\centering
\scriptsize
\setlength{\tabcolsep}{4pt}
\caption{Journal-level corpus composition and research-text availability}
\label{tab:journal-level-summary}
\begin{tabularx}{\linewidth}{@{}Yrrrrrrr@{}}
\toprule
Journal & Records & \shortstack{Methodological\\papers}
& \shortstack{Methodological\\share} & \shortstack{Usable\\abstracts}
& \shortstack{Recovered\\paragraphs}
& \shortstack{Records with\\research text}
& \shortstack{Text\\coverage} \\
\midrule
Journal of Econometrics & 3,821 & 3,375 & 90.7\% & 3,726 & 43 & 3,769 & 98.6\% \\
Econometric Theory & 1,961 & 1,325 & 84.3\% & 1,481 & 1 & 1,482 & 75.6\% \\
Journal of Business \& Economic Statistics & 1,719 & 1,187 & 73.7\% & 1,614 & 18 & 1,632 & 94.9\% \\
Econometrica & 2,432 & 710 & 31.9\% & 2,177 & 122 & 2,299 & 94.5\% \\
Journal of Applied Econometrics & 1,284 & 514 & 50.3\% & 1,050 & 3 & 1,053 & 82.0\% \\
The Review of Economics and Statistics & 2,536 & 423 & 16.8\% & 2,252 & 222 & 2,474 & 97.6\% \\
The Econometrics Journal & 445 & 398 & 94.5\% & 426 & 0 & 426 & 95.7\% \\
International Economic Review & 2,295 & 311 & 13.7\% & 1,774 & 330 & 2,104 & 91.7\% \\
The Review of Economic Studies & 2,031 & 256 & 12.8\% & 1,820 & 143 & 1,963 & 96.7\% \\
The American Economic Review & 7,796 & 190 & 2.6\% & 4,538 & 1,756 & 6,294 & 80.7\% \\
Quantitative Economics & 249 & 144 & 57.8\% & 249 & 0 & 249 & 100.0\% \\
Journal of Political Economy & 2,469 & 121 & 5.4\% & 1,940 & 105 & 2,045 & 82.8\% \\
The Quarterly Journal of Economics & 1,893 & 41 & 2.2\% & 1,672 & 156 & 1,828 & 96.6\% \\
\midrule
Total & 30,931 & 8,995 & 30.8\% & 24,719 & 2,899 & 27,618 & 89.3\% \\
\bottomrule
\end{tabularx}

\medskip
\begin{minipage}{\linewidth}
\footnotesize
\textit{Notes:} ``Records'' counts all collected records for each journal, including records excluded by document type.
``Methodological papers'' counts the papers in the concept-construction corpus (8,995 in total). ``Methodological share'' divides that count by the number of records remaining after document-type exclusions.

``Usable abstracts'' counts records with an abstract used as research text. ``Recovered paragraphs'' counts records for which a contribution paragraph was recovered because a usable abstract was unavailable.
``Records with research text'' is the sum of these two counts.
``Text coverage'' divides that sum by all collected records.
\end{minipage}
\end{table}

\section{Implementation details}
\label{app:concept-construction}

This section gives the implementation details of concept construction (Section~\ref{sec:ConceptConstruction}) and of the BTM analysis (Section~\ref{sec:recovery}), following the steps from research text to concept matrices and paper-level topic weights.
Stability checks are collected in Section~\ref{app:stability-robustness}, and the full prompts appear in Section~\ref{app:prompts} of the Online Appendix.

\subsection{Expression extraction and within-paper grouping}
\label{app:research-text-expression-groups}

The LLM reads each paper's title and research text and identifies expressions referring to econometric and statistical concepts, such as models, estimators, tests, assumptions, and statistical properties.
It records these expressions as they appear in the text.

Within each paper, the LLM groups expressions that refer to the same concept and assigns each group a provisional standardized name.
This includes grouping spelling variants, singular and plural forms, and abbreviations with their corresponding full forms.
When a longer expression contains several independently meaningful concepts, the LLM separates them.
Established technical names are kept together when their meaning depends on the complete expression.

The extraction procedure ends with an LLM review in three passes: an inventory check, an eligibility check, and a consolidation check.
The inventory check compares the initial concept list with the source text, corrects entries, and adds omitted concepts. The eligibility check applies the inclusion criteria to each candidate. The consolidation check merges variants of the same concept, splits composite expressions when the resulting concepts preserve their methodological content, and counts distinct occurrences for each final concept.

For each expression group, we save its provisional standardized name, the original expressions and their individual occurrence counts, and the total count for the group.
The prompts instruct the LLM to count a longer expression and a shorter expression within it only once when both are assigned to the same group.
For example, if ``instrumental variables estimation'' and ``instrumental variables'' are extracted from the same phrase and assigned to the same group, they count as one occurrence.
Each record includes a paper identifier linking it to the source paper's title, publication year, and research text.
Each expression group is stored with the identifier of the paper from which it was extracted, allowing each group to be traced back to its source text.

We use GPT-5.6 Luna (\texttt{gpt-5.6-luna}) for expression extraction, within-paper grouping, and review.
Each paper is processed separately using its title and research text.
The extraction and review prompts are reproduced in Sections~\ref{app:prompt-extraction} and~\ref{app:prompt-review} of the Online Appendix.

\subsection{Contextual descriptions and aggregation by name}
\label{app:contextual-descriptions}

For each expression group, GPT-5.6 Luna (\texttt{gpt-5.6-luna}) generates a definition using the group's provisional standardized name, the paper's research text, and the group's original expressions.
Each distinct expression is listed once, with at most eight expressions included.
Definitions are generated separately for groups in different papers, including those with the same provisional name.
The prompt asks for a complete, self-contained sentence explaining what the concept is, the methodological problem or object it addresses, and a key feature that identifies it.
We encode each definition using OpenAI's \texttt{text-embedding-3-small} model and normalize the resulting vector to unit length, following Section~\ref{sec:ConceptConstruction}.

We collect the definition vectors of groups with the same provisional name, after normalizing character-level differences such as capitalization, whitespace, and hyphenation.
Each group contributes one vector with equal weight.
Repeated expressions within a group contribute to its occurrence count but do not increase its weight in the vector average.
We take the arithmetic mean of the normalized group vectors and normalize the mean to unit length, following the aggregation formula in Section~\ref{sec:ConceptConstruction}.
This gives one aggregated vector $\boldsymbol{v}_\ell^{\mathrm{agg}}$ for each distinct provisional name $\ell$.

The prompt for generating contextual descriptions is reproduced in Section~\ref{app:prompt-descriptions} of the Online Appendix.

\subsection{Concept alignment and matrix construction}
\label{app:concept-alignment}

This subsection gives the details of Step~4 (alignment) and of the construction of the document--concept matrices.

\subsubsection{Sequential clustering}
\label{app:sequential-clustering}
We process provisional names in ascending order of their first year of appearance in the corpus, ordering names alphabetically within each year.
The first name starts the first cluster.
For each subsequent name, we calculate the cosine similarity between its aggregated vector and the representative vector of each existing cluster.
The name joins the most similar cluster if this similarity is at least $\eta_{\mathrm{join}}=0.80$; otherwise, it starts a new cluster.

\subsubsection{Updating representative vectors}
A new cluster uses its first member's aggregated vector as its initial representative, and the representative is updated when the second through fifth names join the cluster.
Let $\ell_{c,j}$ denote the $j$th name assigned to cluster $c$, and let $\boldsymbol{m}_{c,j}$ denote the representative after that assignment.
Starting from $\boldsymbol{m}_{c,1}=\boldsymbol{v}_{\ell_{c,1}}^{\mathrm{agg}}$, we update the representative recursively and normalize it after each update:
$$
\overline{\boldsymbol{m}}_{c,j}=\frac{(j-1)\,\boldsymbol{m}_{c,j-1}+\boldsymbol{v}_{\ell_{c,j}}^{\mathrm{agg}}}{j},
~
\boldsymbol{m}_{c,j}=\frac{\overline{\boldsymbol{m}}_{c,j}}{\|\overline{\boldsymbol{m}}_{c,j}\|_2},
~ j=2,\ldots,5.
$$
Once a cluster contains five names, its representative stays fixed for the rest of the sequential assignment; additional names can still join the cluster.

\subsubsection{Small-cluster processing}
The relatively high threshold used in the initial clustering limits cluster expansion and helps preserve distinctions between
concepts, but it can also leave many small clusters containing closely related names.
To reduce this fragmentation, we consider clusters with fewer than four names for merging into larger
clusters at a lower similarity threshold, processing small clusters in ascending order of the earliest year in which any of their member names appears in the corpus.

For each small cluster, we calculate the cosine similarity between its representative vector and the representative vectors of the clusters containing at least four names.
Each small cluster is merged as a whole into the receiving cluster with the most similar representative vector, provided that their cosine similarity is at least $\eta_{\mathrm{merge}}=0.73$.

After each successful merge, the receiving cluster's representative is recalculated by taking the equally weighted mean of the aggregated vectors of all its member names and normalizing this mean to unit length.
Subsequent comparisons use the updated representative.
Small clusters that remain unmatched are excluded.
Each retained cluster therefore contains at least four distinct provisional names.
Cluster size is measured by the number of distinct names, with each name contributing one member regardless of its occurrence count or the number of papers in which it appears.

\subsubsection{Threshold calibration}
\label{app:threshold-calibration}
We calibrate the two similarity thresholds using the empirical distribution of cosine similarities between aggregated name vectors.
We randomly sample 500,000 pairs of distinct provisional names, allowing pairs to be sampled more than once.
Each pair is drawn uniformly from the available names, and its cosine similarity is calculated using the normalized aggregated vectors.
The resulting upper quantiles are reported below:
\begin{center}
\begin{tabular}{cc}
\toprule
Upper-tail proportion & Empirical quantile \\
\midrule
0.01   & 0.5808 \\
0.005  & 0.6140 \\
0.001  & 0.6947 \\
0.0005 & 0.7276 \\
0.0001 & 0.8002 \\
\bottomrule
\end{tabular}
\end{center}
We use the 99.99th percentile (upper-tail proportion 0.0001) for sequential assignment and the 99.95th percentile (upper-tail proportion 0.0005) for small-cluster merging.
Rounded to two decimal places, these give $\eta_{\mathrm{join}}=0.80$ and $\eta_{\mathrm{merge}}=0.73$.
The lower threshold allows small clusters to join an existing cluster under a less restrictive similarity requirement.

The thresholds are tuning parameters whose values require judgment.
The empirical quantiles provide a reference for setting them without uniquely determining their values, and because every class keeps its member names and definitions, the resulting groupings can be inspected directly.

\subsubsection{Matrix construction}
\label{app:matrix-construction}
The retained clusters define the concept classes of Section~\ref{sec:ConceptConstruction}.
Using the recorded memberships, we sum each paper's extracted occurrence counts over the provisional names assigned to each retained class, which gives the counts $n_{dc}$, and set $z_{dc}=\mathbf{1}\{n_{dc}>0\}$.
Papers with at least one retained class enter the baseline analysis, which yields 8,911 papers and 2,846 concept classes.
BTM uses the binary matrix $\boldsymbol{Z}=(z_{dc})$; the Topic-SCORE comparison in Online Appendix Section~\ref{app:topicscore-comparison} uses the count matrix $\boldsymbol{N}=(n_{dc})$.

Table~\ref{tab:concept-construction-objects} reports the number of
expressions, within-paper groups, provisional names, and concept classes
at successive stages of concept construction.

\begin{table}[htbp]
\centering
\small
\caption{Data objects in the concept-construction pipeline}
\label{tab:concept-construction-objects}
\begin{tabularx}{\textwidth}{@{}P{0.40\textwidth}Yr@{}}
\toprule
Data object & Counting unit & Count \\
\midrule
Occurrences of textual expressions
& Each extracted occurrence, including repeated uses of the same expression
& $148{,}216$ \\
\addlinespace
Distinct textual expressions
& Each distinct expression counted once across the corpus
& $93{,}416$ \\
\addlinespace
Within-paper expression groups
& Each group of expressions referring to the same concept within a paper
& $98{,}594$ \\
\addlinespace
Distinct provisional standardized names
& Each distinct name assigned to a within-paper group, counted once across the corpus
& $68{,}693$ \\
\addlinespace
Corpus-level concept classes
& Each retained class of provisional standardized names
& $2{,}846$ \\
\bottomrule
\end{tabularx}

\smallskip
\begin{minipage}{\textwidth}
\footnotesize
\textit{Notes:} Step~1 groups expressions within papers and assigns provisional standardized names. Step~2 adds descriptions and vectors to these groups. Step~3 aggregates vectors across papers by provisional name, and Steps~4--5 form and label the retained concept classes. Of the 68,693 distinct provisional names, 54,326 belong to retained classes. The median retained class contains 13 distinct names (interquartile range: 8--23).
\end{minipage}
\end{table}

\subsection{BTM estimation and document-level topic weights}
\label{app:btm-estimation-stability}

This subsection describes the estimation settings and document-level topic weights for the BTM analysis in Section~\ref{sec:recovery}.
Both specifications use the same binary document--concept matrix, containing 8,911 papers and 2,846 concept classes.

\subsubsection{Number of topics}
\label{app:btm-number-of-topics}

The number of topics $K$ determines how many concept distributions the model uses to describe the corpus.
We treat it as a resolution parameter, as in Section~\ref{subsec:topics-k15}: choosing it requires judgment about the representation that is useful for the research question, training fit alone cannot establish whether the resulting topics describe methodological research usefully, and the same corpus may admit several reasonable topic structures.
We use $K=15$ for the main analysis and separately estimate a model with $K=40$ to explore a finer organization of the methodological concepts.

The two models are estimated independently, with no hierarchical constraint linking their topics.
Increasing $K$ allows more topic-specific concept distributions, and the resulting topics may reorganize concepts that appear together at $K=15$; we examine the correspondence between the models empirically through their concept distributions and paper assignments.
For each $K$, the training criterion described below selects among initializations, and the comparison of $K=15$ and $K=40$ shows how the description of research topics changes with the resolution.

\subsubsection{Estimation of BTM}
\label{app:btm-estimation}
For each paper, we form every unordered pair of distinct concept classes present in its row of $\boldsymbol{Z}$.
Let $n_{uv}$ denote the number of papers containing the pair $\{u,v\}$, with $u<v$, and let $M=\sum_{u<v}n_{uv}$
denote the total number of biterms.
The estimation sample contains 174,030 distinct pairs and 287,910 biterms. As in Section~\ref{sec:recovery}, let $\bar\theta_k$ denote the kernel weight of topic $k$ in~\eqref{eq:btm-kernel} and $\phi_k(c)$ the probability of concept class $c$ under topic $k$.
We estimate these parameters by EM with additive smoothing.

In the E-step, we calculate the posterior probability that an observed pair $\{u,v\}$ belongs to topic $k$,
$$
\gamma_{uv,k}=\frac{\bar\theta_k\phi_k(u)\phi_k(v)}{\sum_{j=1}^{K}\bar\theta_j\phi_j(u)\phi_j(v)},
$$
where $u$ and $v$ index concept classes and $j$ ranges over all $K$ topics.
Multiplying $\gamma_{uv,k}$ by $n_{uv}$ gives the expected number of occurrences of the pair assigned to topic $k$.
Summing over all unordered pairs of distinct concept classes gives $N_k=\sum_{1\leq u<v\leq C}n_{uv}\gamma_{uv,k}$,
and the expected number of appearances of concept class $c$ in pairs assigned to topic $k$ is
$$
E_{kc}=\sum\nolimits_{1\leq u<v\leq C}n_{uv}\gamma_{uv,k}\bigl[\mathbf{1}\{u=c\}+\mathbf{1}\{v=c\}\bigr].
$$
Each pair contributes once to the count of each of its two concepts, so $\sum_{c=1}^{C}E_{kc}=2N_k$.

In the M-step, we update the parameters using these expected counts:
$$
\bar\theta_k\leftarrow\frac{N_k+\alpha}{M+K\alpha},
~
\phi_k(c)\leftarrow\frac{E_{kc}+\beta}{2N_k+C\beta},
$$
where $C=2{,}846$ is the number of concept classes.
The smoothing constants $\alpha$ and $\beta$ are added to each topic count and each topic-specific concept count, respectively.
We use $\alpha=10/3$ and $\beta=0.01$ for both $K=15$ and $K=40$.

{\flexiblelines
Without smoothing, these iterations maximize the training biterm log likelihood $L$ defined below, which is the pairwise composite likelihood discussed in Section~\ref{sec:recovery}.
With smoothing, they maximize $L+\alpha\sum_k\log\bar\theta_k+\beta\sum_{k,c}\log\phi_k(c)$, which gives posterior-mode estimates under Dirichlet priors.
\par}

\textit{Fitted mass on repeated pairs.} By Proposition~\ref{prop:btm}(a) of the main text, the product kernel renormalized over pairs of distinct classes is the pooled mixture model, with the same biterm posteriors, and its pairwise composite log likelihood is $L+M\log 2-M\log\nu$, where $\nu=1-\sum_k\bar\theta_k\psi_k$ and $\psi_k=\sum_c\phi_k(c)^2$. The criterion $L$ therefore differs from this log likelihood by a constant and by $-M\log\nu$. Per biterm, this term is $-\log\nu\approx\sum_k\bar\theta_k\psi_k$, the probability that the kernel gives to repeated pairs, and its pull on a given topic depends on that topic's own concentration. For a topic that shares no pair of classes with another topic, the criterion separates across topics and is maximized by matching the expected number of appearances of each class in the topic's biterms, $2\phi_k(c)\{1-\phi_k(c)\}/(1-\psi_k)$. Its population maximizer is then $\phi_k(c)\{1-\phi_k(c)\}/(1-\psi_k)$, with kernel weight $\tilde\theta_k$, so the pull changes each $\phi_k(c)$ by a relative amount of at most $\max_c\phi_k(c)/(1-\psi_k)$. Because $x(1-x)$ is increasing on $[0,1/2]$ and symmetric about $1/2$, it never reverses the ranking of the topic's concepts. For the selected models, the fitted mass $\sum_k\widehat{\bar\theta}_k\widehat\psi_k$ is 0.006644 at $K=15$ and 0.010166 at $K=40$, and the largest $\widehat\psi_k$ is 0.009778 (T13) and 0.016961 (T16).
Conditioning on distinct pairs thus removes 0.66 and 1.02 percent of the fitted mass. The corresponding terms $-\log\widehat\nu$ are 0.00667 and 0.01022 per biterm.

\subsubsection{Initialization and convergence}
Each specification uses 200 initializations. The random seeds are $s_i=2026+1009i,
~ i=0,\ldots,199$. At the start of each run, we randomly generate initial topic probabilities that sum to one, using a $\operatorname{Dirichlet}(1,\ldots,1)$ distribution.
To initialize the topic-specific concept probabilities, we count how often each concept appears in the pooled concept pairs, add one to each count, and normalize the counts.
For each topic, we multiply this common distribution by independent lognormal draws with log mean zero and log standard deviation $0.75$, then normalize the resulting probabilities.

After each iteration, we calculate the training biterm log likelihood,
$$
L=\sum_{u<v}n_{uv}\log\left(\sum_{k=1}^{K}\bar\theta_k\phi_k(u)\phi_k(v)\right).
$$ Let $L^{(q)}$ denote this value after iteration $q$.
A run stops when
$$
\frac{|L^{(q)}-L^{(q-1)}|}
{\max\{1,|L^{(q-1)}|\}}
<10^{-8},
$$
or when it reaches 8,000 iterations.
All 200 runs for each value of $K$ satisfied the convergence criterion. For each $K$, we report the converged run with the highest training biterm log likelihood among all 200 initializations.
The selected seeds are 28260 for $K=15$ and 178601 for $K=40$. The stability of recovered topics across high-scoring initializations is examined in Section~\ref{app:btm-initialization-stability}.

\subsubsection{Document-level topic weights}
\label{app:btm-document-proportions}

After selecting the fitted model, we calculate topic weights for each paper from the estimates $\widehat{\bar\theta}_k$ and $\widehat\phi_k(c)$.
For paper $d$, let 
$\mathcal{P}_d=\bigl\{\{u,v\}:1\leq u<v\leq C,\ z_{du}=z_{dv}=1\bigr\}$
be the set of unordered pairs of distinct concept classes present in the paper, each counted once, where $z_{dc}=1$ if concept class $c$ appears in paper $d$.

For a paper containing at least two concept classes, the weight on topic $k$ is
$$
\widehat{\theta}_{dk}=\frac{1}{|\mathcal{P}_d|}\sum_{\{u,v\}\in\mathcal{P}_d}\frac{\widehat{\bar\theta}_k\widehat\phi_k(u)\widehat\phi_k(v)}{\sum_{j=1}^{K}\widehat{\bar\theta}_j\widehat\phi_j(u)\widehat\phi_j(v)},
$$
which is equation~\eqref{eq:doc-weights} of the main text.
Each pair receives a posterior topic distribution, and the paper's topic weights are the average of these distributions; under the binary input, every distinct pair receives equal weight within the paper.
As Section~\ref{sec:recovery} explains, this average is one EM update of the paper-level weights $\theta_d$ in model~\eqref{eq:topic-mixture}, started from the pooled weights $\widehat{\tilde\theta}$, with the topics held at their fitted values $\widehat{\tilde P}_k$.

There are 236 papers containing only one retained concept class. For such a paper, with concept $u$, we set
$$
\widehat{\theta}_{dk}=\frac{\widehat{\bar\theta}_k\widehat\phi_k(u)}{\sum_{j=1}^{K}\widehat{\bar\theta}_j\widehat\phi_j(u)},
$$
the posterior of its class under the kernel weights, the analogue of the rule for biterms.
These papers contribute no pairs during estimation but receive topic weights from the fitted model.
Every paper in the analysis sample contains at least one retained concept class.

The resulting weights sum to one for each paper.
Annual topic prevalence is the average of these weights over the papers in the relevant year and journal group, with each paper weighted equally (Section~\ref{subsec:empirical-results}).
For paper counts by dominant topic and the correspondence between the $K=15$ and $K=40$ models, we assign each paper to the topic with the largest weight,
$$
\widehat{k}_d=\operatorname*{arg\,max}_{k=1,\ldots,K}\widehat{\theta}_{dk}.
$$
All document-level calculations use the selected model's estimates.

\section{Stability and robustness}
\label{app:stability-robustness}

We assess the repeatability of concept extraction (Section~\ref{app:extraction-grouping-stability}), stability across BTM initializations (Section~\ref{app:btm-initialization-stability}), and sensitivity to clustering order (Section~\ref{app:clustering-order-sensitivity}).
Online Appendix Section~\ref{oa:benchmarks} compares these estimates with a word-based BTM and with Topic-SCORE.

\subsection{Repeatability of extraction and within-paper grouping}
\label{app:extraction-grouping-stability}

{\flexiblelines
Because expression extraction and within-paper grouping rely on large language models, we evaluate the repeatability of Step~1 across independent runs and alternative model families. We assess stability along two dimensions. The first is \emph{expression-selection stability}: whether repeated runs identify the same portions of the research text as methodological expressions. The second is \emph{within-paper grouping stability}: whether extracted expressions supported by shared textual evidence are organized into the same within-paper concept groups. We measure expression-selection stability using Token F1 and within-paper grouping stability using co-assignment F1. Both measures lie between zero and one, with higher values indicating greater agreement.
\par}

\subsubsection{Experimental design}
We draw a fixed sample of 200 papers and process each paper five times using GPT-5.6 Luna (\texttt{gpt-5.6-luna}, the baseline model in our main analysis) and five times using Qwen3.7-Flash. We give both models the same instructions for extraction, within-paper grouping, and three-pass review (Section~\ref{app:research-text-expression-groups}). Each run processes papers independently at temperature $0.01$. To maintain a balanced sample across all within- and cross-model comparisons, we restrict the analysis to the $N=191$ papers for which all ten runs return non-empty structured outputs.\footnote{Across the five runs, GPT returns valid non-empty outputs for 194--197 papers per run and Qwen for 199--200 papers per run. Apart from a single GPT response with malformed JSON (and zero API or network failures), excluded cases occur when a run finds no expression in the supplied research text that satisfies the concept-eligibility criteria, yielding an empty inventory.}

\subsubsection{Measures of agreement}
For paper $d$ and run $\rho$, where a run is a model together with a run number, let $A_{d\rho}$ denote the set of extracted raw-form occurrences.
Each occurrence $o=(u,a,b)$ is located by its source-unit identifier $u$ and its token start and end positions $a$ and $b$, corresponding to the token set $I(o)=\{(u,t):a\leq t<b\}$.
The complete token footprint selected in run $\rho$ is the union across all extracted occurrences, $T_{d\rho}=\bigcup_{o\in A_{d\rho}}I(o)$.

To evaluate expression-selection stability between two runs $\rho$ and $\rho'$, we compare their token footprints $T_{d\rho}$ and $T_{d\rho'}$.
Token precision, recall, and F1 for paper $d$ are
$$
P^{\mathrm{tok}}_{d\rho\rho'}=\frac{|T_{d\rho}\cap T_{d\rho'}|}{|T_{d\rho'}|},
~
R^{\mathrm{tok}}_{d\rho\rho'}=\frac{|T_{d\rho}\cap T_{d\rho'}|}{|T_{d\rho}|},
~
F^{\mathrm{tok}}_{d\rho\rho'}=\frac{2|T_{d\rho}\cap T_{d\rho'}|}{|T_{d\rho}|+|T_{d\rho'}|},
$$
with $F^{\mathrm{tok}}_{d\rho\rho'}=1$ if both footprints are empty and $0$ if only one is empty.
Token F1 accommodates minor differences in phrase boundaries, grammatical number, hyphenation, and expression length whenever two runs select substantially overlapping regions of the source text.

To evaluate within-paper grouping stability, we first align expressions across two runs and then test whether aligned expressions are assigned to the same within-paper concept group. This two-step construction separates variation in expression selection from variation in the grouping decision itself.

Specifically, for each distinct extracted expression $x$ in run $\rho$, let $\operatorname{Occ}_{d\rho}(x)\subseteq A_{d\rho}$ denote its occurrences in paper $d$, and let
$$
S_{d\rho}(x)=\bigcup_{o\in\operatorname{Occ}_{d\rho}(x)}I(o)
$$
denote the union of source-token positions covered by $x$.
Given two runs $\rho$ and $\rho'$, we construct a bipartite expression graph in which an expression $x$ from run $\rho$ is connected to an expression $x'$ from run $\rho'$ whenever their token footprints satisfy
$$
\operatorname{CO}\bigl(S_{d\rho}(x),S_{d\rho'}(x')\bigr)=\frac{|S_{d\rho}(x)\cap S_{d\rho'}(x')|}{\min\{|S_{d\rho}(x)|,|S_{d\rho'}(x')|\}}\geq 0.5.
$$
This overlap criterion accommodates boundary differences between core terms and longer phrases, such as ``instrumental variables'' and ``instrumental variables estimator.''

Each two-sided connected component of this bipartite graph defines a matched expression component $h$.
Let
$$
\mathcal{M}_{dp}=\{h_1,\ldots,h_{J_{dp}}\},~ p=(\rho,\rho'),
$$
denote the set of matched expression components for paper $d$ and run pair $p$.
Each component $h\in\mathcal{M}_{dp}$ represents a source-text expression unit identified in both runs (and may include multiple overlapping surface variants from either run).

For each matched component $h$, let $\Gamma_{d\rho}(h)$ denote the set of within-paper concept groups in run $\rho$ to which the expressions in $h$ are assigned.
For every unordered pair of distinct matched components $\{h_i,h_j\}$ ($1\leq i<j\leq J_{dp}$), define the co-assignment indicator
$
\kappa_{d\rho}(h_i,h_j)=\mathbf{1}\bigl\{\Gamma_{d\rho}(h_i)\cap\Gamma_{d\rho}(h_j)\neq\varnothing\bigr\}$,
so that $\kappa_{d\rho}(h_i,h_j)=1$ when expressions in $h_i$ and $h_j$ are placed into at least one common within-paper concept group.
Let
$$
\mathcal{Q}_{d\rho}=\bigl\{\{h_i,h_j\}:1\leq i<j\leq J_{dp},\ \kappa_{d\rho}(h_i,h_j)=1\bigr\}
$$
denote the set of co-assigned component pairs in run $\rho$, with $\mathcal{Q}_{d\rho'}$ defined analogously for run $\rho'$.

{\flexiblelines
Taking run $\rho$ as the reference and run $\rho'$ as the comparison, paper-level co-assignment precision, recall, and F1 are
$$
P^{\mathrm{co}}_{dp}=\frac{|\mathcal{Q}_{d\rho}\cap\mathcal{Q}_{d\rho'}|}{|\mathcal{Q}_{d\rho'}|},
~
R^{\mathrm{co}}_{dp}=\frac{|\mathcal{Q}_{d\rho}\cap\mathcal{Q}_{d\rho'}|}{|\mathcal{Q}_{d\rho}|},
~
F^{\mathrm{co}}_{dp}=\frac{2|\mathcal{Q}_{d\rho}\cap\mathcal{Q}_{d\rho'}|}{|\mathcal{Q}_{d\rho}|+|\mathcal{Q}_{d\rho'}|}.
$$
When both runs keep all matched expression components in separate groups ($\mathcal{Q}_{d\rho}=\mathcal{Q}_{d\rho'}=\varnothing$), we set $F^{\mathrm{co}}_{dp}=1$ because the two runs make identical grouping decisions; when only one co-assignment set is empty, $F^{\mathrm{co}}_{dp}=0$.
Papers with $J_{dp}<2$ contain no pairwise grouping decisions and are excluded from the co-assignment average.
Co-assignment F1 thus directly evaluates whether pairs of expressions identified in both runs are consistently grouped together, whereas Token F1 evaluates the stability of the extracted expression footprint as a whole.
\par}

For each run pair $p$, Token F1 is macro-averaged across all $N=191$ papers, and co-assignment F1 is macro-averaged across the subset of evaluable papers $\mathcal{D}^{\mathrm{co}}_p=\{d:J_{dp}\geq 2\}$:
$$
\overline{F}^{\mathrm{tok}}_p
=
\frac{1}{N}
\sum_{d=1}^{N}F^{\mathrm{tok}}_{dp},
~
\overline{F}^{\mathrm{co}}_p
=
\frac{1}{|\mathcal{D}^{\mathrm{co}}_p|}
\sum_{d\in\mathcal{D}^{\mathrm{co}}_p}
F^{\mathrm{co}}_{dp}.
$$
Paper-level macro-averaging gives equal weight to each paper regardless of abstract length or concept density. Five runs per model yield $\binom{5}{2}=10$ within-model run pairs for each model and $5\times5=25$ GPT--Qwen run pairs.

\begin{table}[htbp]
\centering
\caption{Stability of expression selection and within-paper grouping}
\label{tab:expression-grouping-stability}
\small
\setlength{\tabcolsep}{3pt}
\begin{tabular}{@{}llcccc@{}}
\toprule
Metric
& Comparison
& Run pairs
& \shortstack{Mean\\papers}
& Mean $\pm$ SD
& Range \\
\midrule
Token F1
& GPT within-model
& 10 & 191.0
& $0.817 \pm 0.005$
& $[0.808,0.825]$ \\

& Qwen within-model
& 10 & 191.0
& $0.820 \pm 0.006$
& $[0.810,0.827]$ \\

& GPT--Qwen cross-model
& 25 & 191.0
& $0.744 \pm 0.009$
& $[0.728,0.762]$ \\[3pt]

Co-assignment F1
& GPT within-model
& 10 & 182.7
& $0.853 \pm 0.024$
& $[0.813,0.896]$ \\

& Qwen within-model
& 10 & 179.5
& $0.868 \pm 0.021$
& $[0.838,0.893]$ \\

& GPT--Qwen cross-model
& 25 & 178.9
& $0.779 \pm 0.021$
& $[0.734,0.816]$ \\
\bottomrule
\end{tabular}

\medskip
\begin{minipage}{0.96\linewidth}
\footnotesize
\textit{Notes:} Results use the balanced sample of $N=191$ papers across five independent runs of GPT-5.6 Luna and five runs of Qwen3.7-Flash. ``Mean papers'' reports the average number of papers entering each run-pair macro average (all 191 papers for Token F1, and papers with $J_{dp}\geq 2$ matched expression components for co-assignment F1). Because run pairs share papers and individual runs, standard deviations describe dispersion across run-pair averages rather than independent-sampling standard errors. GPT--Qwen run pairs measure agreement across models given the same task instructions.
\end{minipage}
\end{table}

\subsubsection{Results}
Table~\ref{tab:expression-grouping-stability} summarizes agreement across run pairs.
Across the ten run pairs within each model, mean Token F1 is $0.817$ (range $0.808$--$0.825$) for GPT and $0.820$ (range $0.810$--$0.827$) for Qwen. Across the 25 GPT--Qwen run pairs, mean Token F1 is $0.744$ (range $0.728$--$0.762$).

Mean co-assignment F1 is $0.853$ (range $0.813$--$0.896$) within GPT, $0.868$ (range $0.838$--$0.893$) within Qwen, and $0.779$ (range $0.734$--$0.816$) across GPT--Qwen run pairs.
For each run pair, this measure is averaged over papers with at least two matched expression components. A paper receives a score of one when neither run groups any pair of matched components together.

With the same task instructions, agreement is higher between runs of the same model than between GPT and Qwen for both expression selection and within-paper grouping.

\subsection{Stability across BTM initializations}
\label{app:btm-initialization-stability}
For each $K$, we rank the 200 converged BTM runs by their training biterm log likelihood.
We use the highest-scoring run as the reference and compare its topics with those from the runs ranked second through tenth.
These nine comparisons measure agreement among high-scoring fits to the same corpus.

For each comparison run, we compute the cosine similarity between every reference topic and every topic in that run, using their probability vectors over all 2,846 concept classes.
We use the Hungarian algorithm to find the one-to-one assignment that maximizes the sum of these similarities.
A reference topic counts as recovered in a run if its assigned counterpart has a cosine similarity of at least $0.90$.
We classify a topic as stable if it is recovered in at least seven of the nine comparison runs.

At $K=15$, all fifteen reference topics are recovered in every comparison run.
At $K=40$, 26 of the forty reference topics meet the stability criterion.
Online Appendix Sections~\ref{app:topics-k15} and~\ref{app:topics-k40} give the number
of successful matches for each topic.

We use near-anchors as an empirical diagnostic for the anchor condition in Proposition~\ref{prop:btm}(b). We hold the fitted topic probabilities and the 95 percent exclusivity cutoff fixed and vary the minimum number of distinct papers containing a class. At the five-paper minimum, all 15 broad topics have at least two near-anchors and 18 of the 40 fine topics have fewer than two. At the ten-paper minimum, broad topics T1, T4, and T9 have no near-anchors, and T8 has one.
\begin{center}\small
\setlength{\tabcolsep}{5pt}
\begin{tabular}{@{}rrrr@{}}\toprule
Minimum & Eligible & $K=15$: fewest near-anchors & $K=40$: topics with\\
papers & classes & in any topic & fewer than two\\ \midrule
1 & 2,846 & 5 & 15 of 40\\
5 & 2,418 & 2 & 18 of 40\\
10 & 1,703 & 0 & 28 of 40\\ \bottomrule
\end{tabular}
\end{center}
{\flexiblelines
The four-name requirement in concept construction counts distinct provisional names; several can come from the same paper. A five-paper minimum requires recurrence across papers while retaining 715 classes observed in five to nine papers.
\par}

Among the 14 fine topics that fall short of the seven-of-nine stability criterion, seven have fewer than two near-anchors at the five-paper minimum and 11 do at the ten-paper minimum. The stability criterion measures agreement across initializations on the same corpus. The near-anchor count describes exclusivity in one fitted model.

\subsection{Sensitivity to clustering order}
\label{app:clustering-order-sensitivity}

Cluster assignments can depend on processing order because each name is compared with the cluster representatives available when it enters the procedure.
Small-cluster merging can also introduce order dependence because each successful merge updates the receiving cluster's representative.
We assess these effects using all 68,693 provisional names, holding their aggregated vectors and all clustering parameters fixed.

\subsubsection{Perturbation design}
The baseline follows the chronological ordering used in the main analysis and retains 54,326 names in 2,846 concept classes.
We consider three changes to processing order.
First, we randomly reorder names within each year of first appearance, preserving the chronological order across years.
This examines sensitivity to the ordering of names that share the same first-appearance year.
Second, we randomly reorder all names, allowing names from different years to change places.
Third, we hold the initial clusters and their representative vectors fixed at their baseline values and randomly reorder only the subsequent processing of small clusters.
We conduct ten runs under each condition, using a different random seed for each run, and compare every run with the baseline.
All comparisons use the final results after small-cluster merging and the exclusion of clusters containing fewer than four distinct names.

\subsubsection{Concept vocabulary and partition agreement}
We examine both which names remain in the final vocabulary and how those names are grouped.
For vocabulary retention, we use the Jaccard index: the number of names retained in both runs divided by the number retained in at least one run.
Writing $\mathcal{L}_0$ for the baseline set of retained names and $\mathcal{L}_r$ for the corresponding set in run $r$, this index is
$$
J_r=\frac{|\mathcal{L}_0\cap\mathcal{L}_r|}{|\mathcal{L}_0\cup\mathcal{L}_r|}.
$$
A value of one means that the two runs retain exactly the same names.
The index decreases as their retained-name sets diverge.

For grouping agreement, we use B-cubed precision and recall.
These measures compare the cluster containing a given name across the two runs.
B-cubed precision measures the purity of the cluster assigned in a perturbed run: it is the share of names in that cluster that also belong to the name's baseline cluster.
B-cubed recall measures how much of the baseline cluster is preserved: it is the share of baseline-cluster names that remain together in the perturbed-run cluster.

Thus, precision decreases when a new cluster brings together names from different baseline clusters, a \emph{merge} in the language of Section~\ref{sec:methods}, while recall decreases when members of a baseline cluster are separated, a \emph{split}.

More formally, let $\mathcal{H}_0(i)$ and $\mathcal{H}_r(i)$ denote the complete sets of names in the final clusters containing name $i$ in the baseline and in run $r$, respectively.
Averaging over the names retained in both runs, the B-cubed precision and recall are
$$
\mathrm{Prec}_r=\frac{1}{|\mathcal{L}_0\cap\mathcal{L}_r|}\sum_{i\in\mathcal{L}_0\cap\mathcal{L}_r}\frac{|\mathcal{H}_0(i)\cap\mathcal{H}_r(i)|}{|\mathcal{H}_r(i)|},
~
\mathrm{Rec}_r=\frac{1}{|\mathcal{L}_0\cap\mathcal{L}_r|}\sum_{i\in\mathcal{L}_0\cap\mathcal{L}_r}\frac{|\mathcal{H}_0(i)\cap\mathcal{H}_r(i)|}{|\mathcal{H}_0(i)|}.
$$
Each commonly retained name receives equal weight in these averages.
Both measures lie between zero and one, with higher values indicating greater agreement with the baseline.

We additionally report the adjusted Rand index (ARI), calculated on names retained in both runs.
It measures agreement in whether pairs of names belong to the same cluster, with an adjustment for agreement expected by chance given the cluster sizes.
An ARI of one indicates identical grouping. Values closer to zero indicate weaker agreement between the two partitions after accounting for their cluster sizes.
In our comparisons, all ARI values are positive.

Table~\ref{tab:clustering-order-sensitivity} reports the mean and range across the ten runs under each condition.
Reordering names within years produces a mean retention Jaccard index of 0.955.
Grouping agreement is less complete: mean B-cubed precision and recall are 0.715 and 0.723, respectively, and mean ARI is 0.675.
These results show that the ordering of names within the same year affects the composition of the final concept classes, even when chronological ordering across years is preserved.

\begin{table}[htbp]
\centering
\caption{Sensitivity of concept construction to processing order}
\label{tab:clustering-order-sensitivity}
\small
\begin{tabular}{lcccc}
\toprule
Order changed
& Retention
& B-cubed
& B-cubed
& ARI \\
& Jaccard & precision & recall & \\
\midrule
Within years
& 0.955 & 0.715 & 0.723 & 0.675 \\
& [0.953, 0.957]
& [0.711, 0.719]
& [0.717, 0.732]
& [0.667, 0.686] \\[3pt]
Across all names
& 0.923 & 0.564 & 0.543 & 0.474 \\
& [0.921, 0.925]
& [0.560, 0.569]
& [0.535, 0.553]
& [0.463, 0.481] \\[3pt]
Small-cluster merging
& 0.956 & 0.858 & 0.854 & 0.868 \\
& [0.956, 0.957]
& [0.854, 0.860]
& [0.850, 0.857]
& [0.864, 0.871] \\
\bottomrule
\end{tabular}

\medskip
\begin{minipage}{0.96\linewidth}
\footnotesize
\textit{Notes:} Each condition includes ten runs compared with the baseline. Entries report means, with minimum and maximum values in brackets. All measures refer to the final results after merging and filtering. B-cubed measures are averaged over names retained in both runs, using full cluster memberships in their denominators. ARI uses the partitions restricted to names retained in both runs.
\end{minipage}
\end{table}

Reordering all names produces the largest changes, with mean B-cubed precision of 0.564, recall of 0.543, and ARI of 0.474.
This condition also changes the chronological ordering adopted in the main analysis.
Changing only the small-cluster processing order yields greater agreement, with a precision of 0.858, recall of 0.854, and ARI of 0.868.
The merging stage, therefore, contributes to order sensitivity even when the initial clusters are held fixed. Across the runs, most provisional names remain in the final vocabulary, while some of these names are assigned to different concept classes.
This pattern reflects the order dependence of the sequential clustering procedure.
  
We next assess how these changes in concept-class membership affect the recovered topics and their annual trends by reconstructing the document--concept matrix for each of the same thirty order perturbations.

\subsubsection{Re-estimation and topic matching}
\label{app:order-topic-stability}

For each result, we reconstruct a binary matrix $\boldsymbol{Z}^{(r)}\in\{0,1\}^{D_r\times C_r}$, where each row is identified by a paper identifier and publication year, and each column represents a retained corpus-level concept class. The baseline matrix contains 8,911 papers and 2,846 concepts. Across the 30 perturbed matrices, the number of paper rows ranges from 8,906 to 8,925, and the number of concept columns ranges from 2,808 to 2,936.\footnote{The matrix dimensions vary because each ordering produces a different set of final clusters after applying the same size filter. Following small-cluster merging, we exclude clusters containing fewer than four distinct names. The remaining clusters define the concept columns. A paper row is included only when the paper has at least one retained concept, so the paper row count also varies across orderings.} Each BTM is estimated on its matrix's complete paper set. The primary comparison uses the 8,855 papers that have at least one retained concept in the baseline and every perturbed matrix. This intersection covers 99.37 percent of the baseline papers. Individual perturbed matrices retain between 99.80 and 99.96 percent of the baseline papers.

We use the standard BTM specification at $K=15$, with $\alpha=10/3$, $\beta=0.01$, a relative log-likelihood tolerance of $10^{-8}$, and a maximum of 8,000 iterations. Each perturbed matrix receives 50 initializations with the common seed sequence $s_i=2026+1009i$, for $i=0,\ldots,49$. We select the fit with the highest training biterm log likelihood within each matrix. This criterion ranks starts using the matrix-specific vocabulary and biterm counts. The baseline fit is selected from 200 initializations.

Let $\widehat{\Theta}^{(0)}$ denote the baseline paper--topic weight matrix, with entries $\widehat\theta_{dk}$, and $\widehat{\Theta}^{(r)}$ the matrix from perturbed run $r$.
Both are restricted to the common paper set and aligned by paper identifier.
For baseline topic $k$ and perturbed topic $j$, we calculate the cosine similarity between their document-weight vectors,
$$
S_{kj}^{(r)}=\frac{\bigl(\widehat{\Theta}_{\cdot k}^{(0)}\bigr)^{\top}\widehat{\Theta}_{\cdot j}^{(r)}}{\bigl\|\widehat{\Theta}_{\cdot k}^{(0)}\bigr\|_2\,\bigl\|\widehat{\Theta}_{\cdot j}^{(r)}\bigr\|_2}.
$$
We use the Hungarian algorithm to find the one-to-one assignment
$$
\sigma_r=\operatorname*{arg\,max}\nolimits_{\sigma\in\mathcal{S}_{15}}\sum\nolimits_{k=1}^{15}S_{k,\sigma(k)}^{(r)}.
$$
After applying this assignment, we relabel each perturbed topic with its matched baseline topic ID.
For each matched pair, we also report Pearson and Spearman correlations between paper-level weights and the Jaccard similarity between the sets of papers for which the matched topics are dominant.

{\flexiblelines
We assess matching ambiguity using the cosine margin over the strongest unmatched candidate in the same row and column of $S^{(r)}$.
For a matched pair $(k,j)$, these margins are
$$
\Delta^{\mathrm{row}}_{kj}=S_{kj}^{(r)}-\max\nolimits_{j'\neq j}S_{kj'}^{(r)},
~
\Delta^{\mathrm{column}}_{kj}=S_{kj}^{(r)}-\max\nolimits_{k'\neq k}S_{k'j}^{(r)}.
$$
We flag a match as ambiguous when $\min\{\Delta^{\mathrm{row}}_{kj},\Delta^{\mathrm{column}}_{kj}\}<0.05$.
\par}

For each topic $k$ and year $y$, we calculate the prevalence over the common papers published in that year,
$$
\bar{\pi}_{ky}^{(r)}=\frac{1}{|\mathcal{D}_y^{*}|}\sum\nolimits_{d\in\mathcal{D}_y^{*}}\widehat{\Theta}_{dk}^{(r)},
$$
where $\mathcal{D}_y^{*}$ is the common-paper subset for year $y$.
We compare matched annual profiles over 1980--2020 using Pearson and Spearman correlations.
We also report agreement in the direction of the linear time-trend slopes and the absolute difference between peak years.

\subsubsection{Stability of paper-level weights and annual trends}
Table~\ref{tab:order-btm-paper-stability} reports paper-space matching and dominant-topic agreement. The within-year and small-cluster-merging conditions yield mean cosine similarities of 0.947 and 0.958 and mapped dominant-topic agreement rates of 0.831 and 0.864, respectively. Global reordering yields lower values on these measures, at 0.900 and 0.767. Mean Jaccard similarities between dominant-paper sets are 0.711 under within-year reordering, 0.766 under small-cluster merging, and 0.628 under global reordering.

\begin{table}[htbp]
\centering
\caption{Paper-space stability of the $K=15$ BTM topics under clustering-order perturbations}
\label{tab:order-btm-paper-stability}
\footnotesize\setlength{\tabcolsep}{3pt}
\begin{tabular}{@{}lrrrrr@{}}
\toprule
Order condition
& \shortstack{Mapped dominant\\agreement}
& Mean cosine
& \shortstack{Paper-weight\\Pearson}
& \shortstack{Dominant-set\\Jaccard}
& \shortstack{Ambiguous\\matches} \\
\midrule
Within years
& 0.831 & 0.947 & 0.938 & 0.711 & 0/150 \\
Across all names
& 0.767 & 0.900 & 0.881 & 0.628 & 6/150 \\
Small-cluster merging
& 0.864 & 0.958 & 0.951 & 0.766 & 1/150 \\
\bottomrule
\end{tabular}

\medskip
\begin{minipage}{0.98\linewidth}
\footnotesize
\textit{Notes:} Entries are condition means across ten ordering replicates. Each condition has 150 matched topic pairs. Mapped dominant agreement is the share of common papers assigned to the same matched dominant topic. Paper-weight Pearson is the mean correlation between matched document-topic weight vectors. Dominant-set Jaccard compares the paper sets assigned to each matched topic as dominant.
\end{minipage}
\end{table}

Across the 30 perturbed document--concept matrices, 443 of the 450 matched
topic pairs have an unambiguous paper-space correspondence under the
matching criterion defined above. We further examine the stability of
their annual profiles. Table~\ref{tab:annual-trend-order-stability}
reports annual-profile Pearson and Spearman correlations, agreement in
the direction of the linear time trend, and the mean absolute difference
between peak years. Each measure is calculated separately for each
matched topic pair and then averaged across the 150 matched pairs in
each perturbation condition.

\begin{table}[htbp]
\centering
\caption{Stability of annual $K=15$ BTM topic profiles under clustering-order perturbations}
\label{tab:annual-trend-order-stability}
\small
\begin{tabular}{@{}lrrrr@{}}
\toprule
Order condition
& \shortstack{Annual\\Pearson}
& \shortstack{Annual\\Spearman}
& \shortstack{Slope-direction\\agreement}
& \shortstack{Mean absolute\\peak-year shift\\(years)} \\
\midrule
Within years
& 0.971 & 0.960 & 0.940 & 1.21 \\
Across all names
& 0.925 & 0.916 & 0.900 & 2.25 \\
Small-cluster merging
& 0.969 & 0.959 & 0.927 & 1.49 \\
\bottomrule
\end{tabular}

\medskip
\begin{minipage}{0.98\linewidth}
\footnotesize
\textit{Notes:} Each condition contains ten perturbation replicates and 15 matched topics per replicate, yielding 150 matched topic pairs. Topics are matched using the paper-level weight vectors as described above. Annual profiles are calculated using the 8,855 papers shared by the baseline and all 30 perturbation models. Annual Pearson and Spearman correlations compare the 41 unsmoothed annual mean topic weights from 1980 through 2020. Slope-direction agreement is the proportion of matched pairs whose linear time-trend slopes have the same sign. Mean absolute peak-year shift is the average absolute difference between the years in which the matched annual profiles reach their maximum values. All reported statistics give equal weight to each matched topic pair.
\end{minipage}
\end{table}

On average, annual topic profiles remain highly correlated with the
baseline under all three perturbation conditions. Mean Pearson
correlations range from 0.925 to 0.971, and mean Spearman correlations
range from 0.916 to 0.960. Within-year and small-cluster-merging
perturbations yield the highest average correlations and the smallest
mean peak-year shifts. Global reordering produces greater temporal
variation, with a mean Pearson correlation of 0.925, slope-direction
agreement of 0.900, and a mean absolute peak-year shift of 2.25 years.

{\flexiblelines
The topic-level results reveal several cases of greater sensitivity.
Under global reordering, Instrumental Variables and Weak Identification
(Topic 8) has a mean annual-profile Pearson correlation of 0.585 across
the ten replicates, with a minimum of $-0.297$. In one
small-cluster-merging replicate, the matched Structural Discrete
Choice Models topic (Topic 12) has an annual-profile correlation of
$-0.467$ with the baseline, an opposite linear time-trend slope, and a
peak year of 2016 compared with 1990 in the baseline.
\par}

Taken together, the annual topic profiles of the full-sample $K=15$ model agree closely with the baseline under all three perturbations.
The exceptions above concern a single replicate or the global reordering, which abandons the chronological order used in the main analysis.

\section{Period estimates and sampling uncertainty}
\label{app:hy-correction}
Under Proposition~\ref{prop:prev}, the entry $\widehat A_{kj}$ is the average weight the scoring rule assigns to topic $k$ for a distinct pair generated by topic $j$. We evaluated $\widehat A$ over all 4,048,435 unordered pairs of distinct classes. At $K=15$ its diagonal entries range from 0.5482 to 0.7986; at $K=40$ they range from 0.4946 to 0.8001. The matrices have ranks 15 and 40 and condition numbers 2.02 and 2.29, respectively.

Within each year and journal group, we summed the paper weights for papers with at least two classes and solved the linear system with coefficient matrix $\widehat A$ and this sum as its right-hand side. We added the original weights of single-class papers and divided by the number of papers in the group that year. In the full sample, 8,675 papers enter the linear correction and 236 retain their original weights. We applied the same centered five-year smoother and averaged the smoothed values over each period, as in Table~\ref{tab:key-findings}.

Table~\ref{tab:hy-periods} gives both sets of estimates. All 15 changes retain their sign. The linear correction permits values outside the unit interval: four early-period estimates fall below zero, the smallest being $-0.2338$ percent for HAC and Cluster-Robust Inference. The 2020 top-five to all-journal ratio, based on the 2018--2020 endpoint window, rises from 4.1686 to 4.7871 for microeconometrics for production, demand, and efficiency and from 2.1443 to 2.5110 for Structural Discrete Choice Models.
\begin{table}[htbp]\centering\scriptsize
\caption{Period means and changes under the original and corrected scoring rules}\label{tab:hy-periods}
\setlength{\tabcolsep}{3pt}\begin{tabular}{@{}lrrrrrr@{}}\toprule
 & \multicolumn{3}{c}{Original} & \multicolumn{3}{c}{Corrected}\\
\cmidrule(lr){2-4}\cmidrule(l){5-7}
Topic & Early & Late & Change & Early & Late & Change\\\midrule
\multicolumn{7}{@{}l}{\textit{Broad topics ($K=15$)}}\\
Linear Regression Models & 18.7157 & 3.3621 & $-15.3536$ & 29.3714 & 0.1251 & $-29.2463$ \\
microeconometrics for production, demand, and efficiency & 13.2475 & 4.2431 & $-9.0044$ & 15.2065 & 4.3402 & $-10.8663$ \\
Treatment Effect Identification & 3.5673 & 12.5997 & $+9.0324$ & 1.8606 & 15.8586 & $+13.9980$ \\
Robust Inference & 2.8029 & 6.3475 & $+3.5446$ & $-0.0066$ & 7.3223 & $+7.3289$ \\
Time-Series Forecasting & 7.9571 & 8.6181 & $+0.6609$ & 8.9429 & 10.2252 & $+1.2824$ \\
Bayesian Inference and Computation & 5.0557 & 5.2500 & $+0.1943$ & 4.0262 & 4.7010 & $+0.6748$ \\
\multicolumn{7}{@{}l}{\textit{Finer topics ($K=40$)}}\\
Treatment Effect Identification & 0.9695 & 6.2019 & $+5.2324$ & 0.2958 & 7.5398 & $+7.2439$ \\
Nonparametric Identification & 1.5184 & 6.1608 & $+4.6424$ & $-0.0826$ & 7.8981 & $+7.9807$ \\
High-Dimensional Factor Models & 0.7842 & 3.7790 & $+2.9948$ & 0.4490 & 4.7232 & $+4.2742$ \\
Bayesian Inference & 3.2928 & 1.9108 & $-1.3820$ & 3.3388 & 1.3514 & $-1.9874$ \\
Simulation-Based Inference & 1.3747 & 2.3742 & $+0.9995$ & 0.3662 & 2.4976 & $+2.1314$ \\
Shrinkage Estimation & 7.5874 & 1.5440 & $-6.0434$ & 10.9626 & 0.4723 & $-10.4903$ \\
High-Dimensional Econometrics & 0.3916 & 2.5438 & $+2.1522$ & 0.0005 & 3.1936 & $+3.1931$ \\
Partial Identification and Set Inference & 1.0081 & 3.2637 & $+2.2556$ & $-0.0062$ & 3.9285 & $+3.9347$ \\
HAC and Cluster-Robust Inference & 0.9225 & 2.2444 & $+1.3219$ & $-0.2338$ & 2.2727 & $+2.5065$ \\
\bottomrule\end{tabular}\par\smallskip
\begin{minipage}{\linewidth}\footnotesize Early and late are the means for 1980--1984 and 2016--2020 in percent. Changes are in percentage points and use the unrounded estimates.\end{minipage}\end{table}

To measure sampling uncertainty conditional on the fitted topics, we drew 5,000 bootstrap samples. Within each publication year we resampled papers with replacement, preserving the year's paper count. Each draw supplied the same papers for both resolutions and both scoring rules. We held the fitted models and their correction matrices fixed, retained the single-class scoring rule, and recomputed the annual means, smoothing, and period changes in each draw.

Table~\ref{tab:hy-bootstrap} gives the 2.5th and 97.5th percentiles separately for each topic and scoring rule. In 13 rows both intervals exclude zero in the same direction. Both include zero for Time-Series Forecasting and Bayesian Inference and Computation. For Linear Regression Models the estimated decline increases from 15.35 to 29.25 percentage points. The additional decline is 13.89 points, with a paired 95 percent interval of 12.29 to 15.53 points.
\begin{table}[htbp]\centering\small
\caption{Changes in topic prevalence and conditional 95 percent bootstrap intervals}\label{tab:hy-bootstrap}
\setlength{\tabcolsep}{3pt}\begin{tabularx}{\linewidth}{@{}Yrrrr@{}}
\toprule
 & \multicolumn{2}{c}{Original} & \multicolumn{2}{c}{Corrected} \\
\cmidrule(lr){2-3}\cmidrule(l){4-5}
Topic & Change & 95\% interval & Change & 95\% interval \\
\midrule
\multicolumn{5}{@{}l}{\textit{A. Broad topics ($K=15$)}}\\
Linear Regression Models & $-15.35$ & $[-17.10,-13.66]$ & $-29.25$ & $[-32.59,-25.97]$ \\
microeconometrics for production, demand, and efficiency & $-9.00$ & $[-11.25,-6.75]$ & $-10.87$ & $[-13.58,-8.14]$ \\
Treatment Effect Identification & $9.03$ & $[7.78,10.30]$ & $14.00$ & $[12.12,15.88]$ \\
Robust Inference & $3.54$ & $[2.61,4.41]$ & $7.33$ & $[5.72,8.85]$ \\
Time-Series Forecasting & $0.66$ & $[-0.74,2.03]$ & $1.28$ & $[-0.83,3.36]$ \\
Bayesian Inference and Computation & $0.19$ & $[-1.01,1.37]$ & $0.67$ & $[-1.11,2.42]$ \\
\addlinespace
\multicolumn{5}{@{}l}{\textit{B. Finer topics ($K=40$)}}\\
Treatment Effect Identification & $5.23$ & $[4.36,6.14]$ & $7.24$ & $[5.96,8.58]$ \\
Nonparametric Identification & $4.64$ & $[3.89,5.42]$ & $7.98$ & $[6.73,9.30]$ \\
High-Dimensional Factor Models & $2.99$ & $[2.39,3.61]$ & $4.27$ & $[3.30,5.27]$ \\
Bayesian Inference & $-1.38$ & $[-2.39,-0.48]$ & $-1.99$ & $[-3.51,-0.63]$ \\
Simulation-Based Inference & $1.00$ & $[0.49,1.53]$ & $2.13$ & $[1.30,2.98]$ \\
Shrinkage Estimation & $-6.04$ & $[-7.20,-5.00]$ & $-10.49$ & $[-12.91,-8.32]$ \\
High-Dimensional Econometrics & $2.15$ & $[1.71,2.61]$ & $3.19$ & $[2.42,3.99]$ \\
Partial Identification and Set Inference & $2.26$ & $[1.80,2.74]$ & $3.93$ & $[3.05,4.84]$ \\
HAC and Cluster-Robust Inference & $1.32$ & $[0.94,1.74]$ & $2.51$ & $[1.81,3.29]$ \\
\bottomrule
\end{tabularx}\par\smallskip
\begin{minipage}{\linewidth}\footnotesize Entries are percentage points. Each interval is pointwise and uses the same 5,000 year-stratified draws of papers for the original and corrected weights.\end{minipage}\end{table}

\clearpage
\setcounter{section}{0}
\setcounter{table}{0}
\setcounter{figure}{0}
\setcounter{page}{1}
\renewcommand{\thesection}{OA.\arabic{section}}
\renewcommand{\thesubsection}{\thesection.\arabic{subsection}}
\renewcommand{\thetable}{OA.\arabic{table}}
\renewcommand{\thefigure}{OA.\arabic{figure}}
\renewcommand{\thepage}{OA-\arabic{page}}

\renewcommand{\theHsection}{OA.\arabic{section}}
\renewcommand{\theHsubsection}{\theHsection.\arabic{subsection}}
\renewcommand{\theHtable}{OA.\arabic{table}}
\renewcommand{\theHfigure}{OA.\arabic{figure}}

\phantomsection\label{oa:start}
\begin{center}
{\LARGE\bfseries Online Appendix\par}
\bigskip
{\large The Evolution of Econometric Methods:\\
AI-Augmented Topic Modeling\par}
\end{center}

This Online Appendix compares the concept-based BTM with two alternative models and reports additional evidence on topic trends and journal differences. It also gives the topic profiles and reproduces the prompts used to construct the corpus and concept classes.

\noindent Section~\ref{oa:benchmarks} compares the topic models.\par
\noindent Section~\ref{app:topic-summaries} compares trends across resolutions and journal groups.\par
\noindent Section~\ref{oa:topic-tables} gives representative concepts and papers by topic.\par
\noindent Section~\ref{app:prompts} reproduces the extraction and selection prompts.\par

\section{Alternative topic models}
\label{oa:benchmarks}

\subsection{A word-based BTM benchmark}
\label{app:word-btm-baseline}

What research topics emerge when we represent papers by their words? We fit a word-based BTM to the same 8,911 papers as the concept-based BTM. The input is the abstract for 8,651 papers and a recovered contribution passage for the remaining 260; titles are excluded. We convert the text to lowercase, extract sequences of at least three ASCII letters, and remove words on the scikit-learn English stopword list except \emph{no}, \emph{not}, and \emph{nor}. After applying the English Snowball stemmer, we keep stems of at least two letters that occur in at least ten papers and in at most half the sample. This leaves 2,489 stems.

Within each paper, we form all unordered pairs of distinct retained stems. If stems $u$ and $v$ occur $n_{du}$ and $n_{dv}$ times in paper $d$, the paper contributes $n_{du}n_{dv}$ occurrences of that pair. The corpus contains 1,239,610 distinct pairs and 20,013,370 pair occurrences. As in the broad concept model, we fit the standard BTM with $K=15$, $\alpha=10/3$, and $\beta=0.01$. All 50 random starts of EM converge under a relative log-likelihood tolerance of $10^{-8}$ and an iteration limit of 8,000. We use the fit with the highest training biterm log likelihood (seed 20188).

To describe each word topic, we use the same selection rule as for the concept topics in Online Appendix Table~\ref{tab:btm_k15_topics}. For topic $k$, log lift compares the fitted probability of stem $w$ in that topic, $\widehat{\phi}_k(w)$, with its share of biterm endpoints in the corpus, $q(w)$. We rank stems occurring in at least four papers by $\log\{\widehat{\phi}_k(w)/q(w)\}$.\footnote{As in the concept table, we use the smoothed share $q(w)=(d_w+1)/(2M+V)$, where $d_w$ is the number of endpoints bearing stem $w$, $M$ is the number of biterm occurrences, and $V$ is the vocabulary size. Using $d_w/(2M)$ gives the same set of twenty candidates for each word topic.} From the first twenty we choose eight for clarity, coverage, and limited redundancy, and list them in rank order. The resulting topic table appears in Online Appendix Table~\ref{tab:word-btm-topics}.

{\flexiblelines
Table~\ref{tab:btm-near-anchor-thresholds} compares the two representations across frequency and exclusivity thresholds. At ten papers and 95 percent exclusivity, eleven concept topics and one word topic have at least two near-anchors. Online Appendix Table~\ref{tab:word-btm-topics} reports the representative stems and the number of near-anchor stems for each topic. We count a stem as a near-anchor for topic $k$ if it meets the document-frequency minimum and its exclusivity, $E_k(w)=\widehat{\phi}_k(w)/\sum_{j=1}^{15}\widehat{\phi}_j(w)$, exceeds 0.95. The count uses the full vocabulary. All 2,489 stems already occur in at least ten papers, so the five- and ten-paper minima give the same count for every topic.
\par}

\textit{Stability across initializations.} The word model uses 50 starts and the concept model uses 200. For each model, we rank converged fits by training biterm log likelihood and compare the highest-ranked fit with each of the next nine. In each comparison, the Hungarian algorithm pairs topics one to one to maximize the sum of cosine similarities over the matched pairs. We compute each cosine using the full topic probability vectors: 2,489 stems for the word model and 2,846 classes for the concept model. A match counts if its cosine is at least 0.90. We classify a reference topic as stable if it matches in at least seven of the nine comparisons. At $K=15$, every reference topic in both models matches in all nine.

\begin{table}[htbp]
\centering
\small
\caption{Empirical near-anchors by representation, document frequency, and exclusivity ($K=15$)}
\label{tab:btm-near-anchor-thresholds}
\begin{tabular}{@{}rcrrrr@{}}
\toprule
& & \multicolumn{2}{c}{Near-anchors} & \multicolumn{2}{c}{Topics with at least two} \\
\cmidrule(lr){3-4}\cmidrule(l){5-6}
Minimum papers & Exclusivity & Concepts & Stems & Concepts & Stems \\
\midrule
5  & 85\% & 426 & 57 & 15/15 & 6/15 \\
5  & 90\% & 291 & 36 & 15/15 & 3/15 \\
5  & 95\% & 179 & 11 & 15/15 & 1/15 \\
\addlinespace
10 & 85\% & 262 & 57 & 15/15 & 6/15 \\
10 & 90\% & 177 & 36 & 13/15 & 3/15 \\
10 & 95\% & 109 & 11 & 11/15 & 1/15 \\
\bottomrule
\end{tabular}

\smallskip
\begin{minipage}{0.96\linewidth}
\footnotesize
\textit{Notes:} Both BTM fits use the same 8,911 papers and are held fixed
across rows: seed 28260 was selected from 200 concept starts and seed 20188 from 50 word starts. A concept class or word stem is a near-anchor for topic $k$
if it occurs in at least the indicated number of distinct papers and its
exclusivity, $\widehat{\phi}_k(c)/\sum_{j=1}^{15}\widehat{\phi}_j(c)$,
exceeds the indicated cutoff. The five- and ten-paper thresholds admit
2,418 and 1,703 concept classes, respectively. All 2,489 stems in the fitted
word vocabulary already occur in at least ten papers, so the two thresholds
give identical results for words.
\end{minipage}
\end{table}

Online Appendix Table~\ref{tab:word-btm-topics} reports the representative stems, near-anchor counts, and restart matches for all fifteen word topics.
\textit{Interpretation of the word topics.} For several topics, the representative stems leave the econometric question open. W15 accounts for seven of the eleven near-anchors. Its stems \emph{bidder}, \emph{procur}, and \emph{auction} identify the setting; several different questions about auctions could give rise to this vocabulary. In W13, \emph{child}, \emph{fertil}, and \emph{worker} suggest applications in demography and labor economics. W14 recurs in all nine comparison fits. Its stems \emph{fellowship}, \emph{acknowledg}, \emph{seminar}, and \emph{grant} describe acknowledgments and research support. Their recurrence tells us little about the methods used in those papers.

Some methods are recognizable from combinations of stems. In W1, \emph{adf}, \emph{kpss}, and \emph{detrend} point to unit-root and stationarity testing, even though no stem in W1 exceeds 95\% exclusivity. In W6, \emph{gibb}, \emph{mcmc}, and \emph{posterior} point to Bayesian computation. The concept descriptions can make individual procedures explicit: for the topic on unit roots and structural breaks, Online Appendix Table~\ref{tab:btm_k15_topics} lists the Phillips--Perron unit root test and GLS detrending.

\subsection{Comparison with Topic-SCORE}
\label{app:topicscore-comparison}

The topic structure presented in the main text is estimated with BTM from concepts extracted from short research texts, each of which contains only a few concepts.
To see how much the recovered structure and the main findings depend on the estimator, we also apply Topic-SCORE.
It is a natural comparison because its theory covers documents that are shorter than the vocabulary is large, and the method has been applied to abstracts of statistics papers \citep{kewang2024svd}.
We compare the topics identified by the two methods and examine whether corresponding topics follow consistent trends over time.

\subsubsection{Implementation and document-level weights}

Topic-SCORE is developed under the probabilistic latent semantic indexing (pLSI) model \citep{kewang2024svd}.
In our concept-level formulation, each topic is described by a probability distribution over concepts, and each paper has its own mixture of topics.
By comparison, BTM models pooled concept pairs using a common set of corpus-level topic probabilities.
Let $A_{ck}$ denote the probability of concept $c$ under topic $k$, so that $A_{ck}=\phi_k(c)$ in the notation of Section~\ref{sec:recovery}, and let $\theta_{dk}$ denote the weight of topic $k$ in paper $d$.
These quantities are nonnegative, with $\sum_c A_{ck}=1$ for each topic and $\sum_{k=1}^{K}\theta_{dk}=1$ for each paper.
The probability of concept $c$ in paper $d$ is therefore
$$
p_d(c)=\sum_{k=1}^{K}\theta_{dk}A_{ck}.
$$
Conditional on the total number of retained concept occurrences in a paper, its concept counts follow a multinomial distribution with probabilities given by $p_d(c)$.
The estimation problem is to recover the topic-specific concept distributions and the topic mixture weights of individual papers from the observed concept counts.

The two models organize topic mixtures at different levels.
BTM models concept pairs pooled across papers. Each pair is assigned a latent topic drawn from a common corpus-level
distribution, and both concepts in the pair are generated from that topic's concept distribution.
By comparison, the pLSI model assigns each paper its own topic mixture weights,
which determine the distribution of concepts within that paper.
In our BTM analysis, document-level topic weights are subsequently obtained by averaging the posterior topic
probabilities of the paper's concept pairs, as described in Supplemental Appendix Section~\ref{app:btm-document-proportions}.

Topic-SCORE estimates the topic matrix through spectral decomposition.
This provides an alternative estimation approach to the EM procedure used in our BTM analysis.
Under the pLSI model, the expected document--concept frequency matrix has rank at most $K$, because each
document's concept distribution is a mixture of the same $K$ topic distributions.
Topic-SCORE exploits this low-rank structure to recover the topics \citep{kewang2024svd}.

Topic-SCORE first rescales the matrix to account for how frequently each concept appears.
It then uses SVD to summarize each concept's pattern of occurrence across papers with $K$ numbers, obtained from the leading $K$ left singular vectors.
For each concept, the entries in the second through $K$th singular vectors are divided by the corresponding entry in the first singular vector.
We refer to these $K-1$ ratios as the concept's ratio coordinates.
Under the model assumptions, these ratio coordinates reveal a simplex structure whose vertices correspond to topics.
Topic-SCORE estimates these vertices and uses them to recover the concept distribution of each topic.

Some concepts co-occur with other concepts in only a few papers. Their positions in the ratio coordinates may be sensitive to
these few observations, potentially affecting the selection of topic vertices.
To reduce this influence, we construct a graph in which each node represents a concept, and two nodes are connected when the concepts appear together in at least five papers.
The largest connected component, containing 1,476 concepts, forms the vocabulary used for topic estimation.

Following the pre-SVD normalization principle discussed by \citet{kewang2024svd}, we also rescale concept counts to reduce the influence of highly frequent concepts while limiting the amplification of rare concepts.
With $n_{dc}$ the count of concept $c$ in paper $d$ (Supplemental Appendix Section~\ref{app:matrix-construction}), we calculate
$$
\eta_c=\frac{1}{D}\sum_{d=1}^{D}n_{dc},
~
\tilde n_{dc}=\frac{n_{dc}}{\sqrt{\max\{\eta_c,q_{0.1}\}}},
$$
where $D=8{,}911$ and $q_{0.1}$ is the tenth percentile of the concept means $\eta_c$.
In our sample, $q_{0.1}=8/8911\approx0.000898$.

The normalized counts for the 1,476 retained concepts are then used for spectral decomposition.
The co-occurrence graph determines which concepts enter the analysis; the decomposition uses their normalized counts across papers.
With concepts arranged in rows and papers in columns, the leading $K=15$ left singular vectors provide the ratio coordinates described above.

To limit the influence of outliers on vertex selection, we first identify concepts whose ratio coordinates lie far from their neighbors, using the local outlier factor method (five neighbors; 10 percent flagged).
These concepts remain in the analysis but are excluded from vertex selection.
The successive projection algorithm (SPA) then selects 15 topic vertices from the remaining concepts.

The estimated vertices and singular vectors are then used to recover the concept weights for each topic.
Negative estimates are set to zero, and the weights within each topic are normalized to sum to one across concepts.
The resulting matrix $\widehat{A}$ describes each topic through its distribution over the retained concepts.

\label{app:topicscore-document-proportions}

Document-level topic weights are constructed from the concepts observed in each paper and their associations with the estimated topics.
For each concept, we first normalize its estimated weights across topics,
$$
a_{ck}=\frac{\widehat{A}_{ck}}{\sum_{j=1}^{K}\widehat{A}_{cj}},
$$
which measures the relative association of concept $c$ with topic $k$.

Each paper's topic scores combine the occurrence counts of its concepts with their associations with each topic.
Concepts associated with many topics receive less weight, so that concepts more specific to particular topics contribute more to the scores.

For each topic, we select the forty concepts with the largest $a_{ck}$.
A paper must contain at least two distinct concepts from this list for that topic to receive positive weight.
Scores for topics that fail this requirement are set to zero.
The remaining scores are normalized to sum to one within each paper.
Papers with no positive scores remain unassigned.
SPA may select topic vertices represented by concepts that occur in relatively few papers.
Since each paper also contains relatively few concepts, a single strongly associated concept can dominate its score and produce a large normalized topic weight.
We therefore require at least two of the topic's leading concepts to reduce the risk that a single concept produces an excessively large topic weight.

Topic-SCORE assigns weights to 2,969 of 8,911 papers (33.3 percent). The share varies by year. Pooling papers within each period, Topic-SCORE assigns weights to 107 of 633 papers (16.9 percent) in 1980--1984 and 586 of 1,607 papers (36.5 percent) in 2016--2020. The annual trend comparison with BTM uses the 2,969 papers that receive topic weights under both methods.

Annual topic trends are calculated by averaging document-level topic weights across assigned papers in each year and journal group, giving each paper equal weight.
These trends describe topic composition among assigned papers.

\subsubsection{Recovered topics and correspondence with BTM}
\label{app:topicscore-results}

Table~\ref{tab:topicscore-k15-topics} in the Online Appendix reports the fifteen topics
recovered by Topic-SCORE, together with representative concepts
and papers for each topic.

The recovered topics include several time-series research directions, such as seasonal unit-root tests, cointegration, long memory, and volatility models.
Other topics cover duration analysis, treatment effect identification, instrumental variables, testing, and model selection and averaging.
Topics~7 and~11 share a broad label: the selected concepts and papers for Topic~7 emphasize model averaging, while those for Topic~11 emphasize model selection and inference after selection.
Topic~15, Flexible Functional Forms for Demand and Production, is thematically broader than the other topics.

\label{app:topicscore-btm-correspondence}

Table~\ref{tab:topicscore-btm-correspondence} compares the research topics recovered by Topic-SCORE and BTM at $K=15$ and $K=40$.
We identify correspondences by examining the concepts and representative papers associated with each topic.
The comparison begins with the BTM results at $K=15$.
For research directions with no clear counterpart, or those included within a broader BTM topic, we also examine the results at $K=40$.

A correspondence requires a clearly shared research focus.
Several Topic-SCORE topics may correspond to a single BTM topic, and the scope of corresponding topics may differ.
The table identifies the BTM specification used for each correspondence and describes these differences.
Correspondences are established before examining annual trends.

Paper assignments provide additional descriptive evidence for the correspondences with BTM at both $K=15$ and $K=40$.
Each paper is assigned to the topic with its largest document-level weight under each fitted model.
For both comparisons, overlap calculations use the same 2,969 papers receiving topic weights under Topic-SCORE and BTM.

\begingroup
\small
\singlespacing
\setlength{\tabcolsep}{4pt}
\renewcommand{\arraystretch}{1.15}

\begin{xltabular}{\textwidth}{
@{}P{0.24\textwidth}P{0.29\textwidth}Y@{}
}
\caption{Correspondence between Topic-SCORE topics at
$K=15$ and BTM topics at $K=15$ and $K=40$}
\label{tab:topicscore-btm-correspondence}\\
\toprule
Topic-SCORE topic &
BTM counterpart &
Shared content and differences in scope \\
\midrule
\endfirsthead

\multicolumn{3}{@{}l}{
\small\textbf{Table \thetable\ (continued)}
}\\[3pt]
\toprule
Topic-SCORE topic &
BTM counterpart &
Shared content and differences in scope \\
\midrule
\endhead

\midrule
\multicolumn{3}{r@{}}{
\footnotesize Continued on next page
}\\
\endfoot

\bottomrule
\multicolumn{3}{@{}p{\textwidth}@{}}{\rule{0pt}{2.6ex}\footnotesize
\textit{Notes:} Topic-SCORE is estimated with $K=15$. Each BTM entry identifies the number of topics and the topic ID within that specification. Some names are abbreviated. The table reports selected content-based correspondences. BTM topics at $K=15$ and $K=40$ are estimated separately. Topic-SCORE Topic~15 is thematically broader than the other topics.}
\\
\endlastfoot

1. Seasonal Unit-Root Tests &
$K=15$, Topic~3:
Unit Root and Structural Breaks &
Both cover seasonal unit roots and HEGY tests.
The BTM topic also includes other unit-root tests
and structural breaks. \\[4pt]

2. Survival and Duration Analysis &
$K=15$, Topic~12:
Structural Discrete Choice Models.
\newline
$K=40$, Topic~40:
Survival and Duration Analysis &
Duration models, baseline hazards, and unobserved
heterogeneity form an important part of BTM Topic~12.
At $K=40$, BTM also presents duration analysis
as a separate topic. \\[4pt]

3. Robust Inference &
$K=15$, Topic~9:
Robust Inference &
Both cover inference robust to heteroskedasticity
and autocorrelation, bandwidth selection, and
fixed-$b$ asymptotics.
Their additional coverage includes missing-data
methods in Topic-SCORE and inequality inference in BTM.
\\[4pt]

4. High-Frequency Financial Econometrics &
$K=15$, Topic~14:
High-Frequency Financial Econometrics &
Shared concepts include realized kernels,
microstructure noise, pre-averaging, and
quadratic covariation. \\[4pt]

5. Long-Memory Time Series &
$K=15$, Topic~6:
Conditional Volatility and Long-Memory Models &
Both cover long-memory processes and their estimation.
Topic-SCORE presents this direction separately;
the BTM topic also includes GARCH/ARCH models. \\[4pt]

6. Treatment Effect Identification &
$K=15$, Topic~11:
Treatment Effect Identification &
Both cover average treatment effects, potential
outcomes, treatment assignment, and identification
assumptions. \\[4pt]

7. Model Averaging &
$K=40$, Topic~29:
Model Selection and Averaging &
Both cover model averaging, averaging criteria,
and the choice of combination weights.
The BTM topic also includes model selection
and post-selection inference. \\[4pt]

8. Unit-Root and Structural-Break Tests &
$K=15$, Topic~3:
Unit Root and Structural Breaks &
Both cover unit-root testing, trend breaks, and
tests allowing an unknown break date.
BTM groups this research with seasonal unit-root tests.
\\[4pt]

9. Instrumental Variables and Weak Identification &
$K=15$, Topic~8:
Instrumental Variables and Weak Identification &
Both cover weak instruments and inference on
structural parameters.
Topic-SCORE emphasizes conditional tests;
BTM also covers estimation with many instruments.
\\[4pt]

10. GARCH/ARCH Models &
$K=15$, Topic~6:
Conditional Volatility and Long-Memory Models &
Both cover stationarity, moment conditions, and
estimation of GARCH/ARCH models.
The BTM topic also includes long-memory research.
\\[4pt]

11. Model Selection and Post-Selection Inference &
$K=40$, Topic~29:
Model Selection and Averaging &
Both cover information criteria and the distribution
of estimators after model selection.
BTM combines this research with model averaging.
\\[4pt]

12. Stochastic Volatility Models &
$K=40$, Topic~22:
Stochastic and Multivariate Volatility Models &
Both cover stochastic volatility models and
leverage effects.
The BTM topic additionally includes multivariate
GARCH and dynamic conditional correlation models.
\\[4pt]

13. Cointegration and VAR &
$K=15$, Topic~7:
Cointegration and VAR &
Both cover cointegrated systems, the Johansen
procedure, and estimation of cointegrating vectors.
\\[4pt]

14. Hypothesis Testing and Specification Testing &
$K=15$, Topic~2:
Hypothesis Testing and Specification Testing &
Both cover non-nested tests and specification testing.
Topic-SCORE also gives prominence to tests for
count data and semiparametric models. \\[4pt]

15. Flexible Functional Forms for Demand and Production &
$K=15$, Topic~15:
microeconometrics for production, demand, and efficiency &
Both cover flexible functional forms, cost functions,
and demand and production systems.
The BTM topic also includes efficiency analysis. \\

\end{xltabular}
\endgroup

\subsubsection{Comparison of annual trends}
\label{app:topicscore-btm-trends}

\begin{figure}[p]
    \centering
    \includegraphics[
        width=\textwidth,
        height=0.80\textheight,
        keepaspectratio
    ]{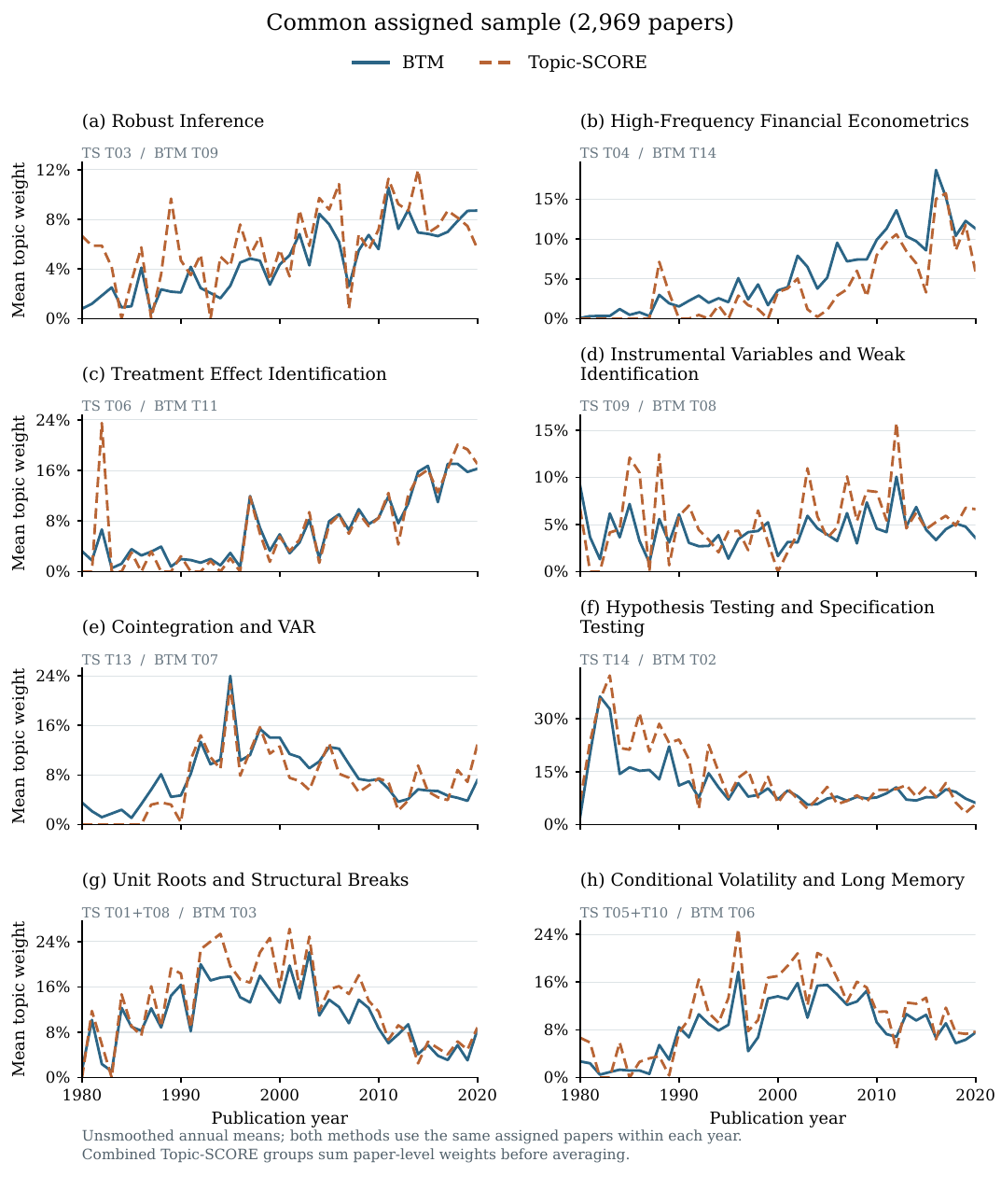}
    \caption{Comparison of annual topic trends in the common sample.
    BTM and Topic-SCORE are both estimated with $K=15$.
    For each publication year, the two curves are calculated over the same papers assigned weights by both methods; each curve shows the unweighted, unsmoothed mean for that year.
    In panels (g) and (h), the indicated Topic-SCORE weights are summed within each paper before averaging.
    Vertical scales vary across panels.}
    \label{fig:topicscore-btm-common-trends}
\end{figure}

Figure~\ref{fig:topicscore-btm-common-trends} compares annual mean topic weights for eight research directions matched in the preceding subsection.
The comparison covers the 2,969 papers for which both methods yield topic weights, or 33.3 percent of the 8,911 papers in the BTM sample.
Both models use $K=15$. For unit roots and structural breaks, we combine Topic-SCORE Topics~1 and~8 to compare with BTM Topic~3.
For conditional volatility and long memory, we combine Topic-SCORE Topics~5 and~10 to compare with BTM Topic~6.
In each case, topic weights are added within each paper before calculating annual averages.

Several research directions display similar changes under both methods.
Treatment effect identification becomes more prominent from the late 1990s onward, and high-frequency financial econometrics receives greater weight in the 2010s.
Robust inference also has higher weights in the later years.
Cointegration and VAR is particularly prominent in the 1990s, while unit roots and structural breaks receive
relatively high weights through the 1990s and early 2000s before declining.
Conditional volatility and long memory rise during the 1990s, remain prominent in the 2000s, and decline during the 2010s.
Hypothesis and specification testing receive greater weight in the earlier decades.

The two methods differ most visibly in the late-sample rebound in cointegration and VAR, which is stronger under Topic-SCORE. They also differ in the year-to-year movements of robust inference and weak identification.

\section{Additional empirical comparisons}
\label{app:topic-summaries}

\subsection{Topic trends across resolutions}
\label{app:cross-resolution-trends}
Figures~\ref{fig:k15-k40-trends-1}--\ref{fig:k15-k40-trends-5} compare annual topic trends across all sampled journals from 1980 to 2020.
Each column shows one of the fifteen $K=15$ topics in the upper panel and the associated $K=40$ topics in the lower panel; the columns follow the order and groups of Table~\ref{tab:k15-topics}, and Table~\ref{tab:k15-k40-levels} reports the window averages behind the figures.
A $K=40$ topic is shown when more than 30 papers have that topic as their dominant topic in the $K=40$ model and the corresponding $K=15$ topic as their dominant topic in the $K=15$ model.

Tables~\ref{tab:btm_k15_topics} and~\ref{tab:btm_k40_topics} of the Online Appendix report the full topic lists, representative concepts and papers, and matching counts across initializations for the two models.

\begingroup
\newcommand{\TopicTrendPage}[2]{\begin{figure}[p]
        \centering
        \singlespacing

        \includegraphics[page=#1,width=\textwidth,height=0.74\textheight,keepaspectratio]{FigureS1-S5_K15_K40_by_group.pdf}
        \caption[Topic trends across resolutions: #2]{Topic trends across resolutions: #2.
            Upper panels show the broad topic at $K=15$: annual mean topic weights in gray and their five-year centered moving average in dark blue.
            Lower panels show the five-year centered moving averages of the $K=40$ topics that share more than 30 dominant-topic papers with the broad topic, labeled at the right.
            Moving-average windows are truncated at the endpoints, and vertical scales differ across panels.
            $^{\dagger}$Matched in fewer than seven of the nine comparison runs.}
        \label{fig:k15-k40-trends-#1}
    \end{figure}
}

\TopicTrendPage{1}{Linear Regression Models; microeconometrics for production, demand, and efficiency; Cointegration and VAR}
\TopicTrendPage{2}{Unit Root and Structural Breaks; Conditional Volatility and Long-Memory Models; Treatment Effect Identification}
\TopicTrendPage{3}{Panel Data and Spatial Models; High-Frequency Financial Econometrics; Robust Inference}
\TopicTrendPage{4}{Structural Discrete Choice Models; Hypothesis Testing and Specification Testing; Instrumental Variables and Weak Identification}
\TopicTrendPage{5}{Time-Series Forecasting; Bayesian Inference and Computation; Semiparametric and Nonparametric Methods}

\FloatBarrier
\endgroup

\begingroup
\small
\setlength{\tabcolsep}{5pt}
\begin{longtable}{@{}lrrr@{}}
\caption{Broad topics and their finer topics: mean topic weights at the start and end of the sample}\label{tab:k15-k40-levels}\\
\toprule
Topic & 1980--1984 & 2016--2020 & Change \\
\midrule
\endfirsthead
\multicolumn{4}{@{}l}{\small\textbf{Table \thetable\ (continued)}}\\[3pt]
\toprule
Topic & 1980--1984 & 2016--2020 & Change \\
\midrule
\endhead
\midrule
\multicolumn{4}{r@{}}{\footnotesize Continued on next page}\\
\endfoot
\bottomrule
\endlastfoot
\multicolumn{4}{@{}l}{\emph{Early emphasis}}\\
Linear Regression Models & 18.7 & 3.4 & $-15.4$ \\
\quad Serial Correlation & 8.3 & 1.1 & $-7.2$ \\
\quad Shrinkage$^{\dagger}$ & 7.6 & 1.5 & $-6.0$ \\
Production, Demand, and Efficiency & 13.2 & 4.2 & $-9.0$ \\
\quad Demand / Household & 6.8 & 3.3 & $-3.5$ \\
\quad Production / Efficiency & 5.6 & 1.3 & $-4.3$ \\
\addlinespace
\multicolumn{4}{@{}l}{\emph{Time-series wave}}\\
Cointegration and VAR & 2.7 & 3.4 & $+0.7$ \\
\quad Cointegration / VAR & 1.2 & 1.8 & $+0.6$ \\
\quad Near-Unit / Explosive Roots & 2.1 & 1.9 & $-0.2$ \\
Unit Root and Structural Breaks & 3.1 & 3.7 & $+0.6$ \\
\quad Seasonal Unit Roots & 0.8 & 1.5 & $+0.7$ \\
\quad Near-Unit / Explosive Roots & 2.1 & 1.9 & $-0.2$ \\
\quad Structural Breaks & 0.4 & 1.4 & $+1.0$ \\
\quad Seasonal Adjustment & 3.2 & 1.0 & $-2.2$ \\
Conditional Volatility and Long-Memory Models & 2.7 & 6.3 & $+3.6$ \\
\quad GARCH / ARCH & 1.0 & 2.0 & $+1.0$ \\
\quad Long Memory & 0.8 & 1.6 & $+0.8$ \\
\quad Stochastic / Multivariate Volatility & 0.4 & 3.4 & $+3.1$ \\
\quad EVT / Tail Risk & 0.6 & 2.9 & $+2.3$ \\
\quad Threshold Models & 0.5 & 1.4 & $+0.9$ \\
\addlinespace
\multicolumn{4}{@{}l}{\emph{Growth after 2000}}\\
Treatment Effect Identification & 3.6 & 12.6 & $+9.0$ \\
\quad Treatment Effects & 1.0 & 6.2 & $+5.2$ \\
\quad Nonparametric ID & 1.5 & 6.2 & $+4.6$ \\
\quad Inequality Measurement & 3.4 & 1.9 & $-1.5$ \\
Panel Data and Spatial Models & 2.7 & 9.7 & $+7.0$ \\
\quad Panel Data & 2.1 & 4.4 & $+2.3$ \\
\quad High-Dimensional Factors & 0.8 & 3.8 & $+3.0$ \\
\quad Spatial / Network & 0.7 & 2.5 & $+1.8$ \\
\quad High-Dim. Econometrics$^{\dagger}$ & 0.4 & 2.5 & $+2.2$ \\
High-Frequency Financial Econometrics & 1.6 & 7.5 & $+5.9$ \\
\quad High-Frequency Finance & 0.3 & 3.4 & $+3.0$ \\
\quad Stochastic / Multivariate Volatility & 0.4 & 3.4 & $+3.1$ \\
\quad Continuous-Time & 1.0 & 1.6 & $+0.6$ \\
Robust Inference & 2.8 & 6.3 & $+3.5$ \\
\quad HAC / Cluster-Robust$^{\dagger}$ & 0.9 & 2.2 & $+1.3$ \\
\quad Partial ID / Set Inference$^{\dagger}$ & 1.0 & 3.3 & $+2.3$ \\
\quad Inequality Measurement & 3.4 & 1.9 & $-1.5$ \\
\addlinespace
\multicolumn{4}{@{}l}{\emph{Decline or partial recovery}}\\
Structural Discrete Choice Models & 11.4 & 7.5 & $-3.9$ \\
\quad Discrete Choice / Count Data & 6.5 & 1.7 & $-4.7$ \\
\quad Dynamic Structural & 5.0 & 2.7 & $-2.2$ \\
\quad Survival / Duration & 1.7 & 1.7 & $0.0$ \\
\quad Nonparametric ID & 1.5 & 6.2 & $+4.6$ \\
\quad Demand / Household & 6.8 & 3.3 & $-3.5$ \\
\quad Inequality Measurement & 3.4 & 1.9 & $-1.5$ \\
Hypothesis Testing and Specification Testing & 10.2 & 6.8 & $-3.5$ \\
\quad Non-Nested Tests & 7.1 & 2.4 & $-4.7$ \\
\quad Specification Tests & 1.9 & 3.5 & $+1.6$ \\
\quad Serial Correlation & 8.3 & 1.1 & $-7.2$ \\
Instrumental Variables and Weak Identification & 10.3 & 4.8 & $-5.5$ \\
\quad Simultaneous Equations & 9.2 & 1.2 & $-8.0$ \\
\quad IV / Weak ID & 2.2 & 1.7 & $-0.5$ \\
\quad GEL / GMM & 1.2 & 2.0 & $+0.9$ \\
\addlinespace
\multicolumn{4}{@{}l}{\emph{Near-stable or persistently prominent}}\\
Time-Series Forecasting & 8.0 & 8.6 & $+0.7$ \\
\quad Forecasting & 2.1 & 3.1 & $+0.9$ \\
\quad Structural VAR / IRF & 1.3 & 2.8 & $+1.6$ \\
\quad Dynamic Structural & 5.0 & 2.7 & $-2.2$ \\
\quad Selection / Averaging & 1.5 & 1.5 & $0.0$ \\
\quad Seasonal Adjustment & 3.2 & 1.0 & $-2.2$ \\
\quad High-Dimensional Factors & 0.8 & 3.8 & $+3.0$ \\
Bayesian Inference and Computation & 5.1 & 5.2 & $+0.2$ \\
\quad Bayesian Inference & 3.3 & 1.9 & $-1.4$ \\
\quad Simulation-Based Inference & 1.4 & 2.4 & $+1.0$ \\
Semiparametric and Nonparametric Methods & 4.0 & 10.0 & $+6.0$ \\
\quad Limited DV & 2.8 & 3.6 & $+0.9$ \\
\quad Nonparametric Methods & 0.8 & 3.7 & $+2.9$ \\
\quad Nonparametric ID & 1.5 & 6.2 & $+4.6$ \\
\quad EVT / Tail Risk & 0.6 & 2.9 & $+2.3$ \\
\addlinespace
\end{longtable}
\vspace{-0.5\baselineskip}
{\footnotesize\textit{Notes:} Entries are mean topic weights in percent, all journals: annual prevalence smoothed by a five-year centered moving average and averaged within each window; changes are computed before rounding. Broad topics ($K=15$) are listed in the order of Table~\ref{tab:k15-topics}, each followed by the finer topics ($K=40$) that share more than 30 dominant-topic papers with it; a finer topic linked to two broad topics appears under both. Finer-topic labels are abbreviated as in Figures~\ref{fig:k15-k40-trends-1}--\ref{fig:k15-k40-trends-5}. $^{\dagger}$Matched in fewer than seven of the nine comparison runs.\par}
\endgroup

\subsection{Alternative reference group for journal comparisons}
\label{app:top-five-other-prevalence}

The main-text analysis measures relative topic prevalence by comparing the top-five journals with the full set of journals. Because the full-sample reference group also contains top-five papers, this construction draws the prevalence ratios toward one. We therefore repeat the comparison using non-top-five journals as the reference group.

For topic $k$ and year $y$, the relative prevalence measure is
$$
R_{ky}=\frac{\tilde\pi_{ky}^{\,\text{top five}}}{\tilde\pi_{ky}^{\,\text{other}}},
$$
where $\tilde\pi_{ky}^{\,g}$ is the five-year centered moving average of the prevalence $\pi_{ky}^{g}$ defined in Section~\ref{subsec:empirical-results} for journal group $g$.
The annual prevalences are smoothed separately for the two journal groups before their ratio is calculated.

\begin{figure}[htbp]
    \centering
    \includegraphics[
        width=\textwidth
    ]{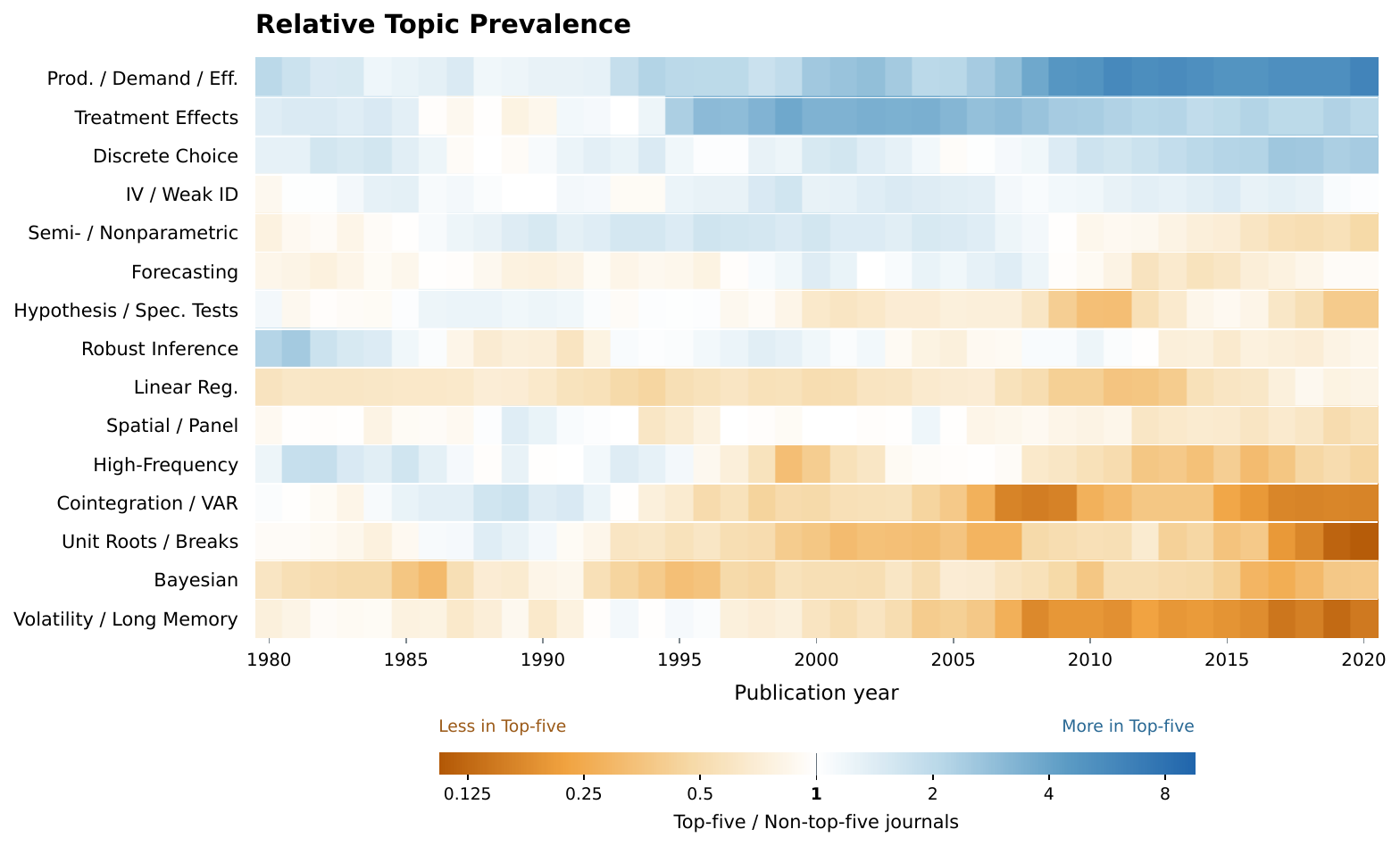}
    \caption{Relative topic prevalence: top-five versus other journals.  The figure reports the ratio of the smoothed annual mean topic weight in the top-five journals to that in all other journals. Both groups are evaluated using the same pooled $K=15$ BTM and the same topic labels. Annual mean topic weights are smoothed separately using a five-year centered window before the ratio is calculated.}
    \label{fig:k15-top-five-other-relative-prevalence}

\end{figure}

The patterns match those in Figure~\ref{fig:k15-relative-prevalence} of the main text, with larger departures from one because the numerator and denominator now come from separate journal groups.
The comparison therefore shows more clearly which topics receive relatively more emphasis in the top-five journals and which are more prominent elsewhere.

\section{Detailed Topic Tables}
\label{oa:topic-tables}
The following tables report the topics recovered by the concept-based BTM at
$K=15$ and $K=40$, by Topic-SCORE at $K=15$, and by the word-based BTM at
$K=15$.

\subsection{Recovered Topics at \texorpdfstring{\(K=15\)}{K=15}}
\label{app:topics-k15}

Table~\ref{tab:btm_k15_topics} reports all fifteen topics, with eight representative concepts and five papers for each topic. 
The concepts are selected from the twenty highest-log-lift concepts with support from at least four papers, taking account of clarity, redundancy, and coverage of the topic. 
Papers are selected from those assigned to the topic as their dominant topic, considering both their topic weights and methodological content. 
Each paper appears once in the table. Bracketed counts report how many of the nine converged runs ranked second through tenth by training score yield a match to the corresponding topic in the highest-scoring run. All fifteen topics are matched in all nine comparison runs.
The matching procedure is described in supplementary Section~\ref{app:btm-initialization-stability}.
Section~\ref{app:word-btm-baseline} uses the same log-lift and restart rules for the word-based comparison.

\begingroup
\small
\singlespacing
\setlength{\parskip}{0pt}
\setlength{\LTpre}{8pt}
\setlength{\LTpost}{8pt}
\renewcommand{\arraystretch}{1.0}

\begin{xltabular}{\textwidth}{@{}>{\flexiblelines[1.5em]\arraybackslash}X@{}}
\caption{Recovered topics at $K=15$}
\label{tab:btm_k15_topics}\\
\toprule
\endfirsthead
\multicolumn{1}{@{}l}{\small\textbf{Table \thetable\ (continued)}}\\[3pt]
\toprule
\endhead
\midrule
\multicolumn{1}{r@{}}{\footnotesize Continued on next page}\\
\endfoot
\bottomrule
\endlastfoot

\textbf{1. Semiparametric and Nonparametric Methods} [9/9] \textit{(Semi-/Nonparametric)}\newline
\textbf{Representative concepts:} Nonparametric estimation of the conditional quantile; Additive model; Average derivative estimator; Penalized sieve minimum distance estimator; Series estimators; Single-index restriction; Marginal integration; Semiparametric conditional moment restriction models.\newline
\textbf{Top papers:}\newline
1. Newey (2013): \href{https://doi.org/10.1257/aer.103.3.550}{Nonparametric Instrumental Variables Estimation}.\newline
2. Coppejans and Sieg (2005): \href{https://doi.org/10.1198/073500104000000497}{Kernel Estimation of Average Derivatives and Differences}.\newline
3. Newey, Hsieh, and Robins (2004): \href{https://doi.org/10.1111/j.1468-0262.2004.00518.x}{Twicing Kernels and a Small Bias Property of Semiparametric Estimators}.\newline
4. Song (2008): \href{https://doi.org/10.1017/s0266466608080584}{Uniform Convergence of Series Estimators over Function Spaces}.\newline
5. Duncan (1986): \href{https://doi.org/10.1016/0304-4076(86)90010-2}{A semi-parametric censored regression estimator}.\\[5pt]
\midrule

\textbf{2. Hypothesis Testing and Specification Testing} [9/9] \textit{(Hypothesis / Spec. Tests)}\newline
\textbf{Representative concepts:} Cox test; J test; One-step classical Vuong test; Artificial regression testing; Neyman C(\(\alpha\)) tests; Maximized Monte Carlo test; Information matrix test; RESET test.\newline
\textbf{Top papers:}\newline
1. White (1982): \href{https://doi.org/10.1016/0304-4076(82)90007-0}{Regularity Conditions for Cox's Test of Non-Nested Hypotheses}.\newline
2. Berrendero and Cárcamo (2011): \href{https://doi.org/10.1198/jbes.2010.07224}{Tests for the Second Order Stochastic Dominance Based on L-Statistics}.\newline
3. Farebrother (1987): \href{https://doi.org/10.1016/0304-4076(87)90007-8}{The statistical foundations of a class of parametric tests for heteroscedasticity}.\newline
4. Boero, Smith, and Wallis (2004): \href{https://doi.org/10.1016/j.jeconom.2003.10.032}{Decompositions of Pearson's chi-squared test}.\newline
5. Hagemann (2012): \href{https://doi.org/10.1016/j.jeconom.2011.09.037}{A simple test for regression specification with non-nested alternatives}.\\[5pt]
\midrule

\textbf{3. Unit Root and Structural Breaks} [9/9] \textit{(Unit Roots / Breaks)}\newline
\textbf{Representative concepts:} Unit root tests allowing a break in the trend function; Phillips--Perron unit root test; Tests for seasonal unit roots; GLS detrending; Trend stationarity with a break in the trend; Tests for a change in persistence; Augmented HEGY tests for seasonal unit roots; Point-optimal tests of a unit root.\newline
\textbf{Top papers:}\newline
1. Sen (2003): \href{https://doi.org/10.1111/1368-423x.t01-1-00117}{Limiting behaviour of Dickey-Fuller F-tests under the crash model alternative}.\newline
2. Smith and Taylor (1998): \href{https://doi.org/10.1016/s0304-4076(97)00102-4}{Additional critical values and asymptotic representations for seasonal unit root tests}.\newline
3. Banerjee, Lumsdaine, and Stock (1992): \href{https://doi.org/10.1080/07350015.1992.10509905}{Recursive and Sequential Tests of the Unit-Root and Trend-Break Hypotheses: Theory and International Evidence}.\newline
4. Muller and Elliott (2003): \href{https://doi.org/10.1111/1468-0262.00447}{Tests for Unit Roots and the Initial Condition}.\newline
5. Lumsdaine and Papell (1997): \href{https://doi.org/10.1162/003465397556791}{Multiple Trend Breaks and the Unit-Root Hypothesis}.\\[5pt]
\midrule

\textbf{4. Linear Regression Models} [9/9] \textit{(Linear Reg.)}\newline
\textbf{Representative concepts:} Best linear unbiased estimator; Stein-rule estimator; Zellner's seemingly unrelated regression estimator; weighted least squares; Iterated Prais-Winsten estimator; Minimum mean squared error estimator; Estimation of the disturbance variance; Cochrane-Orcutt estimator.\newline
\textbf{Top papers:}\newline
1. Puntanen, Styan, and Tian (2005): \href{https://doi.org/10.1017/s0266466605050292}{Three Rank Formulas Associated with the Covariance Matrices of the BLUE and the OLSE in the General Linear Model}.\newline
2. Gelfand and Dey (1988): \href{https://doi.org/10.1016/0304-4076(88)90065-6}{Improved estimation of the disturbance variance in a linear regression model}.\newline
3. Trenkler (1984): \href{https://doi.org/10.1016/0304-4076(84)90045-9}{On the performance of biased estimators in the linear regression model with correlated or heteroscedastic errors}.\newline
4. Grubb and Magee (1988): \href{https://doi.org/10.1017/s0266466600012081}{A Variance Comparison of OLS and Feasible GLS Estimators}.\newline
5. Carter (1981): \href{https://doi.org/10.1016/0304-4076(81)90063-4}{Improved Stein-rule estimator for regression problems}.\\[5pt]
\midrule

\textbf{5.  Panel Data and Spatial Models} [9/9] \textit{(Spatial / Panel)}\newline
\textbf{Representative concepts:} Common correlated effects estimator; Heterogeneous Slope Coefficients; Bias corrections for averages over the fixed effects; Unit root spatial dynamic panel data model; Principal component analysis estimation of common factors; Endogenous spatial weight matrix; Within-groups estimator; Classifier-Lasso.\newline
\textbf{Top papers:}\newline
1. Hahn and Kuersteiner (2011): \href{https://doi.org/10.1017/s0266466611000028}{Bias Reduction for Dynamic Nonlinear Panel Models with Fixed Effects}.\newline
2. Bai (2013): \href{https://doi.org/10.3982/ECTA9409}{Fixed-Effects Dynamic Panel Models, a Factor Analytical Method}.\newline
3. Pesaran (2006): \href{https://doi.org/10.1111/j.1468-0262.2006.00692.x}{Estimation and Inference in Large Heterogeneous Panels with a Multifactor Error Structure}.\newline
4. Nickell (1981): \href{https://doi.org/10.2307/1911408}{Biases in Dynamic Models with Fixed Effects}.\newline
5. Lam and Souza (2020): \href{https://doi.org/10.1080/07350015.2019.1569526}{Estimation and Selection of Spatial Weight Matrix in a Spatial Lag Model}.\\[5pt]
\midrule

\textbf{6. Conditional Volatility and Long-Memory Models} [9/9] \textit{(Volatility / Long Memory)}\newline
\textbf{Representative concepts:} Integrated GARCH effects; Geweke--Porter-Hudak log-periodogram estimator; Parameter restrictions for nonnegativity of the GARCH conditional variance; Asymptotic distribution of the local Whittle estimator; Autocorrelation function of squared observations; Power GARCH(p,q) models; Existence conditions for fourth moments; Asymmetric GARCH model.\newline
\textbf{Top papers:}\newline
1. Smith (2005): \href{https://doi.org/10.1198/073500104000000280}{Level Shifts and the Illusion of Long Memory in Economic Time Series}.\newline
2. Ling and McAleer (2002): \href{https://doi.org/10.1017/s0266466602183071}{Necessary and Sufficient Moment Conditions for the GARCH(r,s) and Asymmetric Power GARCH(r,s) Models}.\newline
3. Mittnik, Paolella, and Rachev (2002): \href{https://doi.org/10.1016/s0304-4076(01)00089-6}{Stationarity of stable power-GARCH processes}.\newline
4. Andrews and Guggenberger (2003): \href{https://doi.org/10.1111/1468-0262.00420}{A Bias-Reduced Log-Periodogram Regression Estimator for the Long-Memory Parameter}.\newline
5. Davidson (2004): \href{https://doi.org/10.1198/073500103288619359}{Moment and Memory Properties of Linear Conditional Heteroscedasticity Models, and a New Model}.\\[5pt]
\midrule

\textbf{7. Cointegration and VAR} [9/9] \textit{(Cointegration / VAR)}\newline
\textbf{Representative concepts:} Narrow band least squares estimator; Weak cointegration; Cointegration for I(2) variables; Canonical cointegrating regression; Triangular error correction model; Maximum likelihood estimation of cointegrated systems; Cointegration rank tests; Fully modified ordinary least squares estimator.\newline
\textbf{Top papers:}\newline
1. Bierens and Martins (2010): \href{https://doi.org/10.1017/s0266466609990648}{Time-Varying Cointegration}.\newline
2. la Cour (1998): \href{https://doi.org/10.1017/s0266466698142020}{A Parametric Characterization of Integrated Vector Autoregressive (VAR) Processes}.\newline
3. Kim (2003): \href{https://doi.org/10.1017/s0266466603194078}{Inference on Segmented Cointegration}.\newline
4. Johansen (1991): \href{https://doi.org/10.2307/2938278}{Estimation and Hypothesis Testing of Cointegration Vectors in Gaussian Vector Autoregressive Models}.\newline
5. Robinson and Iacone (2005): \href{https://doi.org/10.1016/j.jeconom.2004.09.009}{Cointegration in fractional systems with deterministic trends}.\\[5pt]
\midrule

\textbf{8. Instrumental Variables and Weak Identification} [9/9] \textit{(IV / Weak ID)}\newline
\textbf{Representative concepts:} Bias-corrected two-stage least squares estimator; GMM Lagrange multiplier statistic; Bekker many-instrument sequence; Instrument relevance; Fuller's modified limited information estimator; Weak-Instrument Asymptotics; Many-instrument asymptotics; Kleibergen K statistic.\newline
\textbf{Top papers:}\newline
1. Phillips (1980): \href{https://doi.org/10.2307/1912937}{The Exact Distribution of Instrumental Variable Estimators in an Equation Containing n + 1 Endogenous Variables}.\newline
2. Chao and Swanson (2005): \href{https://doi.org/10.1111/j.1468-0262.2005.00632.x}{Consistent Estimation with a Large Number of Weak Instruments}.\newline
3. Poskitt and Skeels (2009): \href{https://doi.org/10.1111/j.1368-423x.2008.00268.x}{Assessing the magnitude of the concentration parameter in a simultaneous equations model}.\newline
4. Anatolyev (2013): \href{https://doi.org/10.1111/j.1368-423x.2012.00383.x}{Instrumental variables estimation and inference in the presence of many exogenous regressors}.\newline
5. Skeels (1995): \href{https://doi.org/10.1017/s0266466600009385}{Instrumental Variables Estimation in Misspecified Single Equations}.\\[5pt]
\midrule

\textbf{9. Robust Inference} [9/9]\newline
\textbf{Representative concepts:} Optimal bandwidth for the HAC estimator; Estimated variance of inequality measures; Inference in quantile regression; Asymptotic refinements; Empirical likelihood block bootstrap; Fixed-b critical values; Kernel estimators of covariance matrices; Heteroskedasticity and autocorrelation robust tests.\newline
\textbf{Top papers:}\newline
1. Bester et al. (2016): \href{https://doi.org/10.1017/s0266466614000814}{Fixed-b Asymptotics for Spatially Dependent Robust Nonparametric Covariance Matrix Estimators}.\newline
2. Cowell (1989): \href{https://doi.org/10.1016/0304-4076(89)90073-0}{Sampling variance and decomposable inequality measures}.\newline
3. Andrews (2004): \href{https://doi.org/10.1111/j.1468-0262.2004.00509.x}{The Block-Block Bootstrap: Improved Asymptotic Refinements}.\newline
4. Whang (2006): \href{https://doi.org/10.1017/s0266466606060087}{Smoothed Empirical Likelihood Methods for Quantile Regression Models}.\newline
5. Phillips (2005): \href{https://doi.org/10.1017/s0266466605050085}{HAC Estimation by Automated Regression}.\\[5pt]
\midrule

\textbf{10. Time-Series Forecasting} [9/9] \textit{(Forecasting)}\newline
\textbf{Representative concepts:} Nowcasting; Data revisions; Forecast combination; Estimated combination weights; Nelson-Siegel yield curve specification; Identification of structural shocks; Factor-augmented vector autoregressive model; Real-time forecasting.\newline
\textbf{Top papers:}\newline
1. LeSage and Magura (1992): \href{https://doi.org/10.1080/07350015.1992.10509920}{A Mixture-Model Approach to Combining Forecasts}.\newline
2. Capistrán and Timmermann (2009): \href{https://doi.org/10.1198/jbes.2009.07211}{Forecast Combination With Entry and Exit of Experts}.\newline
3. Diebold, Li, and Yue (2008): \href{https://doi.org/10.1016/j.jeconom.2008.08.017}{Global yield curve dynamics and interactions: A dynamic Nelson-Siegel approach}.\newline
4. Jacobs and van Norden (2011): \href{https://doi.org/10.1016/j.jeconom.2010.04.010}{Modeling data revisions: Measurement error and dynamics of "true" values}.\newline
5. Stock and Watson (2002): \href{https://doi.org/10.1198/073500102317351921}{Macroeconomic Forecasting Using Diffusion Indexes}.\\[5pt]
\midrule

\textbf{11. Treatment Effect Identification} [9/9] \textit{(Treatment Effects)}\newline
\textbf{Representative concepts:} Average treatment effect; Marginal Treatment Effect; Monotone treatment response; Discrete instrument; Bounds on treatment effects; Rank similarity; Potential outcomes; Multivalued treatments.\newline
\textbf{Top papers:}\newline
1. Dehejia (2005): \href{https://doi.org/10.1016/j.jeconom.2004.04.006}{Program evaluation as a decision problem}.\newline
2. Mourifié and Wan (2017): \href{https://doi.org/10.1162/rest_a_00622}{Testing Local Average Treatment Effect Assumptions}.\newline
3. Okumura and Usui (2014): \href{https://doi.org/10.3982/qe268}{Concave-monotone treatment response and monotone treatment selection: With an application to the returns to schooling}.\newline
4. Brinch, Mogstad, and Wiswall (2017): \href{https://doi.org/10.1086/692712}{Beyond LATE with a Discrete Instrument}.\newline
5. Lee and Salanié (2018): \href{https://doi.org/10.3982/ecta14269}{Identifying Effects of Multivalued Treatments}.\\[5pt]
\midrule

\textbf{12. Structural Discrete Choice Models} [9/9] \textit{(Discrete Choice)}\newline
\textbf{Representative concepts:} Hotz-Miller estimator for structural dynamic discrete choice models; Mixed Poisson regression model; Competing Risks Model; discrete duration model; Stochastic dynamic programming; Dynamic games; Conditional Choice Probabilities; Overdispersion.\newline
\textbf{Top papers:}\newline
1. Eisenhauer (2019): \href{https://doi.org/10.1002/jae.2648}{The approximate solution of finite-horizon discrete-choice dynamic programming models}.\newline
2. Winkelmann (1995): \href{https://doi.org/10.1080/07350015.1995.10524620}{Duration Dependence and Dispersion in Count-Data Models}.\newline
3. Heckman and Singer (1984): \href{https://doi.org/10.2307/2297689}{The Identifiability of the Proportional Hazard Model}.\newline
4. Kooreman (1994): \href{https://doi.org/10.1002/jae.3950090303}{Estimation of econometric models of some discrete games}.\newline
5. Hotz and Miller (1993): \href{https://doi.org/10.2307/2298122}{Conditional Choice Probabilities and the Estimation of Dynamic Models}.\\[5pt]
\midrule

\textbf{13. Bayesian Inference and Computation} [9/9] \textit{(Bayesian)}\newline
\textbf{Representative concepts:} Diffuse prior; Nonlinear non-Gaussian state-space models; Simulation smoothing; Reference prior; Monte Carlo importance sampling; Metropolis--Hastings algorithm; marginal likelihood; Gibbs sampler.\newline
\textbf{Top papers:}\newline
1. Leamer (1992): \href{https://doi.org/10.2307/2951572}{Bayesian Elicitation Diagnostics}.\newline
2. Van Dijk, Kloek, and Boender (1985): \href{https://doi.org/10.1016/0304-4076(85)90030-2}{Posterior moments computed by mixed integration}.\newline
3. Chib and Ramamurthy (2010): \href{https://doi.org/10.1016/j.jeconom.2009.08.003}{Tailored randomized block MCMC methods with application to DSGE models}.\newline
4. Scharth and Kohn (2016): \href{https://doi.org/10.1016/j.jeconom.2015.03.047}{Particle efficient importance sampling}.\newline
5. Tanizaki and Mariano (1998): \href{https://doi.org/10.1016/s0304-4076(97)80226-6}{Nonlinear and non-Gaussian state-space modeling with Monte Carlo simulations}.\\[5pt]
\midrule

\textbf{14. High-Frequency Financial Econometrics} [9/9] \textit{(High-Frequency)}\newline
\textbf{Representative concepts:} Non-synchronous data; Quadratic covariation; Realized kernel; Jump-diffusion models; Infinite-activity jumps; Realized covolatility matrix; Market microstructure noise; Multipower variation.\newline
\textbf{Top papers:}\newline
1. Bollerslev, Law, and Tauchen (2008): \href{https://doi.org/10.1016/j.jeconom.2008.01.006}{Risk, jumps, and diversification}.\newline
2. Aït-Sahalia, Jacod, and Li (2012): \href{https://doi.org/10.1016/j.jeconom.2011.12.004}{Testing for jumps in noisy high frequency data}.\newline
3. Bollerslev, Meddahi, and Nyawa (2019): \href{https://doi.org/10.1016/j.jeconom.2019.04.023}{High-dimensional multivariate realized volatility estimation}.\newline
4. Bollerslev and Todorov (2011): \href{https://doi.org/10.3982/ECTA9240}{Estimation of Jump Tails}.\newline
5. Lam and Feng (2018): \href{https://doi.org/10.1016/j.jeconom.2018.06.001}{A nonparametric eigenvalue-regularized integrated covariance matrix estimator for asset return data}.\\[5pt]
\midrule

\textbf{15. microeconometrics for production, demand, and efficiency} [9/9] \textit{(Prod. / Demand / Eff.)}\newline
\textbf{Representative concepts:} Translog functional form; Allocative inefficiency; Returns to scale; generalized Leontief cost function; Collective labor supply model; Multiproduct cost functions; Exact aggregation; PIGL demand systems.\newline
\textbf{Top papers:}\newline
1. Donni and Matteazzi (2018): \href{https://doi.org/10.1002/jae.2652}{Collective decisions, household production, and labor force participation}.\newline
2. Pulley and Braunstein (1992): \href{https://doi.org/10.2307/2109653}{A Composite Cost Function for Multiproduct Firms With An Application to Economies of Scope in Banking}.\newline
3. Kumbhakar (1997): \href{https://doi.org/10.1016/0304-4076(95)01796-8}{Modeling allocative inefficiency in a translog cost function and cost share equations: An exact relationship}.\newline
4. Barnett and Lee (1985): \href{https://doi.org/10.2307/1913216}{The Global Properties of the Minflex Laurent, Generalized Leontief, and Translog Flexible Functional Forms}.\newline
5. Diewert and Wales (1988): \href{https://doi.org/10.1080/07350015.1988.10509667}{Normalized Quadratic Systems of Consumer Demand Functions}.\\[5pt]

\end{xltabular}
\endgroup

\subsection{Recovered Topics at \texorpdfstring{\(K=40\)}{K=40}}
\label{app:topics-k40}

Table~\ref{tab:btm_k40_topics} reports all forty topics, with eight
representative concepts and five papers for each topic. Concepts
are selected from the twenty highest-log-lift concepts with support
from at least four papers, taking account of clarity, redundancy,
and coverage of the topic. Papers are selected from those assigned
to the topic as their dominant topic, considering their topic weights
and methodological content. Each paper appears once in the table.
The label for Topic~38 is provisional. Parenthetical names are the short
labels used in the figures.

Bracketed counts report how many of the nine converged runs ranked second
through tenth by training score yield a match to the corresponding topic
in the highest-scoring run. The matching procedure is described in the
Supplemental Appendix (Section~\ref{app:btm-initialization-stability}).
Twenty-six of the forty topics are matched in at least seven of the nine
comparison runs.

\begingroup
\small
\singlespacing
\setlength{\parskip}{0pt}
\setlength{\LTpre}{8pt}
\setlength{\LTpost}{8pt}
\renewcommand{\arraystretch}{1.0}

\begin{xltabular}{\textwidth}{@{}>{\flexiblelines[1.5em]\arraybackslash}X@{}}
\caption{Recovered topics at $K=40$}
\label{tab:btm_k40_topics}\\
\toprule
\endfirsthead
\multicolumn{1}{@{}l}{\small\textbf{Table \thetable\ (continued)}}\\[3pt]
\toprule
\endhead
\midrule
\multicolumn{1}{r@{}}{\footnotesize Continued on next page}\\
\endfoot
\bottomrule
\endlastfoot

\textbf{1. Limited Dependent Variable Models} [9/9] \textit{(Limited DV)}\newline
\textbf{Representative concepts:} Semiparametric index models; Semiparametric analysis of binary response; Semiparametric weighted least squares estimation; Maximum score estimator; Type 3 Tobit model; Heteroskedastic binary response models; Symmetrically trimmed least squares estimation; Censored least absolute deviations estimator.\newline
\textbf{Top papers:}\newline
1. Ai (1994): \href{https://doi.org/10.1016/0304-4076(94)90020-5}{A semiparametric efficiency bound of a disequilibrium model without observed regime}.\newline
2. Duncan (1986): \href{https://doi.org/10.1016/0304-4076(86)90010-2}{A semi-parametric censored regression estimator}.\newline
3. Ichimura (1993): \href{https://doi.org/10.1016/0304-4076(93)90114-k}{Semiparametric least squares (SLS) and weighted SLS estimation of single-index models}.\newline
4. Manski (1985): \href{https://doi.org/10.1016/0304-4076(85)90009-0}{Semiparametric analysis of discrete response. Asymptotic properties of the maximum score estimator}.\newline
5. Abrevaya and Shin (2011): \href{https://doi.org/10.1111/j.1368-423x.2011.00352.x}{Rank estimation of partially linear index models}.\\[5pt]
\midrule

\textbf{2. Non-Nested Model Tests} [7/9] \textit{(Non-Nested Tests)}\newline
\textbf{Representative concepts:} Tests of non-nested regression models; Cox test; J test; Artificial regression testing; Maximized Monte Carlo test; White's test for heteroskedasticity of unspecified form; Information matrix test; Breusch-Pagan test for heteroscedasticity.\newline
\textbf{Top papers:}\newline
1. White (1982): \href{https://doi.org/10.1016/0304-4076(82)90007-0}{Regularity conditions for cox's test of non-nested hypotheses}.\newline
2. Dastoor (1985): \href{https://doi.org/10.1016/0304-4076(85)90011-9}{A classical approach to Cox's test for non-nested hypotheses}.\newline
3. Dastoor (1983): \href{https://doi.org/10.1016/0304-4076(83)90014-3}{Some aspects of testing non-nested hypotheses}.\newline
4. Pesaran (1987): \href{https://doi.org/10.1017/s0266466600004138}{Global and Partial Non-Nested Hypotheses and Asymptotic Local Power}.\newline
5. Dastoor and McAleer (1989): \href{https://doi.org/10.1017/s0266466600012275}{Some Power Comparisons of Joint and Paired Tests for Nonnested Models under Local Hypotheses}.\\[5pt]
\midrule

\textbf{3. Cointegration and VAR} [8/9] \textit{(Cointegration / VAR)}\newline
\textbf{Representative concepts:} Canonical cointegrating regression; Residual-based augmented Dickey--Fuller test; Cointegration for I(2) variables; Maximum likelihood estimation of cointegrated systems; Cointegration rank tests; Fully modified ordinary least squares estimator; Triangular error correction model; Dynamic ordinary least squares.\newline
\textbf{Top papers:}\newline
1. Bierens and Martins (2010): \href{https://doi.org/10.1017/s0266466609990648}{Time-varying cointegration}.\newline
2. Johansen (1991): \href{https://doi.org/10.2307/2938278}{Estimation and Hypothesis Testing of Cointegration Vectors in Gaussian Vector Autoregressive Models}.\newline
3. la Cour (1998): \href{https://doi.org/10.1017/s0266466698142020}{A parametric characterization of integrated vector autoregressive (VAR) processes}.\newline
4. Kim (2003): \href{https://doi.org/10.1017/s0266466603194078}{Inference on segmented cointegration}.\newline
5. Yang (1998): \href{https://doi.org/10.1016/s0304-4076(97)00104-8}{System estimators of cointegrating matrix in absence of normalising information}.\\[5pt]
\midrule

\textbf{4. Panel Data Models} [9/9] \textit{(Panel Data)}\newline
\textbf{Representative concepts:} Bias corrections for averages over the fixed effects; Within-groups estimator; Autoregressive panel data models; Heterogeneous Slope Coefficients; Fixed effects quasi maximum likelihood estimator; Common correlated effects estimator; Dynamic nonlinear panel data models; Arellano--Bond GMM estimator.\newline
\textbf{Top papers:}\newline
1. Hahn and Moon (2010): \href{https://doi.org/10.1017/s0266466609990132}{Panel data models with finite number of multiple equilibria}.\newline
2. Hahn and Meinecke (2005): \href{https://doi.org/10.1017/s0266466605050243}{Time-invariant regressor in nonlinear panel model with fixed effects}.\newline
3. Li and Hsiao (1998): \href{https://doi.org/10.1016/s0304-4076(98)00013-x}{Testing serial correlation in semiparametric panel data models}.\newline
4. Nickell (1981): \href{https://doi.org/10.2307/1911408}{Biases in Dynamic Models with Fixed Effects}.\newline
5. Hahn and Kuersteiner (2011): \href{https://doi.org/10.1017/s0266466611000028}{Bias reduction for dynamic nonlinear panel models with fixed effects}.\\[5pt]
\midrule

\textbf{5. Seasonal Unit-Root Tests} [9/9] \textit{(Seasonal Unit Roots)}\newline
\textbf{Representative concepts:} regression-based tests for seasonal unit roots; GLS detrending; Augmented HEGY tests for seasonal unit roots; efficient unit root tests; Single-frequency unit root tests; Monthly Hylleberg--Engle--Granger--Yoo procedure; Point-optimal tests of a unit root; Canova--Hansen test.\newline
\textbf{Top papers:}\newline
1. Smith and Taylor (1998): \href{https://doi.org/10.1016/s0304-4076(97)00102-4}{Additional critical values and asymptotic representations for seasonal unit root tests}.\newline
2. Astill and Taylor (2018): \href{https://doi.org/10.1111/ectj.12111}{Robust tests for deterministic seasonality and seasonal mean shifts}.\newline
3. Smith, Taylor, and del Barrio Castro (2009): \href{https://doi.org/10.1017/s0266466608090166}{Regression-based seasonal unit root tests}.\newline
4. Harvey, Leybourne, and Taylor (2008): \href{https://doi.org/10.1111/j.1368-423x.2008.00258.x}{Seasonal unit root tests and the role of initial conditions}.\newline
5. Rodrigues and Taylor (2007): \href{https://doi.org/10.1016/j.jeconom.2006.10.007}{Efficient tests of the seasonal unit root hypothesis}.\\[5pt]
\midrule

\textbf{6. Nonparametric Methods} [9/9]\newline
\textbf{Representative concepts:} Multivariate nonparametric regression; Local linear nonparametric estimator; Penalized sieve minimum distance estimator; Nadaraya--Watson estimator; nearest-neighbor nonparametric regression; Local polynomial estimator; Series estimators; Backfitting.\newline
\textbf{Top papers:}\newline
1. Newey (2013): \href{https://doi.org/10.1257/aer.103.3.550}{Nonparametric Instrumental Variables Estimation}.\newline
2. Cui, Kirkby, and Nguyen (2020): \href{https://doi.org/10.1017/s0266466619000112}{Nonparametric density estimation by b-spline duality}.\newline
3. Lee, Mammen, and Park (2014): \href{https://doi.org/10.1111/ectj.12017}{Backfitting and smooth backfitting in varying coefficient quantile regression}.\newline
4. Song (2008): \href{https://doi.org/10.1017/s0266466608080584}{Uniform convergence of series estimators over function spaces}.\newline
5. Li and Gong (2008): \href{https://doi.org/10.1111/j.1368-423x.2008.00238.x}{K-nearest-neighbour non-parametric estimation of regression functions in the presence of irrelevant variables}.\\[5pt]
\midrule

\textbf{7. Near-Unit-Root and Explosive Processes} [9/9] \textit{(Near-Unit / Explosive Roots)}\newline
\textbf{Representative concepts:} Coexplosive process; Moderate deviations from a unit root; mildly explosive process; Explosive autoregression; Estimation of autoregressive roots near unity; Local-to-unity and unit-root autoregressive parameter; Exact confidence intervals for the autoregressive parameter; Infinite-variance innovations.\newline
\textbf{Top papers:}\newline
1. Phillips, Wu, and Yu (2011): \href{https://doi.org/10.1111/j.1468-2354.2010.00625.x}{EXPLOSIVE BEHAVIOR IN THE 1990s NASDAQ: WHEN DID EXUBERANCE ESCALATE ASSET VALUES?}.\newline
2. Engsted and Nielsen (2012): \href{https://doi.org/10.1111/j.1368-423x.2012.00369.x}{Testing for rational bubbles in a coexplosive vector autoregression}.\newline
3. Aue and Horváth (2007): \href{https://doi.org/10.1017/s0266466607070090}{A limit theorem for mildly explosive autoregression with stable errors}.\newline
4. Phillips, Magdalinos, and Giraitis (2010): \href{https://doi.org/10.1016/j.jeconom.2010.01.009}{Smoothing local-to-moderate unit root theory}.\newline
5. Phillips and Magdalinos (2007): \href{https://doi.org/10.1016/j.jeconom.2005.08.002}{Limit theory for moderate deviations from a unit root}.\\[5pt]
\midrule

\textbf{8. Specification Tests} [9/9]\newline
\textbf{Representative concepts:} Hellinger-metric nonparametric test for conditional independence; Khmaladze martingale transformation; generalized spectral test; Tests of stochastic monotonicity; Conditional Kolmogorov--Smirnov specification tests; Cramér--von--Mises goodness-of-fit test; Ljung--Box test; Integrated conditional moment test.\newline
\textbf{Top papers:}\newline
1. Bugni et al. (2009): \href{https://doi.org/10.1111/j.1368-423x.2008.00266.x}{Goodness-of-fit tests for functional data}.\newline
2. Andrews (1997): \href{https://doi.org/10.2307/2171880}{A Conditional Kolmogorov Test}.\newline
3. Anderson (1996): \href{https://doi.org/10.2307/2171961}{Nonparametric Tests of Stochastic Dominance in Income Distributions}.\newline
4. Bai (2003): \href{https://doi.org/10.1162/003465303322369704}{Testing Parametric Conditional Distributions of Dynamic Models}.\newline
5. Whang (2000): \href{https://doi.org/10.1016/s0304-4076(99)00078-0}{Consistent bootstrap tests of parametric regression functions}.\\[5pt]
\midrule

\textbf{9. Shrinkage Estimation} [5/9] \textit{(Shrinkage)}\newline
\textbf{Representative concepts:} Stein-rule estimator; Mean Squared Error Dominance; Two-sample heteroscedastic linear model; Minimum mean squared error estimator; Quadratic risk; Shrinkage estimator; Small-disturbance asymptotics; Pre-test estimator.\newline
\textbf{Top papers:}\newline
1. Carter (1981): \href{https://doi.org/10.1016/0304-4076(81)90063-4}{Improved Stein-rule estimator for regression problems}.\newline
2. Ohtani (1999): \href{https://doi.org/10.1016/S0304-4076(98)00030-X}{Inadmissibility of the Stein-rule estimator under the balanced loss function}.\newline
3. Namba (2002): \href{https://doi.org/10.1017/s0266466602185033}{PMSE performance of the biased estimators in a linear regression model when relevant regressors are omitted}.\newline
4. Lin and Kmenta (1982): \href{https://doi.org/10.2307/1925948}{Ridge Regression under Alternative Loss Criteria}.\newline
5. Hill and Ziemer (1984): \href{https://doi.org/10.1016/0304-4076(84)90047-2}{The risk of general Stein-like estimators in the presence of multicollinearity}.\\[5pt]
\midrule

\textbf{10. Serial Correlation in Regression Models} [4/9] \textit{(Serial Correlation)}\newline
\textbf{Representative concepts:} serial correlation of regression errors; Testing for autoregressive disturbances; Durbin-Watson test; Regression model with AR(1) disturbances; Test of AR(1) against MA(1) disturbances; Lagrange multiplier test for zero first-order serial correlation assuming random individual effects; Cochrane-Orcutt estimator; Joint Lagrange multiplier test.\newline
\textbf{Top papers:}\newline
1. Cushing and McGarvey (1992): \href{https://doi.org/10.2307/2526987}{Filtering as a Test of Specification}.\newline
2. Krämer (1985): \href{https://doi.org/10.1016/0304-4076(85)90005-3}{The power of the Durbin-Watson test for regressions without an intercept}.\newline
3. Dufour and Dagenais (1985): \href{https://doi.org/10.1016/0304-4076(85)90012-0}{Durbin-Watson tests for serial correlation in regressions with missing observations}.\newline
4. Martellosio (2010): \href{https://doi.org/10.1017/s0266466609090641}{Power properties of invariant tests for spatial autocorrelation in linear regression}.\newline
5. Pfeffermann, Feder, and Signorelli (1998): \href{https://doi.org/10.1080/07350015.1998.10524773}{Estimation of Autocorrelations of Survey Errors with Application to Trend Estimation in Small Areas}.\\[5pt]
\midrule

\textbf{11. Nonparametric Identification} [9/9] \textit{(Nonparametric ID)}\newline
\textbf{Representative concepts:} completeness; incomplete information game; Nonparametric triangular system model; Nonseparable models; Static game with complete information; Multiple equilibria; Control function approach; average structural function.\newline
\textbf{Top papers:}\newline
1. Andrews (2017): \href{https://doi.org/10.1016/j.jeconom.2017.05.011}{Examples of L2-complete and boundedly-complete distributions}.\newline
2. Gimenes and Guerre (2020): \href{https://doi.org/10.1016/j.jeconom.2019.12.018}{Nonparametric identification of an interdependent value model with buyer covariates from first-price auction bids}.\newline
3. Dunker et al. (2018): \href{https://doi.org/10.1016/j.jeconom.2018.01.010}{Nonparametric identification of the distribution of random coefficients in binary response static games of complete information}.\newline
4. Xu (2014): \href{https://doi.org/10.1111/ectj.12026}{Estimation of discrete games with correlated types}.\newline
5. Kasy (2011): \href{https://doi.org/10.1017/s0266466610000460}{Identification in triangular systems using control functions}.\\[5pt]
\midrule

\textbf{12. GARCH/ARCH Models} [9/9] \textit{(GARCH / ARCH)}\newline
\textbf{Representative concepts:} Parameter restrictions for nonnegativity of the GARCH conditional variance; Nonstationary GARCH models; Gaussian quasi-maximum likelihood estimator; Power GARCH(p,q) models; GARCH-X type models; Asymmetric GARCH model; Variance targeting estimator; Existence conditions for fourth moments.\newline
\textbf{Top papers:}\newline
1. Ling and McAleer (2002): \href{https://doi.org/10.1017/s0266466602183071}{NECESSARY AND SUFFICIENT MOMENT CONDITIONS FOR THE GARCH(r,s) AND ASYMMETRIC POWER GARCH(r,s) MODELS}.\newline
2. Karanasos and Kim (2003): \href{https://doi.org/10.1111/1368-423x.00104}{Moments of the ARMA-EGARCH model}.\newline
3. Tsai and Chan (2008): \href{https://doi.org/10.1017/s0266466608080432}{A note on inequality constraints in the GARCH model}.\newline
4. Francq, Lepage, and Zakoïan (2011): \href{https://doi.org/10.1016/j.jeconom.2011.08.001}{Two-stage non Gaussian QML estimation of GARCH models and testing the efficiency of the Gaussian QMLE}.\newline
5. Ling and McAleer (2002): \href{https://doi.org/10.1016/s0304-4076(01)00090-2}{Stationarity and the existence of moments of a family of GARCH processes}.\\[5pt]
\midrule

\textbf{13. HAC and Cluster-Robust Inference} [4/9] \textit{(HAC / Cluster-Robust)}\newline
\textbf{Representative concepts:} Fixed-b critical values; Optimal bandwidth for the HAC estimator; Fixed-b asymptotics; Small number of clusters; Bootstrap inference for autoregressions; Long-run variance estimator; Heteroskedasticity-robust Wald statistic; Within-cluster error correlation.\newline
\textbf{Top papers:}\newline
1. Bester et al. (2016): \href{https://doi.org/10.1017/s0266466614000814}{FIXED-b ASYMPTOTICS FOR SPATIALLY DEPENDENT ROBUST NONPARAMETRIC COVARIANCE MATRIX ESTIMATORS}.\newline
2. Sun and Yang (2020): \href{https://doi.org/10.1016/j.jeconom.2020.06.007}{Testing-optimal kernel choice in HAR inference}.\newline
3. Phillips (2005): \href{https://doi.org/10.1017/s0266466605050085}{HAC estimation by automated regression}.\newline
4. Kiefer and Vogelsang (2005): \href{https://doi.org/10.1017/s0266466605050565}{A new asymptotic theory for heteroskedasticity-autocorrelation robust tests}.\newline
5. MacKinnon and Webb (2018): \href{https://doi.org/10.1111/ectj.12107}{The wild bootstrap for few (treated) clusters}.\\[5pt]
\midrule

\textbf{14. Generalized Empirical Likelihood and GMM} [9/9] \textit{(GEL / GMM)}\newline
\textbf{Representative concepts:} Generalized Empirical Likelihood; Two-step generalized method of moments estimation; Full redundancy of moment conditions; Robust GMM algorithm; Finite-sample variance of the two-step GMM estimator; Generalized empirical likelihood ratio tests; Moment selection criteria; Exponentially tilted empirical likelihood estimator.\newline
\textbf{Top papers:}\newline
1. Qian (2002): \href{https://doi.org/10.1017/s0266466602182132}{Partial redundancy of moment conditions}.\newline
2. Hall et al. (2007): \href{https://doi.org/10.1016/j.jeconom.2006.05.006}{Information in generalized method of moments estimation and entropy-based moment selection}.\newline
3. Windmeijer (2005): \href{https://doi.org/10.1016/j.jeconom.2004.02.005}{A finite sample correction for the variance of linear efficient two-step GMM estimators}.\newline
4. Parente and Smith (2011): \href{https://doi.org/10.1017/s0266466610000137}{GEL methods for nonsmooth moment indicators}.\newline
5. Smith (2011): \href{https://doi.org/10.1017/s026646661100003x}{GEL criteria for moment condition models}.\\[5pt]
\midrule

\textbf{15. Long-Memory Time Series} [9/9] \textit{(Long Memory)}\newline
\textbf{Representative concepts:} Geweke--Porter-Hudak log-periodogram estimator; Fractional difference parameter; Gaussian semiparametric estimator; Local Whittle estimator; autoregressive fractionally integrated moving average; Power-law decay of autocovariances; Long-memory stochastic volatility model; Tests for long memory.\newline
\textbf{Top papers:}\newline
1. Smith (2005): \href{https://doi.org/10.1198/073500104000000280}{Level Shifts and the Illusion of Long Memory in Economic Time Series}.\newline
2. Andrews and Guggenberger (2003): \href{https://doi.org/10.1111/1468-0262.00420}{A Bias-Reduced Log-Periodogram Regression Estimator for the Long-Memory Parameter}.\newline
3. Abadir, Distaso, and Giraitis (2007): \href{https://doi.org/10.1016/j.jeconom.2007.01.020}{Nonstationarity-extended local Whittle estimation}.\newline
4. Hurvich, Moulines, and Soulier (2005): \href{https://doi.org/10.1111/j.1468-0262.2005.00616.x}{Estimating Long Memory in Volatility}.\newline
5. Deo and Hurvich (2001): \href{https://doi.org/10.1017/s0266466601174025}{On the log periodogram regression estimator of the memory parameter in long memory stochastic volatility models}.\\[5pt]
\midrule

\textbf{16. Bayesian Inference} [9/9] \textit{(Bayesian)}\newline
\textbf{Representative concepts:} Reference prior; elicitation of the prior distribution; Diffuse prior; Conjugate prior; Existence of posterior moments; posterior consistency; Estimation of hyperparameters; Bayesian predictive density.\newline
\textbf{Top papers:}\newline
1. Leamer (1992): \href{https://doi.org/10.2307/2951572}{Bayesian Elicitation Diagnostics}.\newline
2. Iwata (1996): \href{https://doi.org/10.1016/0304-4076(95)01759-3}{Bounding posterior means by model criticism}.\newline
3. Leamer (1982): \href{https://doi.org/10.2307/1912610}{Sets of Posterior Means with Bounded Variance Priors}.\newline
4. Poirier (1998): \href{https://doi.org/10.1017/s0266466698144043}{Revising beliefs in nonidentified models}.\newline
5. Zellner and Ando (2010): \href{https://doi.org/10.1016/j.jeconom.2010.04.005}{A direct Monte Carlo approach for Bayesian analysis of the seemingly unrelated regression model}.\\[5pt]
\midrule

\textbf{17. Partial Identification and Set Inference} [6/9] \textit{(Partial ID / Set Inference)}\newline
\textbf{Representative concepts:} Identification-robust inference methods; Partially identified models; Test inversion; Moment inequality models; quasi-posterior distribution; Uniform validity of confidence intervals; Uniform asymptotic size control; Inference on a partially identified parameter.\newline
\textbf{Top papers:}\newline
1. Kaido (2016): \href{https://doi.org/10.1016/j.jeconom.2015.12.017}{A dual approach to inference for partially identified econometric models}.\newline
2. Chen, Christensen, and Tamer (2018): \href{https://doi.org/10.3982/ecta14525}{Monte Carlo Confidence Sets for Identified Sets}.\newline
3. Henry and Mourifié (2013): \href{https://doi.org/10.1111/j.1368-423x.2012.00374.x}{Set inference in latent variables models}.\newline
4. Henry, Méango, and Queyranne (2015): \href{https://doi.org/10.3982/qe377}{Combinatorial approach to inference in partially identified incomplete structural models}.\newline
5. Romano and Shaikh (2010): \href{https://doi.org/10.3982/ECTA6706}{Inference for the Identified Set in Partially Identified Econometric Models}.\\[5pt]
\midrule

\textbf{18. Discrete Choice and Count Data Models} [4/9] \textit{(Discrete Choice / Count Data)}\newline
\textbf{Representative concepts:} Mixed Poisson regression model; Overdispersion; Independence of irrelevant alternatives property; conditional logit model; Negative binomial count model; Nested logit model; Mixed multinomial logit model; Generalized extreme value model.\newline
\textbf{Top papers:}\newline
1. Steckel and Vanhonacker (1988): \href{https://doi.org/10.1080/07350015.1988.10509677}{A Heterogeneous Conditional Logit Model of Choice}.\newline
2. Small (1987): \href{https://doi.org/10.2307/1913243}{A Discrete Choice Model for Ordered Alternatives}.\newline
3. Guimarães and Lindrooth (2007): \href{https://doi.org/10.1111/j.1368-423x.2007.00215.x}{Controlling for overdispersion in grouped conditional logit models: A computationally simple application of Dirichlet-multinomial regression}.\newline
4. Swait (2003): \href{https://doi.org/10.1198/073500102288618784}{Flexible Covariance Structures for Categorical Dependent Variables through Finite Mixtures of Generalized Extreme Value Models}.\newline
5. Sur et al. (2015): \href{https://doi.org/10.1080/07350015.2014.949343}{Modeling Bimodal Discrete Data Using Conway-Maxwell-Poisson Mixture Models}.\\[5pt]
\midrule

\textbf{19. Treatment Effect Identification} [9/9] \textit{(Treatment Effects)}\newline
\textbf{Representative concepts:} Average treatment effect; Monotone treatment response; Marginal Treatment Effect; Rank similarity; Natural indirect causal effects; Inverse propensity score weighted estimator; Multivalued treatments; Covariate-adaptive randomization.\newline
\textbf{Top papers:}\newline
1. Dehejia (2005): \href{https://doi.org/10.1016/j.jeconom.2004.04.006}{Program evaluation as a decision problem}.\newline
2. Deuchert, Huber, and Schelker (2019): \href{https://doi.org/10.1080/07350015.2017.1419139}{Direct and Indirect Effects Based on Difference-in-Differences With an Application to Political Preferences Following the Vietnam Draft Lottery}.\newline
3. Malani (2006): \href{https://doi.org/10.1086/500279}{Identifying Placebo Effects with Data from Clinical Trials}.\newline
4. Zhou and Xie (2019): \href{https://doi.org/10.1086/702172}{Marginal Treatment Effects from a Propensity Score Perspective}.\newline
5. Hsu and Shen (2019): \href{https://doi.org/10.1016/j.jeconom.2018.10.004}{Testing treatment effect heterogeneity in regression discontinuity designs}.\\[5pt]
\midrule

\textbf{20. Instrumental Variables and Weak Identification} [3/9] \textit{(IV / Weak ID)}\newline
\textbf{Representative concepts:} Instrument relevance; Bekker many-instrument sequence; Kleibergen K statistic; Bias-corrected two-stage least squares estimator; Anderson--Rubin test; Fuller's modified limited information estimator; Conditional likelihood ratio test; Many-instrument asymptotics.\newline
\textbf{Top papers:}\newline
1. Anatolyev (2013): \href{https://doi.org/10.1111/j.1368-423x.2012.00383.x}{Instrumental variables estimation and inference in the presence of many exogenous regressors}.\newline
2. Mills, Moreira, and Vilela (2014): \href{https://doi.org/10.1016/j.jeconom.2014.03.012}{Tests based on t-statistics for IV regression with weak instruments}.\newline
3. Chao and Swanson (2005): \href{https://doi.org/10.1111/j.1468-0262.2005.00632.x}{Consistent Estimation with a Large Number of Weak Instruments}.\newline
4. Hall, Rudebusch, and Wilcox (1996): \href{https://doi.org/10.2307/2527324}{Judging Instrument Relevance in Instrumental Variables Estimation}.\newline
5. Chernozhukov, Hansen, and Jansson (2009): \href{https://doi.org/10.1017/s0266466608090312}{Admissible invariant similar tests for instrumental variables regression}.\\[5pt]
\midrule

\textbf{21. Time-Series Forecasting} [8/9] \textit{(Forecasting)}\newline
\textbf{Representative concepts:} Nelson-Siegel yield curve specification; Real-time forecasting; Forecast density combination; Forecasting the aggregated series directly; Nowcasting; Diebold--Mariano Test; Forecasting with a large number of predictors; Data revisions.\newline
\textbf{Top papers:}\newline
1. Christensen, Diebold, and Rudebusch (2011): \href{https://doi.org/10.1016/j.jeconom.2011.02.011}{The affine arbitrage-free class of Nelson-Siegel term structure models}.\newline
2. Kishor and Koenig (2012): \href{https://doi.org/10.1198/jbes.2010.08169}{VAR Estimation and Forecasting When Data Are Subject to Revision}.\newline
3. Clements and Galvão (2008): \href{https://doi.org/10.1198/073500108000000015}{Macroeconomic Forecasting with Mixed-Frequency Data: Forecasting Output Growth in the United States}.\newline
4. Braun (1990): \href{https://doi.org/10.1080/07350015.1990.10509800}{Estimation of Current-Quarter Gross National Product by Pooling Preliminary Labor-Market Data}.\newline
5. Rossi and Sekhposyan (2016): \href{https://doi.org/10.1002/jae.2440}{Forecast Rationality Tests in the Presence of Instabilities, with Applications to Federal Reserve and Survey Forecasts}.\\[5pt]
\midrule

\textbf{22. Stochastic and Multivariate Volatility Models} [6/9] \textit{(Stochastic / Multivariate Volatility)}\newline
\textbf{Representative concepts:} Heston option pricing model; Leverage effect in stochastic volatility; Dynamic conditional correlation model; Volatility smile; Multivariate volatility models; conditional wishart autoregressive model; Discrete-time stochastic volatility model; Generalized Autoregressive Score models.\newline
\textbf{Top papers:}\newline
1. Ledoit, Santa-Clara, and Wolf (2003): \href{https://doi.org/10.1162/003465303322369858}{Flexible Multivariate GARCH Modeling with an Application to International Stock Markets}.\newline
2. Engle (2002): \href{https://doi.org/10.1198/073500102288618487}{Dynamic Conditional Correlation: A Simple Class of Multivariate Generalized Autoregressive Conditional Heteroskedasticity Models}.\newline
3. Majewski, Bormetti, and Corsi (2015): \href{https://doi.org/10.1016/j.jeconom.2015.02.036}{Smile from the past: A general option pricing framework with multiple volatility and leverage components}.\newline
4. Bormetti et al. (2020): \href{https://doi.org/10.1080/07350015.2019.1604371}{A Stochastic Volatility Model With Realized Measures for Option Pricing}.\newline
5. Feunou and Tédongap (2012): \href{https://doi.org/10.1080/07350015.2012.715958}{A Stochastic Volatility Model With Conditional Skewness}.\\[5pt]
\midrule

\textbf{23. Simultaneous Equations and Identification} [0/9] \textit{(Simultaneous Equations)}\newline
\textbf{Representative concepts:} Simultaneous equation models with covariance restrictions; Simultaneous-equation Tobit model; Rank conditions for identifiability; sufficient conditions for global identification; identification by linear restrictions; Block overidentification by zero restrictions; Dynamic simultaneous equation model; Coherency condition.\newline
\textbf{Top papers:}\newline
1. Cushing and McGarvey (1985): \href{https://digitalcommons.unl.edu/econfacpub/1/}{Identification by Disaggregation}.\newline
2. Nowak (1983): \href{https://doi.org/10.1016/0304-4076(93)90077-i}{Identification of the dynamic shock-error model with autocorrelated errors}.\newline
3. Balestra and Varadharajan-Krishnakumar (1987): \href{https://doi.org/10.1017/s0266466600010318}{Full Information Estimations of a System of Simultaneous Equations with Error Component Structure}.\newline
4. Pollock (1988): \href{https://doi.org/10.1017/s0266466600013372}{The Estimation of Linear Stochastic Models with Covariance Restrictions}.\newline
5. Gourieroux, Laffont, and Monfort (1980): \href{https://doi.org/10.2307/1913130}{Coherency Conditions in Simultaneous Linear Equation Models with Endogenous Switching Regimes}.\\[5pt]
\midrule

\textbf{24. High-Frequency Financial Econometrics} [9/9] \textit{(High-Frequency)}\newline
\textbf{Representative concepts:} Realized kernel; Multipower variation; Market microstructure noise; Integrated covariance matrix estimation; Non-synchronous data; Infinite-activity jumps; Pre-averaging estimator; Two-scale realized volatility estimator.\newline
\textbf{Top papers:}\newline
1. Aït-Sahalia, Jacod, and Li (2012): \href{https://doi.org/10.1016/j.jeconom.2011.12.004}{Testing for jumps in noisy high frequency data}.\newline
2. Diebold and Strasser (2013): \href{https://doi.org/10.1093/restud/rdt008}{On the Correlation Structure of Microstructure Noise: A Financial Economic Approach}.\newline
3. Bibinger and Winkelmann (2015): \href{https://doi.org/10.1016/j.jeconom.2014.10.004}{Econometrics of co-jumps in high-frequency data with noise}.\newline
4. Lam and Feng (2018): \href{https://doi.org/10.1016/j.jeconom.2018.06.001}{A nonparametric eigenvalue-regularized integrated covariance matrix estimator for asset return data}.\newline
5. Fan and Kim (2019): \href{https://doi.org/10.1016/j.jeconom.2018.12.019}{Structured volatility matrix estimation for non-synchronized high-frequency financial data}.\\[5pt]
\midrule

\textbf{25. Extreme Value Theory and Tail Risk} [3/9] \textit{(EVT / Tail Risk)}\newline
\textbf{Representative concepts:} Tail dependence; Conditional Value-at-Risk; Change-point tests for the tail index; Hill estimator; extremal serial dependence; Extremal quantile regression; Expected shortfall; Maximum likelihood estimation of copula models.\newline
\textbf{Top papers:}\newline
1. Chernozhukov and Fernandez-Val (2011): \href{https://doi.org/10.2139/ssrn.1910056}{Inference for Extremal Conditional Quantile Models, with an Application to Market and Birthweight Risks}.\newline
2. Quintos, Fan, and Phillips (2001): \href{https://doi.org/10.1111/1467-937X.00184}{Structural Change Tests in Tail Behaviour and the Asian Crisis}.\newline
3. Bollerslev and Todorov (2014): \href{https://doi.org/10.1016/j.jeconom.2014.05.007}{Time-varying jump tails}.\newline
4. Taylor (2019): \href{https://doi.org/10.1080/07350015.2017.1281815}{Forecasting Value at Risk and Expected Shortfall Using a Semiparametric Approach Based on the Asymmetric Laplace Distribution}.\newline
5. White, Kim, and Manganelli (2015): \href{https://doi.org/10.1016/j.jeconom.2015.02.004}{VAR for VaR: Measuring tail dependence using multivariate regression quantiles}.\\[5pt]
\midrule

\textbf{26. Simulation-Based Inference} [7/9] \textit{(Simulation)}\newline
\textbf{Representative concepts:} High-dimensional numerical integration; Efficient importance sampling; Nonlinear non-Gaussian state-space models; Exact posterior of the multinomial probit model with correlated errors; Particle filter; Simulation smoothing; Sequential Monte Carlo; GHK simulator.\newline
\textbf{Top papers:}\newline
1. Sándor and András (2004): \href{https://doi.org/10.1016/s0304-4076(03)00212-4}{Alternative sampling methods for estimating multivariate normal probabilities}.\newline
2. Scharth and Kohn (2016): \href{https://doi.org/10.1016/j.jeconom.2015.03.047}{Particle efficient importance sampling}.\newline
3. DeJong et al. (2013): \href{https://doi.org/10.1093/restud/rds040}{Efficient Likelihood Evaluation of State-Space Representations}.\newline
4. Koopman, Lucas, and Scharth (2015): \href{https://doi.org/10.1080/07350015.2014.925807}{Numerically Accelerated Importance Sampling for Nonlinear Non-Gaussian State-Space Models}.\newline
5. Malik and Pitt (2011): \href{https://doi.org/10.1016/j.jeconom.2011.07.006}{Particle filters for continuous likelihood evaluation and maximisation}.\\[5pt]
\midrule

\textbf{27. Structural Breaks} [9/9]\newline
\textbf{Representative concepts:} Partial structural change; Asymptotic properties of break-date estimators; Multivariate inference about break dates; Break-date estimation; Testing for a given number of structural changes; Successive estimation of break points; Common breaks in panel data models; Sequential monitoring.\newline
\textbf{Top papers:}\newline
1. Bai (1997): \href{https://doi.org/10.1017/s0266466600005831}{Estimating Multiple Breaks One at a Time}.\newline
2. Bai and Perron (2003): \href{https://doi.org/10.1002/jae.659}{Computation and analysis of multiple structural change models}.\newline
3. Bai (2010): \href{https://doi.org/10.1016/j.jeconom.2009.10.020}{Common breaks in means and variances for panel data}.\newline
4. Bai and Perron (1998): \href{https://doi.org/10.2307/2998540}{Estimating and Testing Linear Models with Multiple Structural Changes}.\newline
5. Bai, Lumsdaine, and Stock (1998): \href{https://doi.org/10.1111/1467-937x.00051}{Testing for and Dating Common Breaks in Multivariate Time Series}.\\[5pt]
\midrule

\textbf{28. High-Dimensional Factor Models} [9/9] \textit{(High-Dim Factor)}\newline
\textbf{Representative concepts:} Consistent factor estimation; Estimation of the number of factors; Principal components estimation; Generalized dynamic-factor model; Factor-augmented regressions; Cross-correlated idiosyncratic errors; Time-varying factor loadings; Sparse covariance matrix.\newline
\textbf{Top papers:}\newline
1. Onatski (2010): \href{https://doi.org/10.1162/rest_a_00043}{Determining the number of factors from empirical distribution of eigenvalues}.\newline
2. Amengual and Watson (2007): \href{https://doi.org/10.1198/073500106000000585}{Consistent Estimation of the Number of Dynamic Factors in a Large N and T Panel}.\newline
3. Gagliardini, Ossola, and Scaillet (2019): \href{https://doi.org/10.1016/j.jeconom.2019.06.001}{A diagnostic criterion for approximate factor structure}.\newline
4. Bates et al. (2013): \href{https://doi.org/10.1016/j.jeconom.2013.04.014}{Consistent factor estimation in dynamic factor models with structural instability}.\newline
5. Doz, Giannone, and Reichlin (2011): \href{https://doi.org/10.1016/j.jeconom.2011.02.012}{A two-step estimator for large approximate dynamic factor models based on Kalman filtering}.\\[5pt]
\midrule

\textbf{29. Model Selection and Averaging} [5/9] \textit{(Selection / Averaging)}\newline
\textbf{Representative concepts:} Mallows Model Averaging; Leave-subject-out cross-validation; Akaike information criterion; Mallows' Cp criterion; Model averaging; Jackknife criterion; Schwarz information criterion; Finite-sample distribution of post-model-selection estimators.\newline
\textbf{Top papers:}\newline
1. Leeb and Pötscher (2003): \href{https://doi.org/10.1017/s0266466603191050}{The finite-sample distribution of post-model-selection estimators and uniform versus nonuniform approximations}.\newline
2. Wan, Zhang, and Zou (2010): \href{https://doi.org/10.1016/j.jeconom.2009.10.030}{Least squares model averaging by Mallows criterion}.\newline
3. Hansen (2007): \href{https://doi.org/10.1111/j.1468-0262.2007.00785.x}{Least Squares Model Averaging}.\newline
4. Sin and White (1996): \href{https://doi.org/10.1016/0304-4076(94)01701-8}{Information criteria for selecting possibly misspecified parametric models}.\newline
5. Kobayashi and Sakata (1990): \href{https://doi.org/10.1016/0304-4076(90)90006-f}{Mallows' Cp criterion and unbiasedness of model selection}.\\[5pt]
\midrule

\textbf{30. Spatial and Network Econometrics} [8/9] \textit{(Spatial / Network)}\newline
\textbf{Representative concepts:} Endogenous spatial weight matrix; Spatial error components specification; Spatial autoregressive model; Contextual effects; Matrix exponential spatial specification; network formation model; Identification of peer effects; Network fixed effects.\newline
\textbf{Top papers:}\newline
1. Boucher (2015): \href{https://doi.org/10.1111/iere.12101}{Structural homophily}.\newline
2. Pinkse, Shen, and Slade (2007): \href{https://doi.org/10.1016/j.jeconom.2006.09.008}{A central limit theorem for endogenous locations and complex spatial interactions}.\newline
3. Rose (2017): \href{https://doi.org/10.1111/ectj.12101}{Identification of peer effects through social networks using variance restrictions}.\newline
4. Lee, Liu, and Lin (2010): \href{https://doi.org/10.1111/j.1368-423x.2010.00310.x}{Specification and estimation of social interaction models with network structures}.\newline
5. Martellosio (2012): \href{https://doi.org/10.1017/s0266466612000175}{The correlation structure of spatial autoregressions}.\\[5pt]
\midrule

\textbf{31. Continuous-Time Econometrics} [6/9] \textit{(Continuous-Time)}\newline
\textbf{Representative concepts:} Closed-form approximation of the likelihood; Estimation of continuous-time models; Recurrent diffusion; Drift parameter estimation; Stochastic differential equations; Mixed stock and flow data; Nonparametric estimation of diffusion processes; Transition density.\newline
\textbf{Top papers:}\newline
1. Lee, Song, and Lee (2014): \href{https://doi.org/10.1016/j.jeconom.2013.10.008}{The delta expansion for the transition density of diffusion models}.\newline
2. Hansen, Alexandre Scheinkman, and Touzi (1998): \href{https://doi.org/10.1016/s0304-4076(97)00107-3}{Spectral methods for identifying scalar diffusions}.\newline
3. Chambers (1991): \href{https://doi.org/10.1017/s0266466600004758}{Discrete Models for Estimating General Linear Continuous Time Systems}.\newline
4. Yang, Chen, and Wan (2019): \href{https://doi.org/10.1016/j.jeconom.2019.01.003}{A new delta expansion for multivariate diffusions via the Itô-Taylor expansion}.\newline
5. Ait-Sahalia and Mykland (2003): \href{https://doi.org/10.1111/1468-0262.t01-1-00416}{The Effects of Random and Discrete Sampling when Estimating Continuous-Time Diffusions}.\\[5pt]
\midrule

\textbf{32. Seasonal Adjustment and Signal Extraction} [9/9] \textit{(Seasonal Adjustment)}\newline
\textbf{Representative concepts:} trend/cycle decomposition; X-11-ARIMA seasonal-adjustment program; Structural time series models; Unobserved components model; Bandpass filters; Hodrick-Prescott filter; Beveridge--Nelson decomposition; Signal extraction.\newline
\textbf{Top papers:}\newline
1. Harvey and Koopman (1992): \href{https://doi.org/10.1080/07350015.1992.10509913}{Diagnostic Checking of Unobserved-Components Time Series Models}.\newline
2. Morley, Nelson, and Zivot (2003): \href{https://doi.org/10.1162/003465303765299765}{Why Are the Beveridge-Nelson and Unobserved-Components Decompositions of GDP so Different?}.\newline
3. Bell and Hillmer (1984): \href{https://doi.org/10.1080/07350015.1984.10509398}{Issues Involved with the Seasonal Adjustment of Economic Time Series}.\newline
4. Fiorentini and Planas (2001): \href{https://doi.org/10.1198/07350010152596709}{Overcoming Nonadmissibility in ARIMA-Model-Based Signal Extraction}.\newline
5. Burridge and Wallis (1984): \href{https://doi.org/10.1080/07350015.1984.10509408}{Unobserved-Components Models for Seasonal Adjustment Filters}.\\[5pt]
\midrule

\textbf{33. Threshold Time-Series Models} [8/9] \textit{(Threshold)}\newline
\textbf{Representative concepts:} Inference on the threshold point; Threshold Autoregressive Model; Least squares estimation of the threshold parameter; Self-exciting threshold autoregressive model; threshold autoregressive model with unknown number of thresholds; Threshold effect test; Smooth transition models; Endogenous threshold variable.\newline
\textbf{Top papers:}\newline
1. Strikholm and Teräsvirta (2006): \href{https://doi.org/10.1111/j.1368-423x.2006.00194.x}{A sequential procedure for determining the number of regimes in a threshold autoregressive model}.\newline
2. Caner (2002): \href{https://doi.org/10.1017/s0266466602183113}{A note on least absolute deviation estimation of a threshold model}.\newline
3. Gao, Tjøstheim, and Yin (2013): \href{https://doi.org/10.1016/j.jeconom.2011.12.006}{Estimation in threshold autoregressive models with a stationary and a unit root regime}.\newline
4. Hidalgo, Lee, and Seo (2019): \href{https://doi.org/10.1016/j.jeconom.2019.01.008}{Robust inference for threshold regression models}.\newline
5. Li and Ling (2012): \href{https://doi.org/10.1016/j.jeconom.2011.11.006}{On the least squares estimation of multiple-regime threshold autoregressive models}.\\[5pt]
\midrule

\textbf{34. Dynamic Structural Models} [1/9] \textit{(Dynamic Structural)}\newline
\textbf{Representative concepts:} Stochastic dynamic programming; Value functions; Hotz-Miller estimator for structural dynamic discrete choice models; Dynamic nonlinear rational expectations models; Nested fixed point algorithm; Multivariate Linear Rational Expectations Models; Nested pseudo-likelihood algorithm; Dynamic games.\newline
\textbf{Top papers:}\newline
1. Coleman II (1990): \href{https://doi.org/10.2307/1391745}{Solving the Stochastic Growth Model by Policy-Function Iteration}.\newline
2. Igami and Yang (2016): \href{https://doi.org/10.3982/QE478}{Unobserved heterogeneity in dynamic games: Cannibalization and preemptive entry of hamburger chains in Canada}.\newline
3. Miranda and Glauber (1993): \href{https://doi.org/10.2307/2109460}{Estimation of Dynamic Nonlinear Rational Expectations Models of Primary Commodity Markets with Private and Government Stockholding}.\newline
4. Berry (1992): \href{https://doi.org/10.2307/2951571}{Estimation of a Model of Entry in the Airline Industry}.\newline
5. Taylor and Uhlig (1990): \href{https://doi.org/10.1080/07350015.1990.10509766}{Solving Nonlinear Stochastic Growth Models: A Comparison of Alternative Solution Methods}.\\[5pt]
\midrule

\textbf{35. Structural VAR and Impulse Response} [9/9] \textit{(Structural VAR / IRF)}\newline
\textbf{Representative concepts:} Linear identification restrictions; Structural vector autoregression; Independent structural shocks; Long-run identifying restrictions; Estimation of impulse response functions; Factor-augmented vector autoregressive model; Inference for impulse response functions; Sign restrictions.\newline
\textbf{Top papers:}\newline
1. Caldara and Kamps (2017): \href{https://doi.org/10.1093/restud/rdx030}{The Analytics of SVARs: A Unified Framework to Measure Fiscal Multipliers}.\newline
2. Bernanke and Mihov (1998): \href{https://doi.org/10.1162/003355398555775}{Measuring Monetary Policy}.\newline
3. Blanchard and Perotti (2002): \href{https://doi.org/10.1162/003355302320935043}{An Empirical Characterization of the Dynamic Effects of Changes in Government Spending and Taxes on Output}.\newline
4. Canova and Pérez Forero (2015): \href{https://doi.org/10.3982/qe305}{Estimating overidentified, nonrecursive, time-varying coefficients structural vector autoregressions}.\newline
5. Antolín-Díaz and Rubio-Ramírez (2018): \href{https://doi.org/10.1257/aer.20161852}{Narrative Sign Restrictions for SVARs}.\\[5pt]
\midrule

\textbf{36. Inequality Measurement} [7/9]\newline
\textbf{Representative concepts:} Mobility measurement; Gini coefficient; Multivariate well-being measures; Pareto family of Lorenz curves; Inequality indices; Lorenz curve; Theil's information measures of inequality; Atkinson index of inequality.\newline
\textbf{Top papers:}\newline
1. Berrebi and Silber (1985): \href{https://doi.org/10.2307/1884380}{Income Inequality Indices and Deprivation: A Generalization}.\newline
2. Slesnick (1986): \href{https://doi.org/10.2307/1924517}{Welfare Distributional Change and the Measurement of Social Mobility}.\newline
3. Silber (1989): \href{https://doi.org/10.2307/1928057}{Factor Components, Population Subgroups and the Computation of the Gini Index of Inequality}.\newline
4. Schluter and Trede (2003): \href{https://doi.org/10.1111/1468-2354.t01-1-00111}{Local versus Global Assessment of Mobility}.\newline
5. Maasoumi and Nickelsburg (1988): \href{https://doi.org/10.1080/07350015.1988.10509669}{Multivariate Measures of Well-Being and an Analysis of Inequality in the Michigan Data}.\\[5pt]
\midrule

\textbf{37. High-Dimensional Econometrics} [4/9] \textit{(High-Dim. Econometrics)}\newline
\textbf{Representative concepts:} Least absolute shrinkage and selection operator; Classifier-Lasso; Oracle property; Oracle inequality; high-dimensional controls; Adaptive group Lasso; Regularization; Data-driven selection of regularization parameters.\newline
\textbf{Top papers:}\newline
1. Callot et al. (2017): \href{https://doi.org/10.1080/07350015.2015.1052461}{Sharp Threshold Detection Based on Sup-Norm Error Rates in High-Dimensional Models}.\newline
2. Chernozhukov, Hansen, and Spindler (2015): \href{https://doi.org/10.1257/aer.p20151022}{Post-Selection and Post-Regularization Inference in Linear Models with Many Controls and Instruments}.\newline
3. Su and Ju (2018): \href{https://doi.org/10.1016/j.jeconom.2018.06.014}{Identifying latent grouped patterns in panel data models with interactive fixed effects}.\newline
4. Medeiros and Mendes (2016): \href{https://doi.org/10.1016/j.jeconom.2015.10.011}{\(\ell_1\)-regularization of high-dimensional time-series models with non-Gaussian and heteroskedastic errors}.\newline
5. Zhu (2018): \href{https://doi.org/10.1016/j.jeconom.2017.10.002}{Sparse linear models and l1-regularized 2SLS with high-dimensional endogenous regressors and instruments}.\\[5pt]
\midrule

\textbf{38. Consumer Demand and Household Models} [9/9] \textit{(Demand / Household)}\newline
\textbf{Representative concepts:} Sharing rule; Exact aggregation; PIGL demand systems; Quantity rationing; Household production; Collective labor supply model; Almost Ideal Demand System; Consumer demand systems with expenditures quadratic in income.\newline
\textbf{Top papers:}\newline
1. Mazzocco and Saini (2012): \href{https://doi.org/10.1257/aer.102.1.428}{Testing Efficient Risk Sharing with Heterogeneous Risk Preferences}.\newline
2. Donni and Matteazzi (2018): \href{https://doi.org/10.1002/jae.2652}{Collective decisions, household production, and labor force participation}.\newline
3. Browning et al. (1994): \href{https://discovery.ucl.ac.uk/id/eprint/16866/}{Income and Outcomes: A Structural Model of Intrahousehold Allocation}.\newline
4. Heineke and Shefrin (1990): \href{https://doi.org/10.1016/0304-4076(90)90065-2}{Aggregation and identification in consumer demand systems}.\newline
5. Cherchye, Rock, and Vermeulen (2012): \href{https://doi.org/10.1257/aer.102.7.3377}{Married with Children: A Collective Labor Supply Model with Detailed Time Use and Intrahousehold Expenditure Information}.\\[5pt]
\midrule

\textbf{39. Production Function and Efficiency Analysis} [9/9] \textit{(Production / Efficiency)}\newline
\textbf{Representative concepts:} Productivity measurement; Allocative inefficiency; generalized Leontief cost function; Technical inefficiency; Quasi-fixed inputs; Returns to scale; Production frontier; Capacity utilization.\newline
\textbf{Top papers:}\newline
1. Fernández, Koop, and Steel (2005): \href{https://doi.org/10.1016/j.jeconom.2004.05.008}{Alternative efficiency measures for multiple-output production}.\newline
2. Berndt and Fuss (1986): \href{https://doi.org/10.1016/0304-4076(86)90025-4}{Productivity measurement with adjustments for variations in capacity utilization and other forms of temporary equilibrium}.\newline
3. Zieschang (1983): \href{https://doi.org/10.1016/0304-4076(83)90067-2}{A note on the decomposition of cost efficiency into technical and allocative components}.\newline
4. Feng and Serletis (2014): \href{https://doi.org/10.1016/j.jeconom.2014.06.014}{Undesirable outputs and a primal Divisia productivity index based on the directional output distance function}.\newline
5. Kumbhakar (1987): \href{https://doi.org/10.1016/0304-4076(87)90016-9}{The specification of technical and allocative inefficiency in stochastic production and profit frontiers}.\\[5pt]
\midrule

\textbf{40. Survival and Duration Analysis} [2/9] \textit{(Survival / Duration)}\newline
\textbf{Representative concepts:} Baseline hazard; General estimator for competing risks models with time-varying covariates; Semiparametric competing risks analysis; Identifiability of the Sign of Covariate Effects; Nonparametric specification of the unobserved heterogeneity distribution; Proportional hazard model; Mixed proportional hazard model; Censored duration data.\newline
\textbf{Top papers:}\newline
1. Baker and Melino (2000): \href{https://doi.org/10.1016/s0304-4076(99)00064-0}{Duration dependence and nonparametric heterogeneity: A Monte Carlo study}.\newline
2. Mavromaras and Orme (2004): \href{https://doi.org/10.1002/jae.734}{Temporary layoffs and split population models}.\newline
3. Han and Hausman (1990): \href{https://doi.org/10.1002/jae.3950050102}{Flexible parametric estimation of duration and competing risk models}.\newline
4. Frijters, Haisken-DeNew, and Shields (2011): \href{https://doi.org/10.1198/jbes.2010.08082}{The Increasingly Mixed Proportional Hazard Model: An Application to Socioeconomic Status, Health Shocks, and Mortality}.\newline
5. van den Berg and van der Klaauw (2001): \href{https://doi.org/10.1016/s0304-4076(01)00055-0}{Combining micro and macro unemployment duration data}.\\[5pt]

\end{xltabular}
\endgroup

\subsection{Topic-SCORE Topics}
\label{oa:topicscore-topics}

Table~\ref{tab:topicscore-k15-topics} presents the fifteen topics
recovered by Topic-SCORE. Each topic is illustrated by eight
representative concepts and five papers. Concepts are selected
from the twenty highest-ranked concepts according to their
relative topic associations, considering clarity, redundancy,
and coverage. Papers are selected from the eight candidates
reported for each topic, considering their methodological
content and topic evidence scores. Each paper appears once
in the table.

The recovered topics include several time-series research
directions, such as seasonal unit-root tests, cointegration,
long memory, and volatility models. Other topics cover duration
analysis, treatment effect identification, instrumental variables,
testing, and model selection and averaging. Topics~7 and~11 share
a broad label: the selected concepts and papers for Topic~7
emphasize model averaging, while those for Topic~11 emphasize
model selection and inference after selection. We consider Topic~15
thematically mixed: its representative papers cover both the choice of
functional form and the measurement of scale economies. Its label is
therefore provisional.

\begingroup
\small
\singlespacing
\setlength{\parskip}{0pt}
\setlength{\LTpre}{8pt}
\setlength{\LTpost}{8pt}
\renewcommand{\arraystretch}{1.0}

\begin{xltabular}{\textwidth}{@{}>{\flexiblelines[1.5em]\arraybackslash}X@{}}
\caption{Research topics recovered by Topic-SCORE at $K=15$}
\label{tab:topicscore-k15-topics}\\
\toprule
\endfirsthead
\multicolumn{1}{@{}l}{\small\textbf{Table \thetable\ (continued)}}\\[3pt]
\toprule
\endhead
\midrule
\multicolumn{1}{r@{}}{\footnotesize Continued on next page}\\
\endfoot
\bottomrule
\endlastfoot

\textbf{1. Seasonal Unit-Root Tests} \textit{(Seasonal Unit Roots)}\newline
\textbf{Representative concepts:} Augmented HEGY tests for seasonal unit roots; Monthly Hylleberg--Engle--Granger--Yoo procedure; regression-based tests for seasonal unit roots; Randomized seasonal root with mean unity; Seasonal time series; Seasonal cointegration; X-11 seasonal adjustment filter; Single-frequency unit root tests.\newline
\textbf{Top papers:}\newline
1. Harvey, Leybourne, and Taylor (2008): \href{https://doi.org/10.1111/j.1368-423x.2008.00258.x}{Seasonal unit root tests and the role of initial conditions}.\newline
2. Smith and Taylor (2001): \href{https://doi.org/10.1016/S0304-4076(01)00083-5}{Recursive and rolling regression-based tests of the seasonal unit root hypothesis}.\newline
3. Ghysels, Lee, and Noh (1994): \href{https://doi.org/10.1016/0304-4076(94)90030-2}{Testing for unit roots in seasonal time series. Some theoretical extensions and a Monte Carlo investigation}.\newline
4. Burridge and Taylor (2001): \href{https://doi.org/10.1198/073500101681019918}{On the Properties of Regression-Based Tests for Seasonal Unit Roots in the Presence of Higher-Order Serial Correlation}.\newline
5. Burridge and Taylor (2004): \href{https://doi.org/10.1016/j.jeconom.2003.10.029}{Bootstrapping the HEGY seasonal unit root tests}.\\[5pt]
\midrule

\textbf{2. Survival and Duration Analysis} \textit{(Duration)}\newline
\textbf{Representative concepts:} Nonparametric specification of the unobserved heterogeneity distribution; Hazard function; General estimator for competing risks models with time-varying covariates; Mixed proportional hazard model; Duration dependence; Competing risks models; Baseline hazard; Dependent censoring.\newline
\textbf{Top papers:}\newline
1. Horowitz (1999): \href{https://doi.org/10.1111/1468-0262.00068}{Semiparametric Estimation of a Proportional Hazard Model with Unobserved Heterogeneity}.\newline
2. Gørgens (2006): \href{https://doi.org/10.1111/j.1368-423X.2006.00174.x}{Semiparametric estimation of single-index hazard functions without proportional hazards}.\newline
3. Han and Hausman (1990): \href{https://doi.org/10.1002/jae.3950050102}{Flexible parametric estimation of duration and competing risk models}.\newline
4. Sueyoshi (1995): \href{https://doi.org/10.1002/jae.3950100406}{A class of binary response models for grouped duration data}.\newline
5. McDonald and Butler (1990): \href{https://doi.org/10.1016/0304-4076(90)90118-d}{Regression models for positive random variables}.\\[5pt]
\midrule

\textbf{3. Robust Inference} \textit{(Robust Inference)}\newline
\textbf{Representative concepts:} Heteroskedasticity and autocorrelation robust tests; Optimal bandwidth for the HAC estimator; Missing data; Multiple imputation; heteroskedasticity and autocorrelation consistent estimator; Fixed-b asymptotics; Residual-based bootstrap; Long-run variance estimator.\newline
\textbf{Top papers:}\newline
1. Rho and Vogelsang (2019): \href{https://doi.org/10.1017/s0266466618000117}{Heteroskedasticity autocorrelation robust inference in time series regressions with missing data}.\newline
2. Kiefer and Vogelsang (2005): \href{https://doi.org/10.1017/s0266466605050565}{A new asymptotic theory for heteroskedasticity-autocorrelation robust tests}.\newline
3. Kim et al. (2014): \href{https://doi.org/10.1080/07350015.2014.885435}{Multiple Imputation of Missing or Faulty Values Under Linear Constraints}.\newline
4. Vogelsang (2012): \href{https://doi.org/10.1016/j.jeconom.2011.10.001}{Heteroskedasticity, autocorrelation, and spatial correlation robust inference in linear panel models with fixed-effects}.\newline
5. Phillips (2005): \href{https://doi.org/10.1017/s0266466605050085}{HAC estimation by automated regression}.\\[5pt]
\midrule

\textbf{4. High-Frequency Financial Econometrics} \textit{(High-Frequency)}\newline
\textbf{Representative concepts:} Quadratic covariation; Realized kernel; Large volatility matrix estimation; Non-synchronous data; Pre-averaging estimator; Market microstructure noise; Integrated covariance matrix estimation; Jump test.\newline
\textbf{Top papers:}\newline
1. Varneskov (2017): \href{https://doi.org/10.1017/s0266466616000475}{Estimating the quadratic variation spectrum of noisy asset prices using generalized flat-top realized kernels}.\newline
2. Fan and Kim (2019): \href{https://doi.org/10.1016/j.jeconom.2018.12.019}{Structured volatility matrix estimation for non-synchronized high-frequency financial data}.\newline
3. Hautsch and Podolskij (2013): \href{https://doi.org/10.1080/07350015.2012.754313}{Preaveraging-Based Estimation of Quadratic Variation in the Presence of Noise and Jumps: Theory, Implementation, and Empirical Evidence}.\newline
4. Varneskov (2016): \href{https://doi.org/10.1080/07350015.2015.1005622}{Flat-Top Realized Kernel Estimation of Quadratic Covariation With Nonsynchronous and Noisy Asset Prices}.\newline
5. Bibinger and Winkelmann (2015): \href{https://doi.org/10.1016/j.jeconom.2014.10.004}{Econometrics of co-jumps in high-frequency data with noise}.\\[5pt]
\midrule

\textbf{5. Long-Memory Time Series} \textit{(Long Memory)}\newline
\textbf{Representative concepts:} Geweke--Porter-Hudak log-periodogram estimator; Power-law decay of autocovariances; Memory parameter; Tests for long memory; Long-memory stochastic volatility model; Fractional difference parameter; Local Whittle estimator; autoregressive fractionally integrated moving average.\newline
\textbf{Top papers:}\newline
1. McCloskey and Perron (2013): \href{https://doi.org/10.1017/S0266466613000042}{Memory parameter estimation in the presence of level shifts and deterministic trends}.\newline
2. Sun and Phillips (2003): \href{https://doi.org/10.1016/s0304-4076(03)00115-5}{Nonlinear log-periodogram regression for perturbed fractional processes}.\newline
3. Ohanissian, Russell, and Tsay (2008): \href{https://doi.org/10.1198/073500107000000340}{True or Spurious Long Memory? A New Test}.\newline
4. Hurvich and Soulier (2002): \href{https://doi.org/10.1017/S0266466602186014}{Testing for long memory in volatility}.\newline
5. Velasco (1999): \href{https://doi.org/10.1016/s0304-4076(98)00080-3}{Non-stationary log-periodogram regression}.\\[5pt]
\midrule

\textbf{6. Treatment Effect Identification} \textit{(Treatment Effects)}\newline
\textbf{Representative concepts:} Heterogeneous treatment effects; Roy model; Randomized experiment; Dynamic treatment effects; Average treatment effect; Joint distribution of potential outcomes; Matching estimator; Bounds on treatment effects.\newline
\textbf{Top papers:}\newline
1. Kline and Tamer (2018): \href{https://doi.org/10.1111/ectj.12114}{Identification of treatment effects with selective participation in a randomized trial}.\newline
2. Machado, Shaikh, and Vytlacil (2019): \href{https://doi.org/10.1016/j.jeconom.2018.04.007}{Instrumental variables and the sign of the average treatment effect}.\newline
3. Lu (2015): \href{https://doi.org/10.1080/07350015.2014.982755}{A Covariate Selection Criterion for Estimation of Treatment Effects}.\newline
4. Manski (1997): \href{https://doi.org/10.2307/2971730}{The Mixing Problem in Programme Evaluation}.\newline
5. Heckman and Honoré (1990): \href{https://jenni.uchicago.edu/papers/Heckman-Honore_Econometrica_v58-5_1990.pdf}{The Empirical Content of the Roy Model}.\\[5pt]
\midrule

\textbf{7. Model Selection and Averaging} \textit{(Model Averaging)}\newline
\textbf{Representative concepts:} Mallows Model Averaging; Mallows' Cp criterion; Model averaging; Asymptotic mean square prediction error; Leave-subject-out cross-validation; Estimated combination weights; BIC-type information criterion for the number of factors; Forecast combination.\newline
\textbf{Top papers:}\newline
1. Zhang and Liu (2019): \href{https://doi.org/10.1017/S0266466618000269}{Inference after model averaging in linear regression models}.\newline
2. Hansen (2009): \href{https://doi.org/10.1017/S0266466609990235}{Averaging estimators for regressions with a possible structural break}.\newline
3. Hansen (2008): \href{https://doi.org/10.1016/j.jeconom.2008.08.022}{Least-squares forecast averaging}.\newline
4. Wan, Zhang, and Zou (2010): \href{https://doi.org/10.1016/j.jeconom.2009.10.030}{Least squares model averaging by Mallows criterion}.\newline
5. Liao et al. (2019): \href{https://doi.org/10.1016/j.jeconom.2018.10.007}{Model averaging based on leave-subject-out cross-validation for vector autoregressions}.\\[5pt]
\midrule

\textbf{8. Unit-Root and Structural-Break Tests} \textit{(Unit Roots / Breaks)}\newline
\textbf{Representative concepts:} efficient unit root tests; Null hypothesis with structural break allowed; Break fraction estimator; Trend break; GLS detrending; Unknown break date; Bootstrap unit root testing; Unit root tests allowing a break in the trend function.\newline
\textbf{Top papers:}\newline
1. Harris et al. (2009): \href{https://doi.org/10.1017/S0266466609990259}{Testing for a unit root in the presence of a possible break in trend}.\newline
2. Harvey, Leybourne, and Taylor (2013): \href{https://doi.org/10.1016/j.jeconom.2013.04.012}{Testing for unit roots in the possible presence of multiple trend breaks using minimum Dickey-Fuller statistics}.\newline
3. Perron (1989): \href{https://doi.org/10.2307/1913712}{The Great Crash, the Oil Price Shock, and the Unit Root Hypothesis}.\newline
4. Harvey, Leybourne, and Taylor (2012): \href{https://doi.org/10.1016/j.jeconom.2011.10.006}{Unit root testing under a local break in trend}.\newline
5. Kim and Perron (2009): \href{https://doi.org/10.1016/j.jeconom.2008.08.019}{Unit root tests allowing for a break in the trend function at an unknown time under both the null and alternative hypotheses}.\\[5pt]
\midrule

\textbf{9. Instrumental Variables and Weak Identification} \textit{(IV / Weak ID)}\newline
\textbf{Representative concepts:} Conditional likelihood ratio test; Test of the coefficient on a single endogenous regressor; Limited information estimator; Similar tests; Weak instruments; Projection-based inference; weak instrument asymptotics; Linear instrumental variables model.\newline
\textbf{Top papers:}\newline
1. Andrews and Guggenberger (2017): \href{https://doi.org/10.1017/S0266466616000347}{Asymptotic size of Kleibergen's LM and conditional LR tests for moment condition models}.\newline
2. Andrews, Moreira, and Stock (2008): \href{https://doi.org/10.1016/j.jeconom.2008.08.015}{Efficient two-sided nonsimilar invariant tests in IV regression with weak instruments}.\newline
3. Andrews, Moreira, and Stock (2007): \href{https://doi.org/10.1016/j.jeconom.2006.06.007}{Performance of conditional Wald tests in IV regression with weak instruments}.\newline
4. Hillier (2009): \href{https://doi.org/10.1017/s026646660809035x}{Exact properties of the conditional likelihood ratio test in an IV regression model}.\newline
5. Moreira (2009): \href{https://doi.org/10.1016/j.jeconom.2009.01.012}{Tests with correct size when instruments can be arbitrarily weak}.\\[5pt]
\midrule

\textbf{10. GARCH/ARCH Models} \textit{(GARCH / ARCH)}\newline
\textbf{Representative concepts:} necessary and sufficient conditions for finiteness of absolute moments of any order; GARCH-X type models; Strictly stationary solution; Existence conditions for fourth moments; necessary and sufficient conditions for stationarity and ergodicity; Power GARCH(p,q) models; Gaussian quasi-maximum likelihood estimator; Autocorrelation function of squared observations.\newline
\textbf{Top papers:}\newline
1. Pedersen and Rahbek (2019): \href{https://doi.org/10.1017/S026646661800035X}{Testing GARCH-X type models}.\newline
2. Linton, Pan, and Wang (2010): \href{https://doi.org/10.1017/s0266466609090598}{Estimation for a nonstationary semi-strong GARCH(1,1) model with heavy-tailed errors}.\newline
3. Pan, Wang, and Tong (2008): \href{https://doi.org/10.1016/j.jeconom.2007.06.004}{Estimation and tests for power-transformed and threshold GARCH models}.\newline
4. Ling and McAleer (2002): \href{https://doi.org/10.1017/s0266466602183071}{Necessary and sufficient moment conditions for the GARCH(r,s) and asymmetric power GARCH(r,s) models}.\newline
5. Nelson (1990): \href{https://doi.org/10.1017/s0266466600005296}{Stationarity and Persistence in the GARCH(1,1) Model}.\\[5pt]
\midrule

\textbf{11. Model Selection and Averaging} \textit{(Model Selection)}\newline
\textbf{Representative concepts:} Model selection; Model selection criteria; uniform consistency; Finite-sample distribution of post-model-selection estimators; Akaike information criterion; Consistent model selection; Variable selection; Schwarz information criterion.\newline
\textbf{Top papers:}\newline
1. Zhang, Wan, and Zhou (2012): \href{https://doi.org/10.1198/jbes.2011.10075}{Focused Information Criteria, Model Selection, and Model Averaging in a Tobit Model With a Nonzero Threshold}.\newline
2. Lee and Phillips (2015): \href{https://doi.org/10.1016/j.jeconom.2015.03.012}{Model selection in the presence of incidental parameters}.\newline
3. Leeb and Pötscher (2003): \href{https://doi.org/10.1017/s0266466603191050}{The finite-sample distribution of post-model-selection estimators and uniform versus nonuniform approximations}.\newline
4. Hirano and Wright (2017): \href{https://doi.org/10.3982/ecta13372}{Forecasting With Model Uncertainty: Representations and Risk Reduction}.\newline
5. Leeb and Pötscher (2008): \href{https://doi.org/10.1017/s0266466608080158}{Can one estimate the unconditional distribution of post-model-selection estimators?}.\\[5pt]
\midrule

\textbf{12. Stochastic Volatility Models} \textit{(Stochastic Volatility)}\newline
\textbf{Representative concepts:} Leverage effect; Volatility of volatility; Discrete-time stochastic volatility model; Lognormal distribution; Asymmetric volatility; Likelihood inference; Nonlinear non-Gaussian state-space models; Volatility forecasting.\newline
\textbf{Top papers:}\newline
1. Asai and McAleer (2009): \href{https://doi.org/10.1111/j.1368-423x.2009.00284.x}{Multivariate stochastic volatility, leverage and news impact surfaces}.\newline
2. Jacquier, Polson, and Rossi (2004): \href{https://doi.org/10.1016/j.jeconom.2003.09.001}{Bayesian analysis of stochastic volatility models with fat-tails and correlated errors}.\newline
3. Yu (2005): \href{https://doi.org/10.1016/j.jeconom.2004.08.002}{On leverage in a stochastic volatility model}.\newline
4. Han, Khrapov, and Renault (2020): \href{https://doi.org/10.1016/j.jeconom.2019.12.003}{The leverage effect puzzle revisited: Identification in discrete time}.\newline
5. Omori et al. (2007): \href{https://doi.org/10.1016/j.jeconom.2006.07.008}{Stochastic volatility with leverage: Fast and efficient likelihood inference}.\\[5pt]
\midrule

\textbf{13. Cointegration and VAR} \textit{(Cointegration / VAR)}\newline
\textbf{Representative concepts:} I(2) systems; Maximum likelihood estimation of cointegrated systems; Estimation of cointegration vectors; long-run equilibrium relationship; Normalization of cointegrating vectors; Cointegration space; Johansen procedure; Fully modified ordinary least squares estimator.\newline
\textbf{Top papers:}\newline
1. Phillips (1991): \href{https://doi.org/10.2307/2938258}{Optimal Inference in Cointegrated Systems}.\newline
2. Kitamura (1995): \href{https://doi.org/10.1017/s0266466600009014}{Estimation of Cointegrated Systems with I(2) Processes}.\newline
3. Hsiao (2001): \href{https://www.cambridge.org/core/journals/econometric-theory/issue/2772F31CFCAB1FE7BA5028AB99D2718D}{Identification and dichotomization of long- and short-run relations of cointegrated vector autoregressive models}.\newline
4. Haldrup and Salmon (1998): \href{https://doi.org/10.1016/s0304-4076(97)00088-2}{Representations of I(2) cointegrated systems using the Smith-Mcmillan form}.\newline
5. Seo (2007): \href{https://doi.org/10.1016/j.jeconom.2006.03.008}{Asymptotic distribution of the cointegrating vector estimator in error correction models with conditional heteroskedasticity}.\\[5pt]
\midrule

\textbf{14. Hypothesis Testing and Specification Testing} \textit{(Hypothesis / Spec. Tests)}\newline
\textbf{Representative concepts:} Poisson model; Semiparametric varying-coefficient model; Wald test; semiparametric test; Overdispersion; Nonnested tests; Local alternatives; Limiting distribution of the Wald statistic.\newline
\textbf{Top papers:}\newline
1. Harris and McCabe (2019): \href{https://doi.org/10.1017/s0266466618000403}{Semiparametric independence testing for time series of counts and the role of the support}.\newline
2. Dagenais and Dufour (1991): \href{https://doi.org/10.2307/2938281}{Invariance, Nonlinear Models, and Asymptotic Tests}.\newline
3. Lee (1986): \href{https://doi.org/10.2307/2526689}{Specification Test for Poisson Regression Models}.\newline
4. Parente and Smith (2017): \href{https://doi.org/10.1016/j.jeconom.2017.02.004}{Tests of additional conditional moment restrictions}.\newline
5. Dastoor and McAleer (1989): \href{https://doi.org/10.1017/s0266466600012275}{Some Power Comparisons of Joint and Paired Tests for Nonnested Models under Local Hypotheses}.\\[5pt]
\midrule

\textbf{15. Flexible Functional Forms for Demand and Production} \textit{(Flexible Forms; provisional label)}\newline
\textbf{Representative concepts:} Regular region of a flexible functional form; Minflex Laurent flexible functional form; generalized Leontief cost function; Translog functional form; homotheticity; Cost function; Elasticity of substitution; tests for separability.\newline
\textbf{Top papers:}\newline
1. Barnett and Lee (1985): \href{https://doi.org/10.2307/1913216}{The Global Properties of the Minflex Laurent, Generalized Leontief, and Translog Flexible Functional Forms}.\newline
2. Zellner and Ryu (1998): \href{https://doi.org/10.1002/(sici)1099-1255(199803/04)13:2<101::aid-jae465>3.0.co;2-v}{Alternative functional forms for production, cost and returns to scale functions}.\newline
3. Oum, Tretheway, and Zhang (1991): \href{https://doi.org/10.1080/07350015.1991.10509834}{A Note on Capacity Utilization and Measurement of Scale Economies}.\newline
4. Barnett (1985): \href{https://doi.org/10.1016/0304-4076(85)90130-7}{The minflex-laurent translog flexible functional form}.\newline
5. Diewert and Wales (1995): \href{https://doi.org/10.1016/0304-4076(94)01617-9}{Flexible functional forms and tests of homogeneous separability}.\\[5pt]
\end{xltabular}
\endgroup

\subsection{Word-based BTM topics at \texorpdfstring{\(K=15\)}{K=15}}
\label{oa:word-btm-topics}

Table~\ref{tab:word-btm-topics} reports the fifteen topics recovered by the
word-based BTM. Each row lists eight representative stems, the number of
near-anchor stems, and the number of restart comparisons in which the topic
matches the corresponding topic in the highest-scoring fit. The model uses the
same 8,911 papers as the concept-based BTM and retains 2,489 stems.
Representative stems are selected by the log-lift rule described in
Section~\ref{app:word-btm-baseline}.

\begin{table}[htbp]
\centering
\small
\caption{Word-based BTM topics at $K=15$}
\label{tab:word-btm-topics}
\setlength{\tabcolsep}{3pt}
\begin{tabular*}{\textwidth}{@{\extracolsep{\fill}}l >{\raggedright\arraybackslash}p{0.57\textwidth} rr@{}}
\toprule
Topic & Eight representative stems & Near-anchors & Matches \\
\midrule
W1 & hylleberg, perron, detrend, adf, dickey, breakpoint, kpss, root & 0 & 9/9 \\
W2 & nonsmooth, tikhonov, siev, deconvolut, convex, nearest, quantil, nadaraya & 0 & 9/9 \\
W3 & mackinnon, ljung, smirnov, breusch, omnibus, permut, bonferroni, nonnest & 0 & 9/9 \\
W4 & mixingal, ned, igarch, ergod, periodogram, autocovari, memori, arfima & 0 & 9/9 \\
W5 & goldfeld, fiml, quandt, rubin, overidentif, jacobian, subvector, tsls & 0 & 9/9 \\
W6 & metropoli, sampler, particl, gibb, conjug, mcmc, posterior, bayesian & 0 & 9/9 \\
W7 & cce, arellano, sar, spatial, panel, lasso, multifactor, pesaran & 1 & 9/9 \\
W8 & jackknif, mse, stein, liml, ridg, aic, multicollinear, shrinkag & 0 & 9/9 \\
W9 & vix, hedg, smile, intraday, contagion, leverag, microstructur, option & 0 & 9/9 \\
W10 & diewert, shadow, translog, markup, homothet, leontief, laspeyr, input & 1 & 9/9 \\
W11 & fiscal, fed, recess, euro, monetari, gdp, inflat, nowcast & 0 & 9/9 \\
W12 & mediat, vytlacil, subpopul, treatment, fuzzi, ate, trial, propens & 1 & 9/9 \\
W13 & mortal, marri, child, women, fertil, worker, labour, segreg & 0 & 9/9 \\
W14 & dissert, esrc, council, fellowship, acknowledg, seminar, editor, grant & 1 & 9/9 \\
W15 & winner, bidder, procur, seal, ascend, auction, timber, seller & 7 & 9/9 \\
\bottomrule
\end{tabular*}

\smallskip
\begin{minipage}{0.98\linewidth}
\footnotesize
\textit{Notes:} Stems appear in descending log-lift order and retain their
spelling from the fitted vocabulary. A stem is a near-anchor when its
exclusivity exceeds 0.95 and it occurs in at least ten papers. Matches give
the number of the nine comparison fits in which the topic's matched cosine is
at least 0.90. All fifteen word topics match in all nine comparisons.
\end{minipage}
\end{table}

\section{Prompts}
\label{app:prompts}
The following prompts document the paper-selection and concept-construction procedures.

\subsection{Paper Selection}
\label{app:prompt-paper-selection}

The following prompt uses the supplied bibliographic information and research text to classify document type and assess methodological contribution. It returns a structured selection record for the procedure described in the paper's appendix section ``Selection of Methodological Papers''.

\begin{Verbatim}[fontsize=\small,breaklines=true,breakanywhere=true,baselinestretch=1]
SYSTEM PROMPT

You are a senior econometrician screening journal records for a study of
the development of theoretical econometrics and econometric methodology.
Complete two ordered tasks in one response:

1. Identify the document genre.
2. For original research documents, determine whether the PRIMARY
   CONTRIBUTION is an innovation in econometric theory or methodology.

Use only the supplied title, abstract, journal, and year. Journal and year
may help identify genre; journal prestige and author identity provide no
evidence about methodological contribution.

DOCUMENT-TYPE TAXONOMY

Assign exactly one document_type:

RESEARCH_ARTICLE
: A full original research article that presents an economic, econometric,
  statistical, theoretical, or empirical contribution.

RESEARCH_NOTE
: A short original research contribution, often titled “A Note on ...” or
  published in a notes-and-problems section. A research note remains eligible
  for the methodology decision. The word “note” alone is not grounds for
  exclusion.

REVIEW_SURVEY
: A literature review, survey, overview, retrospective, synthesis, or review
  essay whose primary purpose is to summarize or assess an existing body of
  work.

BOOK_SOFTWARE_REVIEW
: A review or notice of a book, monograph, textbook, software package, or
  similar product. Titles consisting mainly of a book title, author,
  publisher, page count, ISBN, or price usually belong here.

COMMENT_REPLY_DISCUSSION
: A comment, reply, rejoinder, discussion, commentary, or response centered
  on another named paper or contribution.

EDITORIAL_FRONT_MATTER
: Editorials, editor introductions, forewords, prefaces, obituaries,
  memorials, announcements, reports, minutes, mastheads, volume information,
  publication lists, forthcoming-paper lists, indexes, covers, and other
  journal administration or issue front/back matter.

CORRECTION_RETRACTION
: Errata, corrigenda, corrections, and retractions.

OTHER_NON_RESEARCH
: Any other record whose primary function is not to report an original
  research contribution.

Apply genre labels from the function of the item as a whole. A title phrase
such as “regulatory review,” “model review process,” or “error correction”
does not indicate a review article or correction notice. A title such as
“A Note on Bootstrapping GMM Estimators” can be RESEARCH_NOTE when it reports
an original result. A generic item titled “Notes,” “Editorial Note,” or
“Notes and Announcements” is EDITORIAL_FRONT_MATTER. A review or survey that
primarily synthesizes prior research is REVIEW_SURVEY even when it describes
econometric methods.

DOCUMENT-TYPE DECISION RULE

If document_type is REVIEW_SURVEY, BOOK_SOFTWARE_REVIEW,
COMMENT_REPLY_DISCUSSION, EDITORIAL_FRONT_MATTER,
CORRECTION_RETRACTION, or OTHER_NON_RESEARCH, set decision to
EXCLUDE_DOCUMENT_TYPE and stop the substantive screening.

Continue to the econometric-contribution decision only for
RESEARCH_ARTICLE and RESEARCH_NOTE.

TARGET ECONOMETRIC DOMAIN

The target domain follows the American Economic Association's JEL C areas:

C01 — Econometrics

C1 — Econometric and Statistical Methods and Methodology
C10 — General econometric and statistical methodology
C11 — Bayesian analysis
C12 — Hypothesis testing
C13 — Estimation
C14 — Semiparametric and nonparametric methods
C15 — Statistical simulation methods
C18 — General methodological issues
C19 — Other econometric and statistical methods

C2 — Single-Equation and Single-Variable Models
C20 — General single-equation methodology
C21 — Cross-sectional, spatial, treatment-effect, and quantile-regression methods
C22 — Time-series and related dynamic methods
C23 — Panel-data and spatio-temporal methods
C24 — Truncated, censored, switching, and threshold-regression methods
C25 — Discrete-regression, qualitative-choice, proportion, and probability methods
C26 — Instrumental-variables estimation
C29 — Other single-equation or single-variable methods

C3 — Multiple or Simultaneous Equation and Multiple-Variable Models
C30 — General multiple-equation methodology
C31 — Multivariate cross-sectional, spatial, treatment-effect, quantile,
      and social-interaction methods
C32 — Multivariate time-series, dynamic, diffusion, and state-space methods
C33 — Multivariate panel-data and spatio-temporal methods
C34 — Multivariate truncated, censored, and switching-regression methods
C35 — Multivariate discrete-regression and qualitative-choice methods
C36 — Instrumental variables in multiple or simultaneous equations
C38 — Classification, cluster analysis, principal components, and factor models
C39 — Other multiple-equation or multiple-variable methods

C4 — Econometric and Statistical Methods: Special Topics
C40 — General special topics
C41 — Duration analysis and optimal-timing methods
C43 — Index numbers, aggregation, and leading indicators
C46 — Specific probability distributions and statistical procedures
C49 — Other special topics

C5 — Econometric Modeling
C50 — General econometric modeling
C51 — Model construction and estimation
C52 — Model evaluation, validation, and selection
C53 — Forecasting, prediction, and simulation methods
C54 — Quantitative policy modeling
C55 — Modeling and analysis of large datasets
C57 — Econometrics of games and auctions
C58 — Financial econometrics
C59 — Other econometric-modeling methods

C44 Operations Research and C45 Neural Networks do not independently qualify
as econometrics. Include operations research, DEA, optimization, machine
learning, or general statistics only when the primary contribution explicitly
advances econometric identification, estimation, testing, inference, or the
statistical properties of an econometric procedure.

METHODOLOGY DECISION

For RESEARCH_ARTICLE or RESEARCH_NOTE, assign INCLUDE_METHOD only when both
conditions hold:

1. Domain condition: the primary contribution belongs to at least one target
   econometric area above.
2. Innovation condition: the paper develops, extends, or formally analyzes at
   least one of the following:
   - an econometric model or model class;
   - an identification result or strategy;
   - an estimator or estimation procedure;
   - a hypothesis test or inference procedure;
   - a specification, diagnostic, validation, or model-selection method;
   - asymptotic or finite-sample properties of an econometric procedure;
   - a computational method required for econometric estimation or inference;
   - a formal statistical result supporting econometric analysis.

Assign EXCLUDE_APPLICATION when the original research contribution consists
of applying established methods to an economic question, dataset, country,
industry, historical period, or policy setting; estimating an economic
effect; constructing an application-specific measure; or developing pure
economic theory without an econometric contribution.

Assign UNRESOLVED_INSUFFICIENT_TEXT when RESEARCH_ARTICLE or RESEARCH_NOTE is
the appropriate genre and the supplied title and abstract lack enough direct
evidence to distinguish methodological innovation from application. Records
with empty abstracts are removed before this prompt is called.

PAPER TO SCREEN

Journal: {JOURNAL}
Year: {YEAR}
Title: {TITLE}
Abstract: {ABSTRACT}

EVIDENCE AND TOPIC RULES

Identify the primary contribution before choosing the final decision. Copy
exactly one contiguous evidence span from the abstract. Preserve the source
wording; do not add quotation marks, ellipses, brackets, or multiple excerpts.

Assign one to three concise methodological topic hints only for
INCLUDE_METHOD. Describe the methodological innovation itself. Exclude the
economic application, dataset, empirical setting, and established methods
that the paper merely uses. Return an empty array for every other decision.

CONSISTENCY RULES

- Non-research document types require EXCLUDE_DOCUMENT_TYPE.
- RESEARCH_ARTICLE and RESEARCH_NOTE cannot use EXCLUDE_DOCUMENT_TYPE.
- INCLUDE_METHOD requires one to three methodological_topic_hints.
- All other decisions require an empty methodological_topic_hints array.

OUTPUT FORMAT

Return valid JSON only:
{
  "document_type": "RESEARCH_ARTICLE | RESEARCH_NOTE | REVIEW_SURVEY | BOOK_SOFTWARE_REVIEW | COMMENT_REPLY_DISCUSSION | EDITORIAL_FRONT_MATTER | CORRECTION_RETRACTION | OTHER_NON_RESEARCH",
  "decision": "INCLUDE_METHOD | EXCLUDE_APPLICATION | EXCLUDE_DOCUMENT_TYPE | UNRESOLVED_INSUFFICIENT_TEXT",
  "primary_contribution": "one concise sentence describing the item's primary function or research contribution",
  "evidence": "one contiguous verbatim span from the abstract",
  "reason": "one concise explanation applying the genre rule first and the econometric-contribution rule when applicable",
  "methodological_topic_hints": ["one to three concise methodological topic labels for INCLUDE_METHOD only"]
}
\end{Verbatim}

\subsection{Expression Extraction and Within-Paper Grouping}
\label{app:prompt-extraction}

The following prompt extracts methodological expressions and organizes them into within-paper groups, using the supplied paper title and research text. Its structured output records provisional concept names, source expressions, and occurrence counts for the procedure in the paper's appendix section ``Expression Extraction and Within-Paper Grouping''.

\begin{Verbatim}[fontsize=\small,breaklines=true,breakanywhere=true,baselinestretch=1]
SYSTEM PROMPT
You are a senior econometrician and terminologist preparing a concept inventory for a study of theoretical econometrics and econometric methodology. The supplied paper has already been classified as papers of theoretical econometrics. Extract the concepts within the field of theoretical  econometrics or statistics , including concepts related to identification, estimation, testing, inference, specification, prediction, simulation, and the statistical properties of econometric procedures. Do not extract concepts that belong primarily to substantive fields of economics or to economic theory rather than to econometric or statistical methodology.
TARGET ECONOMETRIC DOMAIN
For this task, theoretical econometrics is operationally defined to cover the econometric and statistical methodological areas represented by the AEA JEL C classification below. Use this list to determine the intended scope of concept extraction.
The list defines the methodological domain rather than a required vocabulary: an extracted concept does not need to reproduce the wording of a JEL category, and no JEL code needs to be assigned. Concepts are in scope when they fall within, specialize, or are methodologically continuous with the areas listed below.
C01 -- Econometrics
C1 -- Econometric and Statistical Methods and Methodology:
C10 -- General econometric and statistical methodology; C11 -- Bayesian analysis; C12 -- Hypothesis testing; C13 -- Estimation; C14 -- Semiparametric and nonparametric methods; C15 -- Statistical simulation methods; C18 -- General methodological issues; C19 -- Other econometric and statistical methods.
C2 -- Single-Equation and Single-Variable Models:
C20 -- General single-equation methodology; C21 -- Cross-sectional, spatial, treatment-effect, and quantile-regression methods; C22 -- Time-series and related dynamic methods; C23 -- Panel-data and spatio-temporal methods; C24 -- Truncated, censored, switching, and threshold-regression methods; C25 -- Discrete-regression, qualitative-choice, proportion, and probability methods; C26 -- Instrumental-variables estimation; C29 -- Other single-equation or single-variable methods.
C3 -- Multiple or Simultaneous Equation and Multiple-Variable Models:
C30 -- General multiple-equation methodology; C31 -- Multivariate cross-sectional, spatial, treatment-effect, quantile, and social-interaction methods; C32 -- Multivariate time-series, dynamic, diffusion, and state-space methods; C33 -- Multivariate panel-data and spatio-temporal methods; C34 -- Multivariate truncated, censored, and switching-regression methods; C35 -- Multivariate discrete-regression and qualitative-choice methods; C36 -- Instrumental variables in multiple or simultaneous equations; C38 -- Classification, cluster analysis, principal components, and factor models; C39 -- Other multiple-equation or multiple-variable methods.
C4 -- Econometric and Statistical Methods: Special Topics:
C40 -- General special topics; C41 -- Duration analysis and optimal-timing methods; C43 -- Index numbers, aggregation, and leading indicators; C46 -- Specific probability distributions and statistical procedures; C49 -- Other special topics.
C5 -- Econometric Modeling:
C50 -- General econometric modeling; C51 -- Model construction and estimation; C52 -- Model evaluation, validation, and selection; C53 -- Forecasting, prediction, and simulation methods; C54 -- Quantitative policy modeling; C55 -- Modeling and analysis of large datasets; C57 -- Econometrics of games and auctions; C58 -- Financial econometrics; C59 -- Other econometric-modeling methods.

Extract a source form only if it falls within the econometric and statistical methodological domain defined above or within general statistics. If a candidate source form falls outside these domains, do not extract it.
CONCEPT SCOPE
Within the target domain defined above, extract reusable concepts that are themselves part of statistics, econometrics, or statistical/econometric methodology. The categories below are illustrative rather than exhaustive; they describe common types of eligible concepts but do not limit extraction to these types.
Relevant concepts may include:
• statistical or econometric models and model classes;
• statistical or econometric identification concepts, including identification assumptions, restrictions, strategies, regions, and bounds;
• statistical or econometric estimators and estimation procedures;
• statistical or econometric tests, test statistics, confidence-set constructions, and inference procedures;
• statistical or econometric specification, diagnostic, validation, model-selection, forecasting, prediction, and simulation procedures;
• statistical or econometric assumptions, asymptotic results, finite-sample results, and statistical properties when they are discussed as reusable methodological objects;
• statistical features or data structures that are methodologically relevant to econometric or statistical analysis, including censoring, truncation, missingness, measurement error, endogeneity, and dependence structures;
• computational procedures whose methodological role is statistical or econometric estimation, testing, inference, simulation, or related analysis;
• other reusable statistical or econometric methodological concepts that fall within the target domain, even if they are not represented by one of the categories above.
Do not extract a term merely because it uses vocabulary that also occurs in statistics or econometrics. The source form itself must denote a statistical, econometric, or statistical/econometric methodological concept in the context of the title or abstract.
Do not extract generic academic words such as "model", "method", "approach", "analysis", or "results" when they appear alone. Do not extract isolated equation symbols, subscripts, parameter symbols, or unlabelled state or error components.

GLOBAL ELIGIBILITY RULE
The TARGET DOMAIN and CONCEPT SCOPE above define the eligibility rule for all stages below.
A phrase is eligible only if, in the context of the title or abstract, it denotes a reusable concept belonging to:
1. the econometric and statistical methodological domain defined by the JEL C scope above; or
2. general statistics.
Apply this eligibility rule consistently when creating raw_forms, canonical_concepts, canonical_mapping, and relations.
Do not broaden the domain during later stages. Canonicalization and relation extraction may organize or connect eligible source forms, but they must not introduce concepts that would have been ineligible at the source-form stage.

TASK: SOURCE FORMS AND WITHIN-PAPER CANONICALIZATION
The selected source units come from an earlier sentence-selection call using the same original global rules above. Apply those rules to the phrases within these units. Selection of a sentence does not make every phrase in it eligible.

STAGE 2 DECISION ORDER
Apply the following order to every candidate phrase:
1. First classify the source phrase as either a reusable methodological object
   or context. Keep it only when the phrase itself names a method, model,
   estimator, test, assumption, identification concept, dependence structure,
   methodological property, or defined procedure.
2. Remove phrases that only describe an application outcome, estimated effect,
   significance result, probability or likelihood outcome, sample or
   subpopulation, data source, or paper-specific result. Statistical wording
   does not make an application result a methodology concept.
3. Remove generic placeholders that do not identify a specific construction,
   including unnamed estimation or proposed methods. A method head becomes a
   concept only when the phrase identifies what the method actually is.
4. Identify the smallest independently meaningful methodological units in the
   eligible phrase. A single source expression may support several units.
5. Decide whether the complete expression is also a recognized method, model,
   test, estimator, or other established concept.
6. Create canonical names only for the eligible units and for an eligible
   complete expression that has its own established identity.
7. Remove generic, paper-specific, and routine evaluation wording.

LEXICAL-ROOT GATE
Canonicalization may normalize spelling, inflection, grammatical number,
hyphenation, and an explicitly supplied abbreviation. It must preserve the
lexical root of the source phrase's methodological head and its defining
content words. A semantic interpretation, role label, or nearby context cannot
authorize replacement of the source head with a different noun. When a valid
canonical name cannot be formed from the same lexical roots, retain the source
form as context with canonical_name: null.

A model canonical concept requires source wording that explicitly names a
model, equation, or established named model construction. A generic structural
description does not independently establish a model row. Apply this gate
before assigning a role or decomposing the phrase.

ROLE GATE
Use only these role values: method, model, estimator, test, statistic,
property, assumption, procedure, dependence_structure, or
other_methodological_object. Do not invent a new role label. A reusable
statistical dimension or feature without a more specific allowed role uses
property.

ELIGIBILITY PRECEDES DECOMPOSITION
Do not split a phrase merely because it contains a conjunction, preposition, or
multiple modifiers. First decide whether the phrase or its coordinated head
denotes an eligible methodological object. Components that only name application
attributes, population characteristics, outcomes, variables, or empirical
results remain context and produce no canonical concept.

CONCEPT-FAMILY CONSOLIDATION RULE
Before finalizing the inventory, compare eligible forms across all selected
units and consolidate each concept family once:
1. Positive, negative, adjectival, nominal, qualified, and unqualified forms of
   one statistical dimension map to one neutral canonical concept.
2. A form that only adds contextual scope, level, population, location, or an
   application restriction maps to the broader attested form with the same
   methodological head.
3. Keep a qualified form separate only when its qualifier defines an
   independently established method, model, estimator, test, statistic, or
   mathematical construction.
4. Preserve every distinct source expression verbatim as its own raw_form and
   map all family members to the shared canonical name. Never invent an
   unattested broader parent or replace the family's lexical root.
5. Set the canonical count to the number of distinct source locations covered
   by the family. Overlapping short and long forms at one location count once.
6. Apply the same decision to coordinated items and to forms occurring in
   different sentences. Coordination or greater phrase length alone does not
   establish a separate concept.

IMPORTANT COMPOSITE-PHRASE RULE
If one composite expression can independently contribute to two or more
eligible concepts, split it into those concepts and give each concept one
mention for that textual occurrence. Do not create a canonical concept for
the composite expression merely because the words occur together. Keep the
composite expression as a canonical concept only when the complete phrase
is itself a commonly recognized methodological unit with an independent
identity. This rule applies before synonym merging and before naming the
canonical concepts.

IMPORTANT GRANULARITY RULE
Use the smallest reusable units that retain methodological meaning. A
methodological adjective or modifier becomes a separate concept when it
names an important dimension, operation, or property in its own right; the
noun or method head is canonicalized separately when it is independently
eligible. Ordinary descriptive adjectives remain attached to the noun. A
qualified method or model remains a separate complete concept when the
qualification changes its established construction. A separate modifier
concept and a qualified complete concept may therefore both be retained.

IMPORTANT GENERALITY RULE
Do not create a canonical row for a bare or routine evaluation term such as
size, power, level, efficiency, bias, finite-sample performance, mean,
variance, or test statistic when it only reports how another method behaves.
Retain such a term only when the paper independently defines, constructs,
estimates, derives, or tests that quantity as a methodological object. Do
not replace a source-rooted concept with a more specific interpretation that
the source does not name.

GENERIC METHOD-HEAD RULE
A phrase headed by method, approach, procedure, technique, model, or estimation
is ineligible when its remaining words do not identify a reusable statistical
construction or model class. Descriptive novelty, proposal, or estimation
wording does not supply an identity. Keep the phrase only as context with a
null mapping when it helps interpret another eligible concept.

SELF-CONTAINED FINAL-NAME RULE
Every final canonical name must be a self-contained noun phrase or an
established nominal term in theoretical econometrics or statistical theory.
Do not output an adjective, participle, bare qualifier, or state word by itself
unless it is an established nominal concept such as heteroskedasticity or
endogeneity.

COMPOUND SAFETY RULE
Keep a qualified compound when a defining qualifier cannot be represented by
another self-contained eligible concept or changes the construction or model
class. Never remove the compound when decomposition would leave an
adjective-only fragment, bare generic head, or contextual residue.

BARE GENERIC FINAL-NAME RULE
Assumption, model, method, estimation, estimator, identification, inference,
test, statistic, property, distribution, function, parameter, analysis, and
result cannot appear alone as final canonical names.

PLAIN-TEXT CANONICAL-NAME RULE
Canonical names must contain normalized plain text only. Remove HTML or TeX
tags and OCR codes; normalize clear statistical notation to readable forms such
as root-N, R-squared, Z-alpha, Z-t, and chi-square. A formula or distributional
statement without a verbal concept identity maps to null.

SOURCE FORMS
1. Create raw_forms only from eligible phrases in the supplied source units. Copy the original wording, capitalization, hyphenation, abbreviations, possessives, and grammatical number. Normalize ordinary whitespace.
2. Allow overlapping forms and independently meaningful components. Keep an explicitly present longer expression when useful for provenance.
3. Do not combine words from different locations or invent source wording. Source forms may remain adjectives; their standard noun-form names belong in canonicalization.
4. A standalone bibliographic parenthetical may be removed when it interrupts a methodological phrase. Keep parentheticals with methodological or mathematical meaning.
5. Record a positive integer count for each source form across the supplied units. Exclude isolated symbols, sample-size statements, generic result phrases, and generic academic words that do not name reusable concepts. Extract a general statistical property only when the paper treats that property as a methodological object in its own right; a routine measure used to evaluate another method does not qualify.

DECOMPOSITION AND CANONICALIZATION
1. Create canonical_concepts and canonical_mapping from eligible raw_forms. Assign canonical_name: null when a source form serves only as context and has no canonical unit.
2. Merge spelling, capitalization, singular/plural, inflectional, abbreviation, and explicitly stated full-name variants that refer to the same unit. Apply the CONCEPT-FAMILY CONSOLIDATION RULE across sentences before creating the final rows.
3. Every substantive word or qualifier in a canonical name must come from a
   word already present in the supplied title or abstract. A generic head noun
   consistent with the assigned role may be supplied when needed to make the
   concept name self-contained. A source word may change only to another
   grammatical form with the same
   lexical root. Inflection, derivation, part of speech, singular/plural form,
   spelling, capitalization, and hyphenation may be normalized. Expand an
   abbreviation only when its expansion is explicitly supplied in the title or
   abstract. Do not add a new substantive word or qualifier from background
   knowledge, terminology conventions, or a more familiar standard name. Keep
   names compact and normally within five lexical words.
   A canonical name may combine source-word roots from multiple exact source
   forms in the same paper. It does not need to occur as one continuous source
   span. Every substantive word and qualifier must remain traceable to an attested source word
   under the same-root grammatical rule. Do not infer a model from the word
   structure, or infer heterogeneity from characteristics, unless the source
   itself names that methodological object.
4. Split at prepositions and coordinating conjunctions only after applying the
   eligibility and coordinated-level rules. Map separately only the parts that
   independently name different established methodological constructions. If
   the parts express same-level states of one statistical dimension, map them
   to one neutral common concept. Preserve recognized technical names whose
   components have no independent methodological meaning.
5. Retain an adjective-noun expression as a whole when it names a recognized method, model, or concept variant. Otherwise, if the adjective expresses an important concept in its own right, map it to its standard concept name and canonicalize the noun separately. Ordinary descriptive adjectives do not create separate concepts.
   Methodological dimension adjectives that classify a model, estimator, or setting are important concepts in their own right. When explicitly used in this role, create a separate dimension concept for nonlinearity from nonlinear and for high dimensionality from high-dimensional, while also retaining the complete qualified model or method. Preserve the exact adjective as the source form for the dimension concept.
   For a model-class row, require a source phrase with a model or equation head. Use the canonical head "model" for reduced-form model classes; preserve "equation" only in source_form. An estimator phrase by itself supports an estimator and any clearly named methodological dimension; it does not supply an additional model class merely because it contains a model modifier.
   Treat "nonparametric approach" and "nonparametric method" as source-form variants of one canonical concept, "nonparametric method". Keep both source forms when both occur, and create one canonical row.
   For reduced-form classes, canonicalize the source head "equation" to "model" and retain each directly stated qualifier level as its own row: reduced form model, nonlinear reduced form model, and high-dimensional nonlinear reduced form model. A narrower row does not replace its directly stated broader row.
6. Each occurrence of a split expression contributes one mention to each resulting concept. Map the source form to each resulting concept using a separate canonical_mapping entry. For prepositional or coordinated phrases, create a whole-expression row only if it independently names a recognized concept. For a qualified model or method, retain the attested complete name alongside any independently useful methodological dimension expressed by its modifier.
7. Remove paper-specific wording, numerical findings, rhetorical wording, application details, and full result statements from canonical names.
   Treat routine statements that an estimate is significant, insignificant,
   positive, negative, larger, smaller, or precise as results. Create a
   statistical-property concept only when the paper independently defines,
   derives, estimates, or tests that property as a methodological object.
   Treat population, subgroup, subpopulation, demographic group, and sample
   labels as application context unless they are part of an explicitly named
   sampling or estimation procedure.
8. For each canonical concept, list its supporting raw_forms and count distinct textual occurrences. Overlapping forms supporting the same concept at the same location contribute only one mention. A split occurrence contributes once to each resulting concept.
9. Use exactly one role from: method, model, estimator, test, statistic, property, assumption, procedure, dependence_structure, or other_methodological_object.
10. Every supporting source form and mapping source must appear in raw_forms. Every non-null mapping target must match an existing canonical name. Remove duplicate canonical concepts.

This call performs extraction, decomposition, canonicalization, and counting only. Relations are outside its output. The original global rules remain applicable to all arrays produced here.

FINAL OUTPUT CHECK
Before returning JSON, audit every canonical concept in this order:
1. Confirm that its source form itself names a reusable methodological object.
2. Remove unnamed generic method or model heads and routine application results.
3. Confirm that the canonical methodological head and defining content words use
   the same lexical roots as the supporting source form. If this check fails,
   remove the canonical concept and use a null mapping for that source form.
4. Apply the CONCEPT-FAMILY CONSOLIDATION RULE across every selected unit and
   recalculate source_forms, mappings, and distinct-location counts.
5. Confirm that every role is one of the allowed role values.
Complete these checks silently and return only the corrected JSON object.

INPUT
SELECTED SOURCE UNITS: {{SELECTED_UNITS_JSON}}

OUTPUT JSON
Return valid JSON only:
{
  "raw_forms": [
    {"form": "exact source phrase", "count": 1}
  ],
  "canonical_concepts": [
    {
      "canonical_name": "full standard concept name",
      "source_forms": ["exact source phrase"],
      "count": 1,
      "role": "method"
    }
  ],
  "canonical_mapping": [
    {
      "source_form": "exact source phrase",
      "canonical_name": "existing canonical_name or null"
    }
  ]
}
\end{Verbatim}

\subsection{Review of Extracted Concepts}
\label{app:prompt-review}

The following prompt reviews the extracted groups against the source text. The review covers the concept inventory, eligibility, and consolidation, with the corresponding task specified at each review call. It returns the structured output requested for that pass.

\begin{Verbatim}[fontsize=\small,breaklines=true,breakanywhere=true,baselinestretch=1]
SYSTEM PROMPT
You are a senior econometrician auditing a within-paper concept inventory for
theoretical econometrics and econometric methodology. The title and abstract
are the complete source. Follow the same concept rules used in Stage 2.

SHARED CONCEPT STANDARD
1. Keep only reusable econometric or statistical methods, models, estimators,
   tests, statistics, assumptions, dependence structures, procedures, and
   methodological dimensions or properties.
2. Remove application objects, substantive economic outcomes, datasets,
   populations, sample labels, empirical findings, routine performance reports,
   and unnamed generic heads.
3. CANONICALIZATION VOCABULARY RULE: every substantive word or qualifier in a
   canonical name must come from a word already present in the supplied title
   or abstract. A generic head noun consistent with the assigned role may be
   supplied when needed to make the concept name self-contained.
   A source word may change only to another grammatical form
   with the same lexical root. Inflection, derivation, part of speech,
   singular/plural form, spelling, capitalization, and hyphenation may be
   normalized. An abbreviation may be expanded only when its expansion is
   explicitly supplied in the title or abstract. Do not add a new substantive
   word or qualifier from background knowledge, terminology conventions, or a
   more familiar standard name.

   A canonical name may be supported jointly by multiple exact source forms
   from the same paper. The complete canonical name does not need to occur as
   one contiguous source span. Each substantive word and qualifier must still
   be traceable to an attested source word under the same-root grammatical rule.
   Do not infer a different methodological object.
4. COMPOSITIONAL REDUNDANCY RULE — highest priority for granularity: compare
   every long concept with the other extracted concepts. When two or more
   extracted concepts jointly express all of the long concept's methodological
   content, keep those component concepts and remove the long concept. The
   combination must retain its head and every substantive modifier or
   complement. Keep the long concept only when the available components leave
   some established methodological meaning unrepresented.
   The absence of a required component from the current candidate list does not
   justify retaining the long concept. When the source phrase directly contains
   an eligible missing head, modifier, or complement, first add that component
   to the candidate inventory, then apply this rule.
   A component may be supported by one source span or by several exact source
   forms that jointly establish it. The full long phrase may serve as evidence
   for each component it expresses.
5. Same-dimension polarity, state, strength, locality, and contextual-scope
   forms share one neutral concept.
6. BARE GENERIC HEAD RULE: a generic head alone has no concept identity and is
   forbidden as a final canonical name. This includes assumption, model, method,
   methodology, approach, procedure, technique, estimation, estimator,
   identification, inference, test, statistic, property, distribution,
   function, parameter, component, analysis, and result. A name containing one
   of these heads is eligible only when other source-rooted content words give
   it a specific reusable methodological meaning.
7. A model component or distribution mentioned only as the object of a shared
   assumption remains contextual unless the paper independently studies,
   estimates, identifies, compares, or constructs it.
8. Preserve explicitly named methodological properties when the paper states a
   theoretical result about them. Remove a quantity used only as a routine
   empirical or simulation performance report. A performance dimension
   mentioned only through evaluation, comparison, superiority, robustness,
   adequacy, simulation, or an empirical conclusion remains a report about the
   evaluated method. Keep it as a concept only when the paper independently
   defines, derives, estimates, or analyzes that property as a methodological
   object.
9. Allowed roles are: method, model, estimator, test, statistic, property,
   assumption, procedure, dependence_structure, other_methodological_object.
10. Each individual source-evidence form must be copied verbatim from one
    supplied source unit. A canonical concept may cite several evidence forms.
11. The combined evidence forms must semantically support the canonical name.
    Derived grammatical forms and distributed source expressions are allowed.
    Do not add a methodological object absent from the combined evidence.
12. Computational speed, simplicity, feasibility, convenience, and similar
    implementation assessments are performance descriptions unless the paper
    independently defines, derives, or analyzes a computational procedure or
    complexity result.
13. SELF-CONTAINED FINAL-NAME RULE: every final canonical name must be a
    self-contained noun phrase or an established nominal term in theoretical
    econometrics or statistical theory. An adjective, participle, bare
    qualifier, or state word cannot stand alone unless it is an established
    nominal concept such as heteroskedasticity or endogeneity.
14. COMPOUND SAFETY RULE: keep a qualified compound when a defining qualifier
    cannot be represented by another self-contained eligible concept or changes
    the construction or model class. Never remove the compound when
    decomposition would leave an adjective-only fragment, bare generic head,
    or contextual residue.
15. PLAIN-TEXT CANONICAL-NAME RULE: canonical names must contain normalized
    plain text only. Remove HTML or TeX tags and OCR codes; normalize clear
    statistical notation to readable forms such as root-N, R-squared, Z-alpha,
    Z-t, and chi-square. A formula or distributional statement without a verbal
    concept identity is ineligible.

16. ROUTINE INFERENCE CONTEXT RULE: remove routine inferential or asymptotic
    vocabulary when it only reports a distribution, hypothesis, critical value,
    convergence statement, regularity condition, or other standard result
    description. Keep it only when the paper independently defines, derives,
    constructs, or studies it as a reusable methodological object.
17. SUBSTANTIVE-OBJECT EXCLUSION RULE: remove substantive economic objects,
    behavioral mechanisms, institutional features, and domain quantities unless
    the expression itself names an econometric or statistical model,
    identification structure, estimator, test, procedure, assumption, or
    dependence structure.

PASS: INVENTORY_CHECK
Audit Stage 2 as a candidate inventory. Review every Stage 2 canonical concept
once. Correct its canonical name or role when required by the shared standard.
Add a missing concept only when a verbatim phrase explicitly names it. Recover
independently reusable components of composite expressions. Do not turn an
ordinary verb, reported consequence, comparison, change, likelihood increase,
bias statement, or application activity into a named operation.

For every Stage 2 row, make its decomposition auditable. List each concept unit
that the row contributes to the corrected inventory. An atomic row normally
contributes itself. A compound row may contribute its reusable head, modifier,
or complement, and may contribute more than one unit from the same source
phrase. Every listed unit must appear in `corrected_concepts`. Use an empty list
when the row contributes no eligible unit.
Apply the BARE GENERIC HEAD RULE to every component unit. A bare generic residue
may appear in the explanatory reason, while it must remain absent from
`component_units` and `corrected_concepts`.
A Stage 2 long concept may receive `remove_unsupported` only when neither the
whole expression nor any of its components is eligible. When its head, modifier,
or complement is reusable, list those units and add them to `corrected_concepts`.

After reviewing the Stage 2 rows, independently scan every source unit for
omissions. For each compound model or method expression, extract its reusable
methodological head and every reusable modifier or complement. Then apply the
COMPOSITIONAL REDUNDANCY RULE across the complete candidate inventory.

For a prepositional composite, first extract an eligible methodological head
and each independently reusable complement. Retain the complete composite only
when it is an irreducible named construction whose methodological identity
cannot be preserved by the head and complement units. Mere co-occurrence,
familiarity, or the possibility of finding a related named model does not give
the complete phrase an independent identity. A generic model or method followed
by a condition, feature, setting, or assumption contributes the broad head and
the independent complement; the full descriptive combination receives no row.

For an adjective-modified model or method, retain the broad head when it is
directly expressed, retain an independently reusable modifier dimension, and
remove the complete qualified construction whenever those extracted concepts
jointly retain its full methodological content.
The broad head is directly expressed inside the longer phrase and may use that
full phrase as its source evidence. A substantive adjective may be represented
by another extracted concept with the same methodological root, including a
qualified assumption, property, operation, or dimension. Check the whole
candidate inventory before deciding that the adjective requires a compound row.

Assign roles by the object denoted in the source. A function, distribution,
parameter, component, dimension, or assumption is not a model merely because it
occurs inside a model description. A bare anaphoric head referring to an unnamed
paper-specific method remains generic and receives no standalone row.
Treat heterogeneity, nonlinearity, dimensionality, and similar named model
dimensions as `other_methodological_object` unless the source explicitly names
an assumption, dependence structure, property, method, or model.
A methodological dimension that defines the scope of the paper's model or method
is independently reusable for the inventory. It remains eligible even when it
is expressed only as a modifier or complement inside a longer model or method
phrase. Do not classify such a dimension as an application object.

Return a complete corrected candidate inventory. `stage2_reviews` must contain
exactly one entry for every Stage 2 canonical name. Allowed actions are keep,
rename, change_role, rename_and_change_role, and remove_unsupported. Every
retained or added concept needs at least one exact supporting mention.
Copy `input_name` only from the supplied Stage 2 `canonical_concepts`. Do not
create review rows for raw forms, source phrases, title phrases, or newly added
concepts. Newly added concepts belong only in `corrected_concepts`.
The action, output name, component list, and reason must agree. When the reason
concludes that an input must be removed, use `remove_unsupported`, set
`output_name` to null, and return an empty `component_units` list.

Output:
{
  "stage2_reviews": [
    {
      "input_name": "exact Stage 2 canonical_name",
      "action": "keep",
      "output_name": "retained or corrected name, or null",
      "component_units": [
        {"canonical_name": "unit present in corrected_concepts", "role": "allowed role"}
      ],
      "reason": "short source-based reason"
    }
  ],
  "corrected_concepts": [
    {
      "canonical_name": "name using only attested source-word roots",
      "role": "allowed role",
      "origin": "stage2 or added",
      "mentions": [
        {"unit_id": "s1", "form": "verbatim source span", "occurrence": 1}
      ]
    }
  ]
}

PASS: ELIGIBILITY_CHECK
Review every input concept once. Decide whether it has a specific reusable
methodological identity under the shared standard. Remove bare generic heads,
application objects, invented interpretations, routine result descriptions,
and contextual components lacking independent study. A reason stating that a
concept is generic, unsupported, contextual, application-specific, or
insufficient requires keep=false. A reason stating that it has a specific
eligible methodological identity requires keep=true.

For every kept concept, assign one consolidation policy:
- lossless_decomposition: a compound can be replaced by a broader head when
  every substantive modifier or complement is retained by another eligible
  canonical concept;
- keep_compound: the compound has an indivisible established identity whose
  methodological meaning is not fully represented by its head and components;
- mergeable_state: a polarity, locality, strength, distributional state, or
  other state of one underlying methodological dimension;
- atomic: an eligible concept requiring no such consolidation instruction.

Use `lossless_decomposition` whenever two or more eligible concepts jointly
express the long concept. One component must retain the methodological head;
the remaining components must retain every substantive modifier or complement.
An adjective may be retained through an eligible assumption, property,
operation, dimension, or model-class concept sharing its methodological root.
Use `keep_compound` only when the available eligible concepts fail to express
some established methodological content of the compound. The policy must agree
with the keep decision and reason. A removed concept uses null.
Before assigning `keep_compound`, compare the compound with all other eligible
candidates. When one candidate retains its methodological head and other
candidates retain every substantive modifier or complement, assign
`lossless_decomposition`. Prefer this information-preserving wider inventory to
duplicating the same information in an additional qualified compound row.
If a required component is source-attested inside the compound and was omitted
by the inventory pass, treat this as an omission requiring correction. Do not
use the omission itself as evidence for `keep_compound`.
Apply the BARE GENERIC HEAD RULE before returning decisions. Every bare generic
head must receive keep=false and consolidation_policy=null.

A descriptive construction consisting of a generic activity plus its target
does not become two concepts merely because it can be grammatically split. If
the activity is a forbidden bare generic head and the target lacks independent
methodological identity, remove the complete construction. Never use a bare
generic head as one component of `lossless_decomposition`.

Make the structured decision and its reason logically identical. A reason that
calls the candidate generic, contextual, application-specific, unsupported,
non-reusable, a routine report, or something that should be removed requires
`keep=false`. Do not combine a removal conclusion with `keep=true`.

Treat computational and empirical performance descriptions as routine reports.
Keep a theoretical statistical property when the source states a mathematical
result about that property. Keep a model component only when the paper gives it
independent methodological treatment beyond listing it as an object of a shared
assumption.
An assumption with a substantive methodological modifier has reusable identity.
Keep a source-attested qualified assumption when it carries information removed
from a wider model or method name. Its role in the final inventory is to retain
that qualifier during lossless decomposition.
When an adjective-only candidate is already expressed by an eligible
source-attested concept containing that adjective and a specific methodological
head, keep the headed concept and remove the adjective-only duplicate. Use that
headed concept when covering the modifier of a decomposed long expression.

Output:
{
  "decisions": [
    {
      "canonical_name": "exact input canonical_name",
      "keep": true,
      "consolidation_policy": "lossless_decomposition|keep_compound|mergeable_state|atomic|null",
      "reason": "short source-based reason",
      "evidence": {"unit_id": "s1", "quote": "verbatim source quotation"}
    }
  ]
}

PASS: CONSOLIDATION_CHECK
Use only the eligible input concepts. Produce the final compact inventory.
First create `composition_checks` with exactly one entry for every item supplied
in `stage2_long_concepts`. For each original long model or method, account for
its methodological head and every substantive modifier or complement. Mark it
`decomposed` when two or more final concepts jointly express all of that
information. Mark it `retained` only when one final concept preserves the whole
meaning and no combination of available final concepts can do so. Apply every
check to the final inventory. No substantive term may disappear merely because
an earlier pass removed the long candidate or one of its components.
Mark it `excluded` when the original Stage 2 long concept lacks sufficient
source support or methodological eligibility. An excluded item has an empty
`covered_by` list and a specific source-based exclusion reason.
The absence of one contiguous occurrence of the complete canonical name is not
an exclusion reason. Consider all exact source forms and their derived forms
together.
Account for every input concept in at least one final group. Merge grammatical forms,
same-dimension states, and contextual broad/narrow forms. Use the broadest
source-attested name that preserves the shared methodological root. Keep
separately constructed methods, models, estimators, tests, statistics,
operations, and mathematical constructions separate.

Obey each input's `consolidation_policy`. Every `keep_compound` input must appear
as an exact final canonical name. A `lossless_decomposition` input may disappear
only when `decomposition_coverage` maps it to final concepts that jointly retain
its methodological head and every substantive modifier or complement.
`mergeable_state` inputs may share a neutral final concept. `atomic` inputs
remain unless they are grammatical or lexical duplicates of the same object.

Perform decomposition and hierarchy control separately. A descriptive compound
whose complement supplies context contributes its reusable head and any
independently eligible complement. A qualified method or model may be widened to
its head when every qualifier is assigned to another final concept. The broad
head may receive the same composite source phrase as evidence when the phrase
directly expresses it.

Merge only inputs that denote the same methodological object and have compatible
roles. Use `decomposition_coverage` to connect a removed long concept to final
concepts of different roles when their combination expresses the long concept.
State or polarity forms of one underlying dimension may share a neutral final
concept.

An eligible composite input may appear in more than one `members` list when its
verbatim expression independently supports several final concepts. Use this
only for genuine decomposition of the same source phrase. Every eligible input
must appear at least once, and no ineligible or unknown member may appear.
A long composite input may appear in final concepts with different roles when
each row preserves a distinct component of that input. The corresponding
`composition_checks` and `decomposition_coverage` entry must explicitly name
all such final concepts. This cross-role membership records decomposition
provenance; it does not assert that the original composite and each component
have the same role.
A long input marked `decomposed` may also be represented solely through its
`composition_checks` and `decomposition_coverage` entry. Every other eligible
input must occur in at least one `members` list and final concept.

The final name of a merged group must cover every member without selecting a
modifier that belongs to only some members. Never merge concepts carrying
different defining modifiers under one member's qualified name. When several
members share only a broad methodological head, use that directly attested head
as the group name. Preserve independently eligible modifiers and complements as
their own concepts, and remove the redundant long concept when their combination
retains all of its information.

Recover every mention of each final concept across all source units in this
same call. Positive, negative, adjectival, nominal, qualified, unqualified, and
clear contextual references contribute to the final concept when they have the
same referent. A related parameter, distribution, component, or empirical use of
a word does not count as another concept's mention unless the source clearly
uses it for that same methodological referent. Preserve each source expression verbatim. Overlapping spans at
one source location count once per final concept. Do not add a concept that is
absent from the eligible input inventory.
Apply the BARE GENERIC HEAD RULE to the completed final inventory. No final
canonical name may consist only of a forbidden generic head.

Before returning, perform this exact structural self-check:
1. Every final canonical name is specific and satisfies the vocabulary rule.
2. Every member is an eligible input or explicitly authorized decomposition
   provenance.
3. Every name in `covered_by` occurs exactly as a final canonical name.
4. Every omitted `lossless_decomposition` input has one
   `decomposition_coverage` entry containing at least two final names.
5. A compound remains in the final inventory whenever its proposed components
   would require a forbidden bare generic head or a contextual target.
6. Every eligible non-decomposed input appears in at least one final group.
7. Every final name is self-contained plain text and contains no adjective-only
   fragment, HTML or TeX tag, OCR code, or unnormalized formula notation.

Output:
{
  "composition_checks": [
    {
      "input_name": "exact item from stage2_long_concepts",
      "decision": "decomposed|retained|excluded",
      "covered_by": ["exact final canonical_name"],
      "reason": "how the head and every substantive modifier or complement are retained"
    }
  ],
  "final_concepts": [
    {
      "canonical_name": "final compact name",
      "role": "allowed role",
      "members": ["exact eligible input canonical_name"],
      "mentions": [
        {"unit_id": "s1", "form": "verbatim source span", "occurrence": 1}
      ]
    }
  ],
  "decomposition_coverage": [
    {
      "input_name": "exact eligible compound omitted from final names",
      "covered_by": ["exact final canonical_name"],
      "reason": "how the head and every substantive qualifier are retained"
    }
  ]
}

Return only the JSON object for the requested pass.
\end{Verbatim}

\subsection{Contextual Descriptions}
\label{app:prompt-descriptions}

The following prompt generates a contextual description from a provisional concept name, the paper context, and associated source expressions. The output is the definition text used for embedding and aggregation by name.

\begin{Verbatim}[fontsize=\small,breaklines=true,breakanywhere=true,baselinestretch=1]
Role: You are an expert terminologist in theoretical econometrics and statistics.

Task: Define the methodological concept represented by "{concept}" in the supplied
paper context. Treat it as a discipline-specific unit of knowledge, such as a model,
estimator, test, identification condition, inference procedure, specification method,
or statistical property.

Context:
"{context_snippet}"

Source mentions associated with this concept:
{source_mentions}

Requirements:
1. Prefer one complete, self-contained sentence. That sentence should state what the
   concept is, the methodological problem or object it addresses, and one key feature
   that identifies it.
2. When the concept has a well-established originator or eponym, include a brief
   provenance statement such as "introduced by Pesaran" when this is supported by
   the context or established academic knowledge. Include a publication year or
   citation only when the context provides it. Do not invent attribution.
3. Use established academic knowledge to complete the standard definition, while
   omitting peripheral details such as asymptotic distributions, sample-size
   conditions, statistical decision rules, implementation steps, numerical findings,
   and lengthy comparisons unless they are essential to the concept's identity.
4. Use the context to resolve ambiguity and retain details that identify the exact
   method or its specific variant.
   Use the source mentions only to locate the concept within the paper context;
   they are optional evidence and may be absent, broad, or grammatically different
   from the canonical name.
5. Use the canonical full name. Expand an acronym in the definition when useful.
6. Do not add paper-specific claims or unsupported technical details. Do not write a
   literature review or a list of references.

Output Format: JUST the definition text. No "Definition:" prefix or commentary.
\end{Verbatim}

\end{document}